\documentclass[a4paper,11pt]{article}
\usepackage{jheppub} 
\usepackage{lineno}
\usepackage{bbm}   
\usepackage{amsmath}
\usepackage{mathtools}   
\usepackage{float}
\usepackage{booktabs}
\usepackage{cleveref}
\usepackage{amsfonts}
\usepackage{amssymb}
\usepackage{placeins}
\usepackage{bbold}
\usepackage{graphicx}
\usepackage{multirow}

\usepackage{tikz}
\usepackage{slashed}
\usetikzlibrary{shapes}
\usetikzlibrary{decorations.markings,decorations.pathmorphing,calc,patterns,arrows.meta,positioning,shapes.geometric}

\tikzset{
  ferm/.style={very thick, postaction={decorate},
    decoration={markings, mark=at position 0.55 with {\arrow{Stealth[length=5pt]}}}},
  fermrev/.style={very thick, postaction={decorate},
    decoration={markings, mark=at position 0.55 with {\arrow{Stealth[reversed,length=5pt]}}}},
  scal/.style={thick, dashed},
  scalArr/.style={thick, dashed, postaction={decorate},
    decoration={markings, mark=at position 0.55 with {\arrow{Stealth[length=4pt]}}}},
  wiggly/.style={very thick, decorate,
    decoration={snake, amplitude=3.8pt, segment length=12pt,
                post length=2pt, pre length=2pt}},
  hatchellipse/.style={
    ellipse, minimum width=36pt, minimum height=22pt,
    draw=black, very thick,
    pattern=crosshatch, pattern color=black!70
  },
  blob/.style={hatchellipse},
}

\tikzset{hatchblob/.style={draw, circle, pattern=north east lines, pattern color=black!40}}

\usepackage[table]{xcolor}
\usepackage{array, booktabs}
\definecolor{sectQuark}{HTML}{CFE7E5}   
\definecolor{sectLepton}{HTML}{E7E4FB}  
\definecolor{sectCKM}{HTML}{FFF9DB}     
\definecolor{sectNu}{HTML}{E7F3E7}      

\usepackage{tikz,hyperref}

\definecolor{lime}{HTML}{A6CE39}
\DeclareRobustCommand{\orcidicon}{\hspace{-1mm}
	\begin{tikzpicture}
		\draw[lime, fill=lime] (0,0) 
		circle [radius=0.12] 
		node[white] {{\fontfamily{qag}\selectfont \tiny \,ID}};
		\draw[white, fill=white] (-0.0525,0.095) 
		circle [radius=0.007];
	\end{tikzpicture}
	\hspace{-3mm}
}

\foreach \x in {A, ..., Z}{\expandafter\xdef\csname orcid\x\endcsname{\noexpand\href{https://orcid.org/\csname orcidauthor\x\endcsname}
		{\noexpand\orcidicon}}
}

\title{\boldmath Fermion Masses and Mixings in Universal Seesaw Models with Modular $A_4$ Symmetry}

\author[a]{Murshed Alam\orcidA,}
\author[a]{K.S. Babu\orcidB}

\affiliation[a]{Department of Physics, 
  Oklahoma State University, 
  Stillwater, OK 74078, USA}

\emailAdd{murshed.alam@okstate.edu}
\emailAdd{babu@okstate.edu}

\abstract{We explore the flavor structure of quarks and leptons in a universal seesaw model with modular $A_4$ symmetry implemented within a left-right
symmetric framework. Light fermion masses arise from mixing
with heavy vector-like partners. The model is built in a SUSY
framework with a generalized CP and a softly broken $\mathbb{Z}_2$
symmetries. The global fit to fermion masses and mixings uses a
complex modulus $\tau$ and 15 real parameters to describe
18 observables, including the CKM and PMNS sectors. We find
two distinct solutions, one near the right cusp $\tau_R=e^{i\pi/3}$
and the other near $\tau=i\infty$. For $\tan\beta=5$ and
$50$, the $3\sigma$ highest posterior density (HPD)  intervals for the right-cusp $\tau_R$ solution span the ranges $\delta_{\rm CP}\in[265^\circ,\,330^\circ]$
and $m_{\beta\beta}\in[0.20,\,1.65]~\mathrm{meV}$, while
the corresponding ranges for the $i\infty$ solution are
$\delta_{\rm CP}\in[354^\circ,\,358^\circ]$ and
$m_{\beta\beta}\in[5.43,\,6.93]~\mathrm{meV}$. Both solutions
yield a normal ordering of neutrino masses and favor the
first octant of the atmospheric mixing angle, predictions which are testable in forthcoming experiments.}

\begin{document}
\maketitle
\flushbottom
\section{Introduction}
\label{sec:intro}
The pattern of quark and lepton masses and mixings is one of the most puzzling aspects of the Standard Model (SM). Observed fermion masses span six orders of magnitude from the electron  to the top quark, and the mixing patterns in the quark and lepton sectors look very different. The CKM matrix in the quark sector has small off–diagonal entries and a single well–measured CP–violating phase, while the PMNS matrix in the lepton sector has two large mixing angles, one smaller angle, and a CP-violating phase that is still not firmly established. The origin of these hierarchies and structures is one of the unsolved mysteries in particle physics, commonly referred to as the flavor puzzle, which strongly suggests new ingredients  for a satisfactory understanding.

A common strategy to address the aspects of flavor puzzle is to extend the SM with a flavor symmetry that distinguishes families. Such symmetries could enable the calculation of fermion mixing angles in terms of their mass ratios~\cite{Weinberg:1977hb,Wilczek:1977uh,Fritzsch:1977za,Fritzsch:1977vd}. 
Many models employ Abelian $U(1)$ or $\mathbb{Z}_N$ flavor symmetries (for reviews, see eg., Ref.~\cite{Fritzsch:1999ee,Babu:2009fd}). Non-Abelian discrete symmetries are a particular class of flavor symmetries, which have been used to reduce the number of free parameters in the Yukawa sector. Examples include models based on the permutation symmetry groups $S_3$~\cite{Pakvasa:1977in} and $S_4$~\cite{Yamanaka:1981pa} as well models based on even permutation groups $A_4$ ~\cite{Ma:2001dn, Babu:2002dz, Altarelli:2008bg} and
$A_5$ ~\cite{Everett:2008et}. For reviews of non-Abelian discrete flavor symmetries see Refs.~\cite{Altarelli:2010gt, Ishimori:2010au, King:2013eh, Xing:2020ijf, Ding:2024ozt}. Although this approach can successfully reproduce many features of the CKM and PMNS matrices, it often requires several flavon fields, specific vacuum alignments, and a large number of free parameters and couplings associated with the symmetry-breaking sector.

Modular symmetries provide an attractive alternative \cite{Feruglio:2017spp}.
In this framework, the Yukawa couplings are promoted to modular forms, which are holomorphic functions of a single complex structure modulus $\tau$.  
Matter fields carry ``modular weights" and transform under a finite modular group $\Gamma_N$, which is isomorphic to familiar discrete groups for some ``levels" $N$ (for example, $\Gamma_3 \simeq A_4$).  
Once the vacuum expectation value (VEV) of $\tau$ is fixed, all modular forms are determined, and the flavor structure of the theory follows from symmetry rather than from arbitrary couplings.  
Importantly, this can be achieved without introducing flavon fields: the complex modulus $\tau$ itself plays the role of the flavor symmetry breaking parameter. This idea has been widely explored in the context of modular-invariant
lepton flavor models, including constructions based on the groups
$\Gamma_2 \simeq S_3$ \cite{Kobayashi:2018vbk,Okada:2019xqk,Meloni:2023aru}, 
$\Gamma_3 \simeq A_4$ \cite{Ding:2019gof,Feruglio:2017spp,Kobayashi:2018vbk,Okada:2020brs,Ding:2019zxk,Zhang:2019ngf,Kobayashi:2018wkl,Kobayashi:2018scp, Criado:2018thu, Novichkov:2018yse, Nomura:2019yft, Nomura:2019lnr, Asaka:2019vev, Nomura:2019xsb, Kobayashi:2019gtp, Wang:2019xbo, Ding:2020yen, Aoki:2020eqf, Asaka:2020tmo, Kashav:2021zir, Okada:2021qdf, deMedeirosVarzielas:2021pug, Kang:2022psa, Abbas:2022slb, CentellesChulia:2023osj, Nomura:2023usj, Kumar:2023moh, Kobayashi:2023qzt}, 
$\Gamma_4 \simeq S_4$ \cite{Ding:2019gof, Penedo:2018nmg, Novichkov:2018ovf, deMedeirosVarzielas:2019cyj, Kobayashi:2019mna, King:2019vhv, Criado:2019tzk, Wang:2019ovr, Wang:2020dbp, Nomura:2021ewm}, 
$\Gamma_5 \simeq A_5$ \cite{Ding:2019xna, Novichkov:2018nkm, Criado:2019tzk, deMedeirosVarzielas:2022ihu}, 
and $\Gamma_7 \simeq PSL(2,\mathbb{Z}_7)$ \cite{Ding:2020msi}. Modular extensions to the quark sector have also been studied for 
$\Gamma_2$ \cite{Kobayashi:2018wkl}, 
$\Gamma_3$ \cite{Petcov:2023vws, Okada:2018yrn, Petcov:2022fjf, Kikuchi:2023jap},
and $\Gamma_6$ \cite{Kikuchi:2023cap}. In addition to the groups $\Gamma_N$, their double-cover counterparts 
$\Gamma'_N$ have also been used to construct viable flavor models. 
Prominent examples include models based on 
$\Gamma'_3 \simeq T'$ \cite{Liu:2019khw, Ding:2022aoe, Okada:2022kee}, 
$\Gamma'_4 \simeq S'_4$ \cite{Novichkov:2020eep, Ding:2022nzn, Abe:2023ilq}, 
and $\Gamma'_5 \simeq A'_5$ \cite{Behera:2022wco, Wang:2020lxk, Wang:2021mkw, Behera:2021eut}, and $\Gamma_6'$ \cite{Li:2021buv}. 
 
There have been some attempts to describe both the lepton and quark sectors jointly using modular $A_4$ symmetry in the context of the SM gauge symmetry. Some of these models have more parameters than observables, and compared to the model presented here owing to the enhanced symmetry~\cite{Okada:2019uoy,Okada:2020rjb, Ding:2024pix,Ding:2025mar}. For example, the models in Ref.~\cite{Okada:2019uoy} contain 22 real parameters to describe the 18 measured fermion observables. In Ref.~\cite{Ding:2024pix}, the authors use the binary octahedral group $2O$~\cite{Ding:2023ydy}  as the modular group, which can describe the flavor observables with 14 real parameters.
The models of Ref.~\cite{Ding:2025mar}, based on the modular group
\(\Gamma'_3\simeq T'\), fit the quark and lepton flavor observables using
18 real parameters.\footnote{
In Refs.~\cite{Ding:2025mar}, fermion mass hierarchies are also addressed through the
weighton mechanism. A scalar field \(\phi\), which is a singlet under the SM and the modular group with nonzero modular weights
generates suppression of masses by powers of
\(\langle\phi\rangle/M_{\rm fl}\), in a way similar to the
Froggatt--Nielsen mechanism~\cite{Froggatt:1978nt}.
} In this paper, we carry out a unified study with 17 real parameters based on the modular group $A_{4}$, which is the smallest group with a three-dimensional irreducible representation.

In this work, we construct a supersymmetric left–right model with a universal seesaw for fermion mass generation, within a modular $A_4$ symmetric framework. The model is based on the gauge group $SU(3)_C \times SU(2)_L \times SU(2)_R \times U(1)$ which treats left– and right–handed fermions on equal footing \cite{Pati:1974yy, Mohapatra:1974gc, Mohapatra:1974hk, Senjanovic:1975rk}. Left-handed fermions are doublets of $SU(2)_{L}$, while the right-handed fermions are doublets of $SU(2)_{R}$.  
Right–handed neutrinos are automatically present in this setup, leading to naturally small neutrino masses through  the seesaw mechanism. Parity can be defined as an exact symmetry in this setup. The breaking of
$SU(2)_R \times U(1)$ down to $U(1)_{Y}$ occurs at a scale higher than the electroweak scale, which
explains the observed parity violation in weak interactions.  Left–right (LR) symmetric models offer a natural stage for implementing the universal seesaw, wherein light fermion masses arise from mixing with heavy vector–like fermions \cite{Berezhiani:1983hm, Dimopoulos:1983rz, Berezhiani:1985in, Davidson:1987mh, Davidson:1987tr, Babu:1989rb, Berezhiani:1991ds, Babu:2022ikf}.

What is still missing in the left-right symmetric models with universal seesaw is a compelling and economical mechanism to control the flavor structure of the Yukawa couplings that connect the chiral fermions with the vector-like fermions. This is where the finite modular group $A_4$ becomes useful. The three generations of chiral quarks and leptons are assigned to $A_4$ triplets, while the heavy vector–like partners, which are $SU(2)_L \times SU(2)_R$ singlets, transform also as $A_4$ singlets.  
The Yukawa interactions are built from modular forms of ``level 3", with appropriately chosen modular weights. No additional flavon fields are introduced. To restrict the Yukawa couplings, we impose a generalized CP symmetry~\cite{Ecker:1981wv,Ecker:1983hz,Ecker:1987qp,Grimus:1995zi,Chen:2009gf,Holthausen:2012dk,Chen:2014tpa} that is consistent with the modular $A_4$ structure \cite{Feruglio:2012cw,Holthausen:2012dk}, as well as a softly broken $\mathbb{Z}_2$ symmetry that helps organize and reduces the number of parameters in the neutrino sector. 
The only source of CP violation is the vacuum expectation value of the complex structure modulus $\tau$ \cite{Yao:2020qyy, Liu:2020akv, PhysRevD.103.095013, Novichkov:2020eep, Novichkov:2019sqv, Kobayashi:2019uyt, Okada:2020brs}, which we take to be a free parameter.

A central result of our construction is that the entire quark and lepton masses and mixings can be described by a single complex modulus $\tau$ along with 15 other real parameters. With these parameters, we perform a global fit to 18 observables currently known: six quark masses, three CKM mixing angles, one CP-violating phase, three charged-lepton masses, two neutrino mass-squared differences, and three PMNS mixing angles. We minimize a $\chi^2$ function to determine the best-fit point. We find two distinct solutions that provide a good fit to the quark and lepton data. The first lies in the vicinity of the right cusp $\tau_R$, while the second lies near the fixed point $\tau=i\infty$. We denote these two solutions by the right-cusp $\tau_R$ solution and the $i\infty$ solution, respectively. For each solution, we perform separate fits at $\tan\beta=5$ and $\tan\beta=50$. ($\tan\beta$ is the ratio of the two Higgs doublet VEVs in minimal supersymmetry). For $\tan\beta=5\,(50)$, we obtain $\chi^2=2.866\,(3.487)$ for the right-cusp $\tau_R$ solution and $3.115\,(3.538)$ for the $i\infty$ solution, indicating a good fit to the data in both cases. Both solutions yield a normal ordering of neutrino masses and favor the first octant of the atmospheric mixing angle $\theta_{23}$. Considering both values of $\tan\beta$, the predicted $3\sigma$ ranges for the effective Majorana mass and the leptonic CP-violating phase are $m_{\beta\beta}\in[0.20,\,1.65]~\mathrm{meV}$ and
$\delta_{\rm CP}\in[265.1^\circ,\,329.8^\circ]$ for the right-cusp $\tau_R$ solution, and $m_{\beta\beta}\in[5.43,\,6.93]~
\mathrm{meV}$ and $\delta_{\rm CP}\in[353.6^\circ,\,357.5^\circ]$
for the $i\infty$ solution, respectively.

The rest of the paper is organized as follows.  
In Section~\ref{sec:modular}, we briefly review modular symmetry and discuss the implementation of modular invariance in $\mathcal{N}=1$ SUSY with a generalized CP symmetry consistent with $A_4$. In Section~\ref{sec:modeldescription}, we introduce the field content and the structure of the universal seesaw for quarks and leptons. In Section~\ref{sec:Implementation}, we provide explicit constructions of quark and lepton mass matrices. In Section~\ref{sec:results}, we present our numerical results of the global $\chi^2$ fit. Finally, in Section~\ref{sec:conclusion}, we summarize our main results and comment on the phenomenological implications of this framework. Supplementary details are collected in four appendices (\ref{app:modulusstabilization}--\ref{app:Modeldetails}): 
 $A_4$ group theory and modular forms in ~\ref{app:A4details},
modulus stabilization in~\ref{app:modulusstabilization}, the reality of the Higgs vacuum expectation values in ~\ref{app:realvev}, and additional details of the numerical fits in ~\ref{app:Modeldetails}.

\section{Modular symmetry and modular forms of level \texorpdfstring{$N=3$}{N=3}}
\label{sec:modular}
In this section, we briefly review the modular symmetry framework used in this literature. We start from the modular group and its action on the complex structure modulus \(\tau\), and then focus on modular forms of level \(N=3\). We then discuss how modular invariance constrains the allowed terms in the supersymmetric action.
\subsection{A brief review of the modular group}
Modular symmetry can be visualized on a two-dimensional torus
\( T^2 = \mathbb{R}^2 / \Lambda \), where the lattice \( \Lambda \)
is spanned by the basis vectors \( \mathbf{e}_1 \) and \( \mathbf{e}_2 \).
Any lattice vector can be written as
\( m_1 \mathbf{e}_1 + m_2 \mathbf{e}_2 \), where
\( m_1, m_2 \in \mathbb{Z} \).
We can associate this geometry with a complex number
\begin{equation}
  \tau \;=\; \frac{e_2}{e_1}\,,\qquad \Im\tau>0,
  \label{eq:tau-def}
\end{equation}
which is called the \emph{modulus}.  In superstring theory, the complex number \(\tau\) is treated as a dynamical field, called the modulus field. Its vacuum expectation
value determines the geometry of the torus \cite{Ishiguro:2021ccl, Cremades:2004wa, Ishiguro:2020tmo}. If we change basis by an integer matrix of unit determinant,
\begin{equation}
  \begin{pmatrix} e'_2 \\ e'_1 \end{pmatrix}
  =
  \begin{pmatrix} a & b\\ c & d \end{pmatrix}
  \begin{pmatrix} e_2 \\ e_1 \end{pmatrix},
  \qquad a,b,c,d\in\mathbb{Z},\quad ad-bc=1,
\end{equation}
the torus is unchanged but the modulus transforms as a fractional linear map:
\begin{equation}
  \tau \;\longrightarrow\; \tau' \equiv \gamma\cdot \tau
  \;=\; \frac{a\tau+b}{c\tau+d}\,,
  \qquad \gamma=\begin{pmatrix} a&b\\ c&d\end{pmatrix}\in SL(2,\mathbb{Z}).
  \label{eq:sl2z-action}
\end{equation}
Thus, equivalent tori are related by the group \(SL(2,\mathbb{Z})\), and this is called the full modular group.
Taking the quotient by the trivial central element \(\{\pm I\}\) yields the projective modular group \(PSL(2,\mathbb{Z})\), which is generated by two elements:
\begin{equation}
  S:\; \tau \mapsto -\frac{1}{\tau},
  \qquad
  T:\; \tau \mapsto \tau+1,
  \label{eq:S-T}
\end{equation}
which satisfy the relations
\begin{equation}
  S^2 = (ST)^3 = \mathbbm{1}\,,
  \qquad\text{(in $PSL(2,\mathbb{Z})$).}
  \label{eq:psl-rel}
\end{equation}
For model building, it is useful to consider \emph{congruence} subgroups.  The principal
congruence subgroup of level \(N\) is
\begin{equation}
  \Gamma(N) \;=\;
  \left\{
  \begin{pmatrix}a&b\\ c&d\end{pmatrix}\in SL(2,\mathbb{Z})\ \Big|\ 
  \begin{pmatrix}a&b\\ c&d\end{pmatrix}\equiv
  \begin{pmatrix}1&0\\ 0&1\end{pmatrix}\!\!\!\!\!\pmod{N}
  \right\},
  \label{eq:GammaN}
\end{equation} with \( N \in \mathbb{N}_{>0} \). $\Gamma(N)$ is the normal subgroup of $SL(2, Z)$. We define $\overline{\Gamma}(N)$ through
\begin{align}
    \overline{\Gamma}(N) :=
\begin{dcases}
  \Gamma(N)/\{\pm I\}, & \text{for } N = 1, 2, \\[4pt]
  \Gamma(N),           & \text{for } N \ge 3 \,.
\end{dcases}
\end{align}
The finite modular group of level \(N\) is then
\begin{equation}
  \Gamma_N \;\equiv\; \overline{\Gamma}/\overline{\Gamma}(N),
\end{equation}
where $\overline{\Gamma}:=PSL(2,\mathbb{Z})$.
For \(N=2,3,4,5\) one finds
\(\Gamma_N \simeq S_3,\, A_4,\, S_4,\, A_5\), respectively. The generators $S$ and $T$ of the finite modular group $\Gamma_{N}$ satisfy the relations
\begin{equation}
  S^2 = (ST)^3 = T^{N} = \mathbbm{1}\,.
  \label{eq:genGammaN}
\end{equation}
In this work, we focus on \(N=3\), so the finite modular group is \(A_4\). For a detailed overview of modular groups and their properties, see Ref.~\cite{Kobayashi:2023zzc, Ding:2023htn, Feruglio:2017spp}.

\subsection{Modular forms of level \texorpdfstring{$3$}{3}}
A holomorphic function $f(\tau)$ on the upper half–plane $\mathcal{H} = \{\, \tau \in \mathbb{C} \mid \Im \tau > 0 \,\}$ is called a modular
form of level $N$ and weight $k$ if it transforms under
\[
  \gamma=\begin{pmatrix} a & b \\ c & d \end{pmatrix} \in \overline{\Gamma}
\]
as
\begin{equation}
  f(\gamma\!\cdot\!\tau)
  = (c\tau+d)^{\,k}\, f(\tau).
  \label{eq:scalar-modform}
\end{equation}
Modular forms of fixed level $N$ and weight~$k$ span finite-dimensional vector spaces \cite{Feruglio:2017spp}. In some basis, the multiplets of the modular forms are often called vector-valued modular forms \cite{Liu:2021gwa, Gannon:2013jua}. A set of functions arranged as
\[
  Y_r^{(k)}(\tau) = \big(Y_1(\tau),\ldots,Y_d(\tau)\big)^T
\]
transforms under a $d$-dimensional unitary representation $\rho_r$ of the finite
modular group $\Gamma_N$:
\begin{equation}
  Y_r^{(k)}(\gamma\!\cdot\!\tau)
  = (c\tau+d)^{\,k}\, \rho_r(\gamma)\, Y_r^{(k)}(\tau).
  \label{eq:vector-modform}
\end{equation}
In this work, we focus on even modular weights $k\in 2\mathbb{N}$, though modular weights can
also be odd \cite{Liu:2019khw} or fractional \cite{Almumin:2021fbk, Liu:2020msy} in some scenarios.

\subsection{Modular invariance in \texorpdfstring{$\mathcal{N}=1$}{N=1} supersymmetry}
In the framework of \(\mathcal{N}=1\) supersymmetry, the action for matter fields can be written as
\begin{equation}
\mathcal{S} = \int d^4x\, d^2\theta\, d^2\bar{\theta}\, K(\tau, \bar{\tau}, \psi, \bar{\psi}) 
+ \left[\int d^4x\, d^2\theta\, W(\tau, \psi) + \text{h.c.}\right],
\label{eq:matterAction}
\end{equation}
where \(K\) is the Kähler potential, \(W\) is the superpotential, \(\psi_i\) are chiral supermultiplets, and \(\tau\) is the modulus chiral superfield whose lowest component corresponds to a complex scalar field, with \(\bar{\tau}=\tau^*\). The Grassmann coordinates \(\theta\) and \(\bar{\theta}\) are the usual superspace variables.

The modulus \(\tau\) and the matter fields \(\psi_i\) transform non-trivially under the finite modular group \({\Gamma}_N\) \cite{Ferrara:1989bc, Ferrara:1989qb}. For a general modular transformation
\begin{equation}
\gamma = 
\begin{pmatrix}
a & b \\ c & d
\end{pmatrix}
\in \bar{\Gamma} : 
\quad 
\tau \rightarrow \frac{a\tau + b}{c\tau + d}, 
\qquad 
\psi_i \rightarrow (c\tau + d)^{-k_i} \rho_i(\gamma)\, \psi_i,
\end{equation}
where \(\rho_i(\gamma)\) denotes the representation matrix acting on the field multiplet \(\psi_i\), and \(k_i\) is the corresponding modular weight. The fields \(\psi_i\) are not modular forms themselves, so their modular weights \(-k_i\) may take positive or negative values, and they can be either even or odd. The invariance of the matter action under such modular transformations requires the
superpotential to remain invariant, while the Kähler potential may change by a
Kähler transformation,
\begin{equation}
\begin{aligned}
W(\tau,\psi) &\rightarrow W(\tau,\psi),\\
K(\tau,\bar{\tau},\psi,\bar{\psi})
&\rightarrow
K(\tau,\bar{\tau},\psi,\bar{\psi})
+h\log(c\tau+d)+h\log(c\bar{\tau}+d).
\end{aligned}
\end{equation}
Here \(h\) is a positive constant. A simple choice of the Kähler potential satisfying this transformation property is
\begin{equation}
K(\tau,\bar{\tau},\psi,\bar{\psi})
=
-h \log(-i\tau+i\bar{\tau})
+
\sum_i
\frac{|\psi_i|^2}{(-i\tau+i\bar{\tau})^{k_i}},
\label{eq:KahlerPotential}
\end{equation}
The superpotential can be expanded in powers of the matter fields as
\begin{equation}
W(\tau, \psi) = \sum_{n} \sum_{\{i_1,\dots,i_n\}} \sum_{s} 
g_{i_1 \dots i_n, s} \, 
\big[Y_{i_1 \dots i_n, s}(\tau)\, \psi_{i_1} \cdots \psi_{i_n}\big]_{\mathbf{1},s} \,,
\label{eq:SuperpotentialExpandedForm}
\end{equation}
where the subscript \(\mathbf{1}\) indicates that the product forms an invariant singlet under the finite modular group \(\Gamma_N\). The functions \(Y_{i_1 \dots i_n, s}(\tau)\) are modular forms of weight \(k_Y\) and transform as
\begin{equation}
Y(\tau) \xrightarrow{\gamma} (c\tau + d)^{k_Y} \rho_Y(\gamma) Y(\tau),
\end{equation}
where \(\rho_Y(\gamma)\) is a representation of \(\Gamma_N\). For the modular invariance of the superpotential, the total modular weight must vanish, leading to the condition
\begin{equation}
k_Y = k_{i_1} + k_{i_2} + \cdots + k_{i_n},
\end{equation}
and the tensor product of representations must contain a singlet:
\begin{equation}
\rho_Y \otimes \rho_{i_1} \otimes \rho_{i_2} \otimes \cdots \otimes \rho_{i_n} \supset \mathbf{1}.
\end{equation}
In our case, the finite modular group is \( A_4 \). Therefore, the matter fields and the modular forms transform under representations of \( A_4 \), and only those combinations that form an invariant singlet under \( A_4 \) contribute to the superpotential. This guarantees that the action is invariant under the action of the group \( \Gamma_N \). In Appendix~\ref{app:A4details}, we collect the $A_4$ Clebsch-Gordan coefficients and the modular forms used in this work.

\subsection{Generalized CP consistent with \texorpdfstring{$A_4$}{A4}}
\label{subsec:gCPSymmetry}
A CP transformation~\cite{Ecker:1981wv,Ecker:1983hz,Ecker:1987qp,Grimus:1995zi,Chen:2009gf,Holthausen:2012dk,Chen:2014tpa} that is compatible with modular symmetry acts on the modulus, matter fields, and modular multiplets is the following:
\begin{equation}
\tau \xrightarrow{CP} -\tau^{*}, 
\qquad 
\psi(x) \xrightarrow{CP} X_{r}\, \bar{\psi}(x_{P}), 
\qquad 
Y(\tau) \xrightarrow{CP} Y(-\tau^{*}) = X_{r}\, Y^{*}(\tau),
\label{eq:gCP}
\end{equation}
where \( x_{P} \) denotes the parity-transformed spacetime coordinate,
and \( X_{r} \) is a unitary matrix acting in the representation space
\( r \) of the finite modular group \( \Gamma_{N} \).
A supersymmetric modular-invariant theory preserves CP if the above transformation leaves the matter action \(\mathcal{S}\) of Eq.~\eqref{eq:matterAction} unchanged. The Kähler potential in Eq.~\eqref{eq:KahlerPotential} is automatically invariant under CP because it depends only on \(|\psi|^{2}\) and \(\text{Im}\,\tau\), both of which remain unchanged under \(\tau \rightarrow -\tau^{*}\). The superpotential, on the other hand, transforms non-trivially under CP. Under generalized CP, the superspace variables are exchanged, $\theta \xleftrightarrow{CP} \bar{\theta}$. Therefore, the superpotential becomes its Hermitian conjugate,
$W \xleftrightarrow{CP} \overline{W}.$
As introduced in Eq.~\eqref{eq:SuperpotentialExpandedForm}, the general form of the superpotential can be written as
\begin{equation}
W = \sum_{s} g_{s}\, (Y_{s}(\tau)\, \psi_{1} \cdots \psi_{n})_{\mathbf{1},s},
\end{equation}
where each term represents a modular-invariant contraction forming a singlet of \(\Gamma_{N}\), and the coefficients \(g_{s}\) are complex coupling constants. Under the gCP transformation, one finds
\begin{equation}
g_{s}\, (Y_{s}(\tau)\, \psi_{1} \cdots \psi_{n})_{\mathbf{1},s}
\xrightarrow{CP}
g_{s}\, (Y_{s}(-\tau^{*})\, \bar{\psi}_{1} \cdots \bar{\psi}_{n})_{\mathbf{1},s}
= g_{s}\, (Y_{s}^{*}(\tau)\, \bar{\psi}_{1} \cdots \bar{\psi}_{n})_{\mathbf{1},s}.
\end{equation}
For the action to be invariant under a CP transformation,
the transformed superpotential must be equal to the Hermitian
conjugate of the original term.
This requirement leads to the following constraint on the
coupling constants:
\begin{equation}
g_{s} = g_{s}^{*}.
\end{equation}
Hence, all couplings must be real for generalized CP invariance. 

In a symmetric basis where \( X_{r} = \mathbb{1}_{r} \) in Eq.~\eqref{eq:gCP} for all representations \( r \),
the above condition is trivial to verify.
In this basis, one can choose the modular multiplets
and the Clebsch-Gordan coefficients to be real, such that every
term in the superpotential is correctly mapped to its Hermitian
conjugate under CP.
Hence, when the generalized CP symmetry is imposed and the theory
is expressed in the symmetric basis, all coefficients of invariant
terms in the superpotential are real numbers.
Detailed discussions of the generalized CP action in
modular-invariant theories, including its consistency conditions
and applications to flavor models, can be found in Refs.~\cite{Novichkov:2019sqv, Ding:2023htn}.

In this class of models, both modular symmetry breaking and CP violation originate from the vacuum expectation value of the modulus $\tau$. CP is conserved when $\tau$ takes values on the boundary of the fundamental domain or lies on the imaginary axis. In our model, we find two distinct solutions. For the right-cusp $\tau_R$ solution, the fitted value of $\tau$ lies near the right cusp, with $\mathrm{Re}\,\tau$ slightly below $1/2$, while for the $i\infty$ solution, $\tau$ lies close to the imaginary axis with a small negative real part. In both cases, the departure from the CP-conserving values of $\tau$ leads to spontaneous breaking of the generalized CP symmetry and generates nonzero CP-violating phases in the CKM and PMNS matrices. We assume that the modulus $\tau$ is stabilized by some high-scale dynamics. A brief discussion of possible mechanisms for modulus stabilization is
given in Appendix~\ref{app:modulusstabilization}.

\medskip

\section{Model description}
\label{sec:modeldescription}
In this section, we describe the model with modular symmetry and universal seesaw. We briefly discuss the left-right symmetric framework and the universal seesaw mechanism used to generate fermion masses. We then give the particle content including the transformation properties under the modular \(A_4\) symmetry, the modular weights, and an additional softly broken \(\mathbb{Z}_2\) symmetry. This \(\mathbb{Z}_2\) reduces the parameters in the neutrino sector by splitting the \(12 \times 12\) neutral fermion mass matrix into two \(6 \times 6\) blocks (see Section~\ref{sec:lepton_sector}). These ingredients determine the allowed superpotential terms and lead to the quark and lepton mass matrices discussed in the following sections.
\subsection{Universal seesaw in left-right symmetric framework}
We work within a left-right symmetric framework \cite{Pati:1974yy, Mohapatra:1974gc, Mohapatra:1974hk, Senjanovic:1975rk} based on the gauge group
$SU(3)_C \times SU(2)_L \times SU(2)_R \times U(1)_X.$ Here \(X=B-L+\zeta\), where \(\zeta\) is an auxiliary charge which is non-zero for the vector-like fermions and the Higgs fields~\cite{Babu:2025vjm}. In this setup, left-handed quarks and leptons $(Q, L)$ belong to $SU(2)_L$ doublets, while the anti-quarks and anti-leptons $(Q^c, L^c)$ belong to $SU(2)_R$ doublets. Fermion masses are generated through a universal seesaw mechanism. To implement this, the fermion sector is extended by adding new vector-like fermions $(U_H, D_H, E_H, N_H)$, which are singlets under \( SU(2)_L \times SU(2)_R \). These vector-like states mix with the chiral fermions through Yukawa interactions. In such a setup the light fermion masses are induced after the heavy vector-like fields integrated out. In this case the Yukawa couplings would exhibit a milder hierarchy compared to the SM interactions, owing to the seesaw structure \cite{Berezhiani:1983hm, Dimopoulos:1983rz, Berezhiani:1985in, Davidson:1987mh, Davidson:1987tr, Babu:1989rb, Berezhiani:1991ds, Babu:2022ikf}.

\subsection{Particle content and symmetries}

The full particle content of the model is shown in Table~\ref{tab:particles}. Each field is assigned to representations under the gauge group \( SU(3)_C \times SU(2)_L \times SU(2)_R \times U(1)_{X} \), modular \( A_4 \) symmetry, a modular weight \( K \), and a $\mathbb{Z}_2$ charge. The model includes standard left- and right-handed fermions as well as their exotic counterparts, denoted by superscript \( H \), and charge-conjugated fields indicated with a superscript \( c \).

The discrete left–right symmetry in this model can be understood as generalized charge-conjugation symmetry, which relates the left-handed and right-handed fields. Under this transformation, the fields transform as follows:
\begin{align}
H_u &\;\longleftrightarrow\; H_u^c, &
H_d &\;\longleftrightarrow\; H_d^c, \nonumber \\
Q &\;\longleftrightarrow\; Q^{c}, &
L &\;\longleftrightarrow\; L^{c}, \nonumber \\
U_H &\;\longleftrightarrow\; U_H^{c}, &
D_H &\;\longleftrightarrow\; D_H^{c}, \nonumber \\
E_H &\;\longleftrightarrow\; E_H^{c}, &
N_H &\;\longleftrightarrow\; N_H^{c}.
\label{eq:LR-charge-conjugation}
\end{align} This generalized charge-conjugation symmetry treats the left- and right-handed sectors identically. It also leaves the superspace coordinates unchanged, so that \(\theta\to\theta\) and \(\bar{\theta}\to\bar{\theta}\). Hence the superpotential term \(\int d^2\theta\, W\) maps into itself under this symmetry. The same charge-conjugation symmetry acts on the charged gauge bosons as
\begin{equation}
    W_{L\mu}^{\pm}\ \xrightarrow{\mathcal C}\ -\,W_{R\mu}^{\mp}, \qquad
    W_{R\mu}^{\pm}\ \xrightarrow{\mathcal C}\ -\,W_{L\mu}^{\mp}.
    \label{eq:WLWR_C_transform}
\end{equation}
The relative minus sign follows from the charge-conjugation action on the non-Abelian gauge fields.
\begin{table}[t]
\centering
\renewcommand{\arraystretch}{1.3}

\newcolumntype{L}{>{\columncolor{blue!7}}c}
\newcolumntype{R}{>{\columncolor{green!7}}c}

\begin{tabular}{|L|L|L|L|L||R|R|R|R|R|}
\hline
\multicolumn{5}{|c||}{\textbf{Left-handed Fields}} & \multicolumn{5}{c|}{\textbf{Right-handed (Conjugated) Fields}} \\
\hline
\textbf{Field} & Gauge Rep. & \( A_4 \) & \( K \) & $\mathbb{Z}_2$ &
\textbf{Field} & Gauge Rep. & \( A_4 \) & \( K \) & $\mathbb{Z}_2$ \\
\hline
\( Q \) & \( (3,2,1,1/3) \) & \( \mathbf{3} \) & 2 & \( + \) & \( Q^c \) & \( (\bar{3},1,2,-1/3) \) & \( \mathbf{3} \) & 2 & \( - \) \\
\hline
\( L \) & \( (1,2,1,-1) \) & \( \mathbf{3} \) & 2 & \( + \) & \( L^c \) & \( (1,1,2,+1) \) & \( \mathbf{3} \) & 2 & \( + \) \\
\hline
\( U_H \) & \( (3,1,1,4/3) \) & \( \mathbf{1}, \mathbf{1}'', \mathbf{1}' \) & 0 & \( + \) & \( U_H^c \) & \( (\bar{3},1,1,-4/3) \) & \( \mathbf{1}, \mathbf{1}'', \mathbf{1}' \) & 0 & \( 
+\) \\
\hline
\( D_H \) & \( (3,1,1,-2/3) \) & \( \mathbf{1}, \mathbf{1}'', \mathbf{1}' \) & 0 & \( + \) & \( D_H^c \) & \( (\bar{3},1,1,+2/3) \) & \( \mathbf{1}, \mathbf{1}'', \mathbf{1}' \) & 0 & \( + \) \\
\hline
\( N_H \) & \( (1,1,1,0) \) & \( \mathbf{1},\mathbf{1}'', \mathbf{1}'\) & 2 & \( - \) & \( N_H^c \) & \( (1,1,1,0) \) & \( \mathbf{1},\mathbf{1}'', \mathbf{1}' \) & 2 & \( + \) \\
\hline
\( E_H \) & \( (1,1,1,-2) \) & \( \mathbf{1}, \mathbf{1}'', \mathbf{1}' \) & 0 & \( - \) & \( E_H^c \) & \( (1,1,1,+2) \) & \( \mathbf{1}, \mathbf{1}'', \mathbf{1}' \) & 0 & \( + \) \\
\hline
\( H_u \) & \( (1,2,1,+1) \) & \( \mathbf{1} \) & 0 & \( + \) & \( H_u^c \) & \( (1,1,2,-1) \) & \( \mathbf{1} \) & 0 & \( - \) \\
\hline
\( H_d \) & \( (1,2,1,-1) \) & \( \mathbf{1} \) & 0 & \( + \) & \( H_d^c \) & \( (1,1,2,+1) \) & \( \mathbf{1} \) & 0 & \( - \) \\
\hline
\end{tabular}
\caption{Fermion and scalar field content of the left-right modular \(A_4\) model with a softly broken $\mathbb{Z}_2$ symmetry. The gauge representations are given under \(SU(3)_C \times SU(2)_L \times SU(2)_R \times U(1)_X\), where \(X=B-L+\zeta\). Here \(\zeta\) is an auxiliary charge. It is zero for the chiral quark and lepton fields. The fields \(U_H\), \(D_H^c\), \(N_H\), \(E_H^c\), \(H_u\), and \(H_d^c\) have \(\zeta=+1\), while \(U_H^c\), \(D_H\), \(N_H^c\), \(E_H\), \(H_u^c\), and \(H_d\) have \(\zeta=-1\). The \(U(1)_X\) charge assignment is adopted from Refs.~\cite{Babu:2025vjm}. In addition, the model contains a singlet scalar \(S\sim(1,1,1,0)\), which is an \(A_4\) singlet with modular weight \(K=0\) and is even under \(\mathbb{Z}_2\).}
\label{tab:particles}
\end{table}
\subsection{Scalar sector}
Chiral superfields which acquire the non-zero vacuum expectation values (VEVs) -- the Higgs sector of the model-- consists of two $SU(2)_L$ doublets, two $SU(2)_R$
doublets. The gauge quantum numbers of the Higgs
fields under
$SU(3)_C \times SU(2)_L \times SU(2)_R \times U(1)_{X}$ are given in
Table~\ref{tab:particles}. The model also contains an additional $\mathbb{Z}_2$-even singlet scalar $S$. The explicit
component forms of the Higgs doublets are given by
\begin{equation}
H_u(1,2,1,+1)
=
\begin{pmatrix}
H_u^{+} \\
H_u^{0}
\end{pmatrix},
\qquad
H_d(1,2,1,-1)
=
\begin{pmatrix}
H_d^{0} \\
H_d^{-}
\end{pmatrix},
\end{equation}

\begin{equation}
H_u^{c}(1,1,2,-1)
=
\begin{pmatrix}
H_u^{c\,0} \\
H_u^{c\,-}
\end{pmatrix},
\qquad
H_d^{c}(1,1,2,+1)
=
\begin{pmatrix}
H_d^{c\,+} \\
H_d^{c\,0}
\end{pmatrix}.
\end{equation}
The neutral components of the fields acquire vacuum expectation values which are denoted as
\begin{equation}
\langle H_u^{0} \rangle = v_u, \quad \langle H_d^{0} \rangle = v_d, \quad 
\langle H_u^{c\,0} \rangle = v_u^c, \quad \langle H_d^{c\,0} \rangle = v_d^c, \quad 
\langle S \rangle = v_S.
\label{eq:vevs}
\end{equation}
At a scale $\kappa_R = \sqrt{(v_u^c)^2 + (v_d^c)^2}$, the $SU(2)_R \times U(1)_{X}$ symmetry breaks down to $U(1)_{Y}$, while at a scale $\kappa_L = 
\sqrt{v_u^2 + v_d^2} \approx 174~\text{GeV},$ the $SU(2)_L \times U(1)_{Y}$ symmetry breaks down to $U(1)_{em}$. As we discuss below, and in Appendix~\ref{app:realvev}, all these VEVs can be taken to be real, which follows 
from the gCP symmetry of the model.
\vspace{0.3em}

\noindent\textbf{Superpotential.} 
The gauge-invariant superpotential for the Higgs sector, consistent 
with the $A_4$, $\mathbb{Z}_2$, and modular weight assignments, is taken to be
\begin{equation}
W = S\!\left(i\lambda\, H_u^T \tau_2 H_d 
     + i\lambda^c H_u^{cT} \tau_2 H_d^c - M^2\right),
\label{eq:Whiggs}
\end{equation}
where $\tau_2$ is the second Pauli matrix. The role singlet $S$ is to enable the breaking of left-right gauge symmetry in the supersymmetric limit. In particular, the condition $F_S=0$ admits a desired supersymmetric minimum with $v_u^{c} = v_d^{c} = M$ and $v_u = v_d = 0$.
The discrete C symmetry interchanges the first two terms of Eq.~\eqref{eq:Whiggs}, which implies $\lambda^c = \lambda.$
Since all the Higgs fields are $A_4$ singlets with $k=0$, the gCP symmetry reduces
to ordinary complex conjugation acting on the scalar fields (see Section~2.4). As a result, all
couplings in the superpotential of Eq.~\eqref{eq:Whiggs} are real:
\begin{equation}
\lambda^c = \lambda = \lambda^* \in \mathbb{R}, \qquad M^2 \in \mathbb{R}.
\end{equation}
\vspace{0.3em}
\noindent\textbf{Scalar potential:} The full scalar potential is given by three terms, $V = V_F + V_D + V_{\rm soft}$, which we write down in turn. 
The $F$-term potential is obtained from $V_F = \sum_i |F_{\phi_i}|^2$ which from
Eq.~\eqref{eq:Whiggs} gives 
\begin{align}
V_F &= \left|i\lambda\, H_u^T \tau_2 H_d 
        + i\lambda\, H_u^{cT} \tau_2 H_d^c - M^2\right|^2 \notag \\
    &\quad + \lambda^2 |S|^2 
      \!\left(H_u^\dagger H_u + H_d^\dagger H_d 
             + H_u^{c\dagger} H_u^c + H_d^{c\dagger} H_d^c\right).
\label{eq:VF}
\end{align}
\vspace{0.15em}
The $D$-term potential arises from each factor of the gauge group. Only the 
Higgs doublets contribute, since $S$ is a gauge singlet, leading to
\begin{align}
V_D &= \frac{g_L^2}{8} \sum_{a=1}^{3} 
        \left|H_u^\dagger \tau_a H_u + H_d^\dagger \tau_a H_d\right|^2 
      + \frac{g_R^2}{8} \sum_{a=1}^{3} 
        \left|H_u^{c\dagger} \tau_a H_u^c + H_d^{c\dagger} \tau_a H_d^c 
        \right|^2 \notag \\
    &\quad + \frac{g_{BL}^2}{8} 
       \left|H_u^\dagger H_u - H_d^\dagger H_d 
             - H_u^{c\dagger} H_u^c + H_d^{c\dagger} H_d^c\right|^2.
\label{eq:VD}
\end{align}
\vspace{0.10em}
The soft SUSY-breaking potential, consistent with all symmetries and with $M^2$, 
$A_\lambda$, $C_\lambda \in \mathbb{R}$ enforced by gCP, is
\begin{align}
V_{\rm soft} &= m_u^2 |H_u|^2 + m_d^2 |H_d|^2 + m_{u^c}^2 |H_u^c|^2 + m_{d^c}^2 |H_d^c|^2 
              + m_S^2 |S|^2 \notag \\
             &\quad + \left[\lambda A_\lambda S 
               \!\left(i H_u^T \tau_2 H_d + i H_u^{cT} \tau_2 H_d^c\right) 
               + \text{h.c.}\right] 
             + \left[\lambda C_\lambda M^2 S + \text{h.c.}\right].
\label{eq:Vsoft}
\end{align}
\vspace{0.10em}The gCP symmetry of the model, together with the left-right symmetry, forces all 
couplings in the potential to be real. This has a direct consequence for the 
vacuum structure: all Higgs VEVs can be taken to be real. The detailed argument, 
which proceeds by parametrizing the VEVs with arbitrary phases, using gauge 
freedom to remove unphysical phase combinations, and then showing that the 
remaining physical phases are driven to zero by the minimization conditions, is 
given in Appendix~\ref{app:realvev}. We therefore take $v_u, v_d, v_u^c, v_d^c, 
v_S \in \mathbb{R}$ throughout this work. A more detailed discussion of the Higgs spectrum in supersymmetric left-right model including the present scenario can be found in Ref.~\cite{Babu:2014vba}.

\subsection{General framework of mass generation}
All chiral fermion masses are generated through the universal seesaw mechanism. In each
fermion sector, the mass matrix has the generic form
\begin{align}
    \mathcal{L}_{\text{mass}} \supset 
\begin{pmatrix}
f & F 
\end{pmatrix}
\begin{pmatrix}
0 & Y_f v_a \\
Y_f^T v_a^c & M_F
\end{pmatrix}
\begin{pmatrix}
f^c \\
F^c
\end{pmatrix}.
\end{align}
Here $f$ and $f^c$ denote the ordinary fermions, while $F$ and $F^c$ are their
heavy vector-like partners. The indices $a=u,d$ refer to the up-type and down-type Higgs doublets, respectively. The matrix $Y_f$ is the Yukawa coupling matrix, $v_a=\langle H_a^0\rangle$ and $v_a^c=\langle H_a^{c0}\rangle$ are the
left- and right-handed Higgs vacuum expectation values, and $M_F$ is the mass matrix for the vector like fermions. The seesaw diagonalization gives a light fermion mass matrix approximately as:
\begin{align}
    m_f^{\text{light}}
    \simeq -v_a v_a^c\,Y_f M_F^{-1}Y_f^T,
\end{align} where we have assumed that
$M_F \gg Y_f v_a,\, Y_f^T v_a^c$.\footnote{The seesaw approximation works well for most fermions. For the top quark, however, it is not accurate, we discuss this in the next section.}

The same structure is repeated across all fermion sectors, but the modular \( A_4 \) symmetry and modular forms determine the flavor structure of the Yukawa couplings. This brings predictivity into the model by reducing the number of arbitrary parameters in the fermion mass matrices.
\section{Implementation of $A_4$ modular symmetry in the quark and lepton sectors}
\label{sec:Implementation}
We now implement the modular \(A_4\) symmetry in the universal seesaw framework. We first construct the quark mass matrices, and then discuss the charged-lepton and neutrino sectors. The independent parameters used in the numerical fit are summarized at the end of each subsection.
\subsection{Quark sector}
\label{sec:QuarksectorUp}
The three families of left-handed quark doublets, $Q_{i}(3,2,1,1/3),$ transform as a triplet under the modular $A_4$ symmetry. Their conjugate counterparts, $Q^c_{i}(\bar3,2,1,-1/3),$ also transform as an $A_4$ triplet. Transformation properties of up-type vector-like quarks \( U_H \) and their conjugates \( U_H^c \) as well as the down- type vector-like quarks \( D_H \) and \( D_H^c \) under $A_4$ are shown in Table~\ref{tab:particles}, which also lists the modular weights assigned for various fields.
\paragraph{Up-type quark sector:}
We first consider the Yukawa couplings of the up-type quark sector. The modular-invariant superpotential takes the form
\begin{align}
W_u =\; &\delta_1 H_u (Q Y^{(2)}_3)_{\mathbf{1}} U_{H1}^c + 
\delta_2 H_u (Q Y^{(2)}_3)_{\mathbf{1}'} U_{H2}^c + 
\delta_3 H_u (Q Y^{(2)}_3)_{\mathbf{1}''} U_{H3}^c \nonumber\\
&+ \delta_1 H_u^c (Q^c Y^{(2)}_3)_{\mathbf{1}} U_{H1} +
\delta_2 H_u^c (Q^c Y^{(2)}_3)_{\mathbf{1}'} U_{H2} +
\delta_3 H_u^c (Q^c Y^{(2)}_3)_{\mathbf{1}''} U_{H3} \nonumber\\
&+ x_u U_{H1} U_{H1}^c + x_u' U_{H2} U_{H3}^c + x_u' U_{H3} U_{H2}^c,
\end{align}
where $Y^{(2)}_3 = (Y_1 \; Y_2 \; Y_3)$ denotes the weight-2 modular form transforming as an \(A_4\) triplet; see Appendix~\ref{app:A4details}. Each \(Y_i\) is a function of the modulus \(\tau\), but we suppress the explicit \(\tau\)-dependence throughout this work. After the breaking of the gauge and modular symmetries, the resulting mass matrix in the \((u,\, U_H)\)--\((u^c,\, U_H^c)\) basis is given by
\begin{equation}
\renewcommand{\arraystretch}{1.2}
M_u =
\begin{pmatrix}
0 & 0 & 0 & v_u \delta_1 Y_1 & v_u \delta_2 Y_2 & v_u \delta_3 Y_3 \\
0 & 0 & 0 & v_u \delta_1 Y_3 & v_u \delta_2 Y_1 & v_u \delta_3 Y_2 \\
0 & 0 & 0 & v_u \delta_1 Y_2 & v_u \delta_2 Y_3 & v_u \delta_3 Y_1 \\
v_u^c \delta_1 Y_1 & v_u^c \delta_1 Y_3 & v_u^c \delta_1 Y_2 & x_u & 0 & 0 \\
v_u^c \delta_2 Y_2 & v_u^c \delta_2 Y_1 & v_u^c \delta_2 Y_3 & 0 & 0 & x_u' \\
v_u^c \delta_3 Y_3 & v_u^c \delta_3 Y_2 & v_u^c \delta_3 Y_1 & 0 & x_u' & 0
\end{pmatrix}.
\label{eq:up_full_mass_matrix}
\end{equation}
The light up-type quark masses arise after integrating out the heavy vector-like states. At leading order, the effective mass matrix can be written as
\begin{align}
   M_u^{\text{light}} \simeq
   -\left(\frac{v_u v_u^c\,\delta_k^{\,2}}{x_u}\right)
   \widehat{Y}_u\,X_u^{-1}\widehat{Y}_u^T,
   \label{eq:Upseesawformula}
\end{align}
where the prefactor $v_u v_u^c\,\delta_k^{\,2}/x_u$ sets the
overall mass scale of the light up-type quarks. Factoring out
$\delta_k$ from the Yukawa matrix, $Y_u=\delta_k\widehat{Y}_u$,
we obtain
\begin{equation}
\renewcommand{\arraystretch}{1.6}
\begin{aligned}
\widehat{Y}_u &=
\begin{pmatrix}
\dfrac{\delta_1}{\delta_k}Y_1 &
\dfrac{\delta_2}{\delta_k}Y_2 &
\dfrac{\delta_3}{\delta_k}Y_3 \\[3pt]
\dfrac{\delta_1}{\delta_k}Y_3 &
\dfrac{\delta_2}{\delta_k}Y_1 &
\dfrac{\delta_3}{\delta_k}Y_2 \\[3pt]
\dfrac{\delta_1}{\delta_k}Y_2 &
\dfrac{\delta_2}{\delta_k}Y_3 &
\dfrac{\delta_3}{\delta_k}Y_1
\end{pmatrix},
\qquad
X_u &=
\begin{pmatrix}
1 & 0 & 0 \\
0 & 0 & \dfrac{x_u'}{x_u} \\[3pt]
0 & \dfrac{x_u'}{x_u} & 0
\end{pmatrix}.
\end{aligned}
\label{eq:Yu-hat}
\end{equation}
In our numerical analysis, we choose $k=3$ for the right-cusp $\tau_R$ solution and $k=1$ for the solution near the cusp
at $i\infty$. The same convention is adopted in the down-quark,
charged-lepton and neutrino sectors.
\paragraph{Top-quark matching and the seesaw approximation:} For the first two generations, the seesaw approximation is reliable because their mixing with the heavy vector-like fermions is small. The top quark requires separate treatment since the top Yukawa coupling is large. The relevant $2\times 2$ mass matrix may be written  (ignoring mixing with lighter families) as 
\begin{equation}
m_t =
\begin{pmatrix}
0 & Y_{33} v_u \\
Y_{33} v_u^c & M_{T}^{0}
\end{pmatrix}.
\end{equation} Here $Y_{33}$ is an unknown Yukawa coupling in the underlying theory. Taking the determinant gives
\begin{equation}
m_t M_T = |Y_{33}|^2 v_u v^c_{u} ,
\end{equation}
where $M_T$ is the physical mass of the heavy top partner. Since $v$ is much smaller than the heavy-sector scales, the heavy mass is approximately
\begin{equation}
M_T \simeq
\sqrt{|M_{T}^{0}|^2+|Y_{33}|^2 (v_{u}^c)^2} .
\end{equation}
Therefore, the top Yukawa coupling at the matching scale is
\begin{equation}
Y_t(\mu_P)
\simeq
\frac{|Y_{33}|^2 v_{u}^c}
{\sqrt{|M_{T}^{0}|^2+|Y_{33}|^2 (v_{u}^c)^2}} .
\end{equation}
This relation shows that $Y_t(\mu_P)$ is always smaller than or equal to $|Y_{33}|$. Since $Y_t(\mu_P)\simeq 0.51$, one needs $|Y_{33}|\gtrsim 0.51$. In the seesaw limit, where $|Y_{33}|v_{u}^c$ is much smaller than $|M_T^{0}|$, the above expression reduces to the usual seesaw form, $Y_t(\mu_P)\simeq |Y_{33}|^2 v_{u}^c/|M_T^{0}|$.
If we require the coupling to remain perturbative, for example $|Y_{33}|\lesssim 1.5$, then reproducing $Y_t(\mu_P)\simeq 0.51$ requires
\begin{equation}
\frac{|Y_{33}|v_{u}^c}{|M_{T}^{0}|}
\gtrsim
\frac{0.51}{1.5}
\simeq 0.34 .
\end{equation}
Thus, the expansion parameter in the top sector is not very small. The seesaw approximation can receive corrections at the level of about ten percent for the top quark. We therefore diagonalize the
full $6\times6$ up-quark mass matrix in our numerical study, with $x_u$ replacing $v_u v_u^c\delta_k^2/x_u$ as a fit parameter.
\paragraph{Down-type quark sector:}
The down-type quark sector follows an analogous structure. The modular-invariant superpotential is given by
\begin{align}
W_d =\; &\gamma_1 H_d (Q Y^{(2)}_3)_{\mathbf{1}} D_{H1}^c + 
\gamma_2 H_d (Q Y^{(2)}_3)_{\mathbf{1}'} D_{H2}^c + 
\gamma_3 H_d (Q Y^{(2)}_3)_{\mathbf{1}''} D_{H3}^c \nonumber\\
&+ \gamma_1 H_d^c (Q^c Y^{(2)}_3)_{\mathbf{1}} D_{H1} +
\gamma_2 H_d^c (Q^c Y^{(2)}_3)_{\mathbf{1}'} D_{H2} +
\gamma_3 H_d^c (Q^c Y^{(2)}_3)_{\mathbf{1}''} D_{H3} \nonumber\\
&+ x_d D_{H1} D_{H1}^c + x_d' D_{H2} D_{H3}^c + x_d' D_{H3} D_{H2}^c.
\end{align}
After symmetry breaking, the mass matrix in the \((d,\, D_H)\)--\((d^c,\, D_H^c)\) basis takes the form
\begin{equation}
\renewcommand{\arraystretch}{1.2}
M_d =
\begin{pmatrix}
0 & 0 & 0 & v_d \gamma_1 Y_1 & v_d \gamma_2 Y_2 & v_d \gamma_3 Y_3 \\
0 & 0 & 0 & v_d \gamma_1 Y_3 & v_d \gamma_2 Y_1 & v_d \gamma_3 Y_2 \\
0 & 0 & 0 & v_d \gamma_1 Y_2 & v_d \gamma_2 Y_3 & v_d \gamma_3 Y_1 \\
v_d^c \gamma_1 Y_1 & v_d^c \gamma_1 Y_3 & v_d^c \gamma_1 Y_2 & x_d & 0 & 0 \\
v_d^c \gamma_2 Y_2 & v_d^c \gamma_2 Y_1 & v_d^c \gamma_2 Y_3 & 0 & 0 & x_d' \\
v_d^c \gamma_3 Y_3 & v_d^c \gamma_3 Y_2 & v_d^c \gamma_3 Y_1 & 0 & x_d' & 0
\end{pmatrix}.
\label{eq:down_full_mass_matrix}
\end{equation}
The light down-quark mass matrix is similarly obtained from
the seesaw formula,
\begin{align}
   M_d^{\text{light}} \simeq
   -\left(\frac{v_d v_d^c\,\gamma_k^{\,2}}{x_d}\right)
   \widehat{Y}_d\,X_d^{-1}\widehat{Y}_d^T,
\end{align}
where $\widehat{Y}_d$ and $X_d$ are obtained from
$\widehat{Y}_u$ and $X_u$ by the replacements
$\delta_i\to\gamma_i$, $x_u\to x_d$ and $x'_u\to x'_d$.
\subsubsection*{Quark sector parameters}
We use the following set of parameters in the numerical analysis
of the quark sector:
\begin{align}
\text{Up:}\quad
& x_u,\qquad
  \frac{\delta_2}{\delta_k},\qquad
  \frac{\delta_\ell}{\delta_k},\qquad
  \frac{x'_u}{x_u}; \nonumber\\
\text{Down:}\quad
& \frac{v_d v_d^c\,\gamma_k^{\,2}}{x_d},\qquad
  \frac{\gamma_2}{\gamma_k},\qquad
  \frac{\gamma_\ell}{\gamma_k},\qquad
  \frac{x'_d}{x_d}; \nonumber\\
\text{Modulus:}\quad
& \Re\tau,\ \Im\tau.
\label{eq:quark-params}
\end{align}
Here $(k,\ell)=(3,1)$ for the right-cusp $\tau_R$ solution
and $(1,3)$ for the solution near the cusp at $i\infty$.
Since we diagonalize the full $6\times6$ up-quark mass matrix,
we take $x_u$ as an independent fit parameter. In the down-quark
sector, the overall mass scale is set by
$v_d v_d^c\,\gamma_k^{\,2}/x_d$.
These are the only two dimensionful parameters in
Eq.~\eqref{eq:quark-params}. Including the two real components
of $\tau$, the quark sector contains ten real parameters.
\subsection{Lepton sector}
\label{sec:lepton_sector}
The lepton doublets $L_i(1,2,1,-1)$ form an \(A_4\) triplet. The anti-lepton fields \(L^c_{i}(1,1,2,+1)\) also form an \(A_4\) triplet. The heavy vector-like charged leptons \( E_H \) and \( E_H^c \) transform as \( \mathbf{1},\, \mathbf{1}'',\, \mathbf{1}' \) singlets under the \( A_4 \) symmetry. Similarly, the heavy neutral fermions \( N_H \) and \( N_H^c \), which participate in the neutrino mass generation, transform as \( A_4 \) singlets in the \( \mathbf{1},\, \mathbf{1}'',\, \mathbf{1}' \) representations. The lepton field assignments under the modular \( A_4 \) symmetry and their modular weights are listed in Table~\ref{tab:particles}.
\subsubsection*{Charged lepton sector}
The superpotential for the charged lepton sector is:
\begin{align}
W_e =\; &\alpha_1 H_d (L Y^{(2)}_3)_{\mathbf{1}} E_{H1}^c + 
\alpha_2 H_d (L Y^{(2)}_3)_{\mathbf{1}'} E_{H2}^c + 
\alpha_3 H_d (L Y^{(2)}_3)_{\mathbf{1}''} E_{H3}^c \nonumber\\
&+ \alpha_1 H_d^c (L^c Y^{(2)}_3)_{\mathbf{1}} E_{H1} +
\alpha_2 H_d^c (L^c Y^{(2)}_3)_{\mathbf{1}'} E_{H2} +
\alpha_3 H_d^c (L^c Y^{(2)}_3)_{\mathbf{1}''} E_{H3} \nonumber\\
&+ x_e E_{H1} E_{H1}^c + x_e' E_{H2} E_{H3}^c + x_e' E_{H3} E_{H2}^c.
\label{eq:superpotentialcharged}
\end{align}
Note that the mass terms $x_e$, $x_e'$ break the $\mathbb{Z}_2$ symmetry listed in Table~\ref{tab:particles} softly. In our setup, these are the only terms which break the $\mathbb{Z}_2$ symmetry softly. The consistency of such a soft breaking scenario has been addressed in Section~\ref{sec:radiative_NNc}.  

The charged lepton mass matrix that follows from Eq.~\eqref{eq:superpotentialcharged} has the form, in the \((e,\, E_H)\)--\((e^c,\, E_H^c)\) basis:
\begin{equation}
\renewcommand{\arraystretch}{1.2}
M_e =
\begin{pmatrix}
0 & 0 & 0 & v_d \alpha_1 Y_1 & v_d \alpha_2 Y_2 & v_d \alpha_3 Y_3 \\
0 & 0 & 0 & v_d \alpha_1 Y_3 & v_d \alpha_2 Y_1 & v_d \alpha_3 Y_2 \\
0 & 0 & 0 & v_d \alpha_1 Y_2 & v_d \alpha_2 Y_3 & v_d \alpha_3 Y_1 \\
v_d^c \alpha_1 Y_1 & v_d^c \alpha_1 Y_3 & v_d^c \alpha_1 Y_2 & x_e & 0 & 0 \\
v_d^c \alpha_2 Y_2 & v_d^c \alpha_2 Y_1 & v_d^c \alpha_2 Y_3 & 0 & 0 & x_e' \\
v_d^c \alpha_3 Y_3 & v_d^c \alpha_3 Y_2 & v_d^c \alpha_3 Y_1 & 0 & x_e' & 0
\end{pmatrix}.
\label{eq:lepton_full_mass_matrix}
\end{equation}
The light charged-lepton mass matrix is similarly obtained
from the seesaw formula,
\begin{align}
   M_e^{\text{light}} \simeq
   -\left(\frac{v_d v_d^c\,\alpha_k^{\,2}}{x_e}\right)
   \widehat{Y}_e\,X_e^{-1}\widehat{Y}_e^T,
\end{align}
where $\widehat{Y}_e$ and $X_e$ are obtained from
$\widehat{Y}_d$ and $X_d$ by the replacements
$\gamma_i\to\alpha_i$, $x_d\to x_e$ and $x'_d\to x'_e$.
\subsubsection*{Neutrino sector} 
We now write down the neutrino mass matrices assuming a softly broken $\mathbb{Z}_2$ symmetry. With this symmetry, the \(12\times 12\) neutrino mass
matrix spanning $(\nu, \nu^c, N_H, N_H^c)$ splits into two \(6\times 6\) block matrices connecting
\(\nu\)--\(N_H^c\) and \(\nu^c\)--\(N_H\). The $\mathbb{Z}_2$ charges of all fields are given in
Table~\ref{tab:particles}.
The superpotential for the neutrino sector compatible with $\mathbb{Z}_2$ symmetry is:
\begin{align}
W_\nu
&= g_i\, H_u\,\big(L\, Y^{(4)}_{\mathbf{3}}\big)_{r}\, \big(N^{c}_{H}\big)_{r}
 \;+\; g_i\, H_u^{c}\,\big(L^{c}\, Y^{(4)}_{\mathbf{3}}\big)_{r}\, \big(N_{H}\big)_{r} \nonumber\\
&\quad +\;\,\Lambda\, Y^{(4)}_{r}\, \big(N^{c}_{H} N^{c}_{H}\big)_{r}
 \;+\;\,\Lambda\, Y^{(4)}_{r}\, \big(N_{H} N_{H}\big)_{r}\,,
 \label{eq:superpotentialNeutrino}
\end{align}
\noindent where \(r\) denotes an \(A_4\) singlet representation, \(r \in \{\mathbf{1},\,\mathbf{1}',\,\mathbf{1}''\}\). The role of the $\mathbb{Z}_2$ symmetry is to forbid the terms $L H_u N_H, L^c H_u^c N_H^c,$ and $N_H N_H^{c}$, which would have been allowed otherwise. By expanding the superpotential of Eq.~\eqref{eq:superpotentialNeutrino}, we obtain the following expression:
\begin{align}
W_\nu =\; & 
g_1 H_u \left[ L_1 Y^{(4)}_{3,1} N_{H1}^c + L_2 Y^{(4)}_{3,3} N_{H1}^c + L_3 Y^{(4)}_{3,2} N_{H1}^c \right] \nonumber \\
&+ g_2 H_u \left[ L_3 Y^{(4)}_{3,3} N_{H2}^c + L_1 Y^{(4)}_{3,2} N_{H2}^c + L_2 Y^{(4)}_{3,1} N_{H2}^c \right] \nonumber \\
&+ g_3 H_u \left[ L_2 Y^{(4)}_{3,2} N_{H3}^c + L_3 Y^{(4)}_{3,1} N_{H3}^c + L_1 Y^{(4)}_{3,3} N_{H3}^c \right] \nonumber \\
&+ g_1 H_u^c \left[ L_1^c Y^{(4)}_{3,1} N_{H1} + L_2^c Y^{(4)}_{3,3} N_{H1} + L_3^c Y^{(4)}_{3,2} N_{H1} \right] \nonumber \\
&+ g_2 H_u^c \left[ L_3^c Y^{(4)}_{3,3} N_{H2} + L_1^c Y^{(4)}_{3,2} N_{H2} + L_2^c Y^{(4)}_{3,1} N_{H2} \right] \nonumber \\
&+ g_3 H_u^c \left[ L_2^c Y^{(4)}_{3,2} N_{H3} + L_3^c Y^{(4)}_{3,1} N_{H3} + L_1^c Y^{(4)}_{3,3} N_{H3} \right] \nonumber \\
&+ \Lambda\, Y^{(4)}_{1} N_{H1}^c N_{H1}^c + \Lambda\, Y^{(4)}_{1'} N_{H1}^c N_{H2}^c + \Lambda\, Y^{(4)}_{1''} N_{H1}^c N_{H3}^c \nonumber \\
&+ \Lambda\, Y^{(4)}_{1'} N_{H2}^c N_{H1}^c + \Lambda\, Y^{(4)}_{1''} N_{H2}^c N_{H2}^c + \Lambda\, Y^{(4)}_{1} N_{H2}^c N_{H3}^c \nonumber \\
&+ \Lambda\, Y^{(4)}_{1''} N_{H3}^c N_{H1}^c + \Lambda\, Y^{(4)}_{1} N_{H3}^c N_{H2}^c + \Lambda\, Y^{(4)}_{1'} N_{H3}^c N_{H3}^c  \nonumber \\
&+ \Lambda\, Y^{(4)}_{1} N_{H1} N_{H1} + \Lambda\, Y^{(4)}_{1'} N_{H1} N_{H2} + \Lambda\, Y^{(4)}_{1''} N_{H1} N_{H3} \nonumber \\
&+ \Lambda\, Y^{(4)}_{1'} N_{H2} N_{H1} + \Lambda\, Y^{(4)}_{1''} N_{H2} N_{H2} + \Lambda\, Y^{(4)}_{1} N_{H2} N_{H3} \nonumber \\
&+ \Lambda\, Y^{(4)}_{1''} N_{H3} N_{H1} + \Lambda\, Y^{(4)}_{1} N_{H3} N_{H2} + \Lambda\, Y^{(4)}_{1'} N_{H3} N_{H3}  \nonumber \\
\end{align}
In the bases \((\nu,\,N_H^c)\) and \((\nu^c,\,N_H)\), the
corresponding \(6\times6\) neutral fermion mass matrices are
{
\renewcommand{\arraystretch}{1.2}
\begin{equation}
\mathcal{M}_{\nu}=
\begin{pmatrix}
0 & m_D^\nu \\
(m_D^\nu)^T & M_R^\nu
\end{pmatrix},
\qquad
\mathcal{M}_{\nu^c}=
\begin{pmatrix}
0 & m_D^{\nu^c} \\
(m_D^{\nu^c})^T & M_R^{\nu^c}
\end{pmatrix}.
\label{eq:nu-nuc-block-matrices}
\end{equation}
}
Here the Dirac and Majorana blocks are
\begin{equation}
m_D^\nu=g_k v_u\widehat{Y}_D,
\qquad
m_D^{\nu^c}=g_k v_u^c\widehat{Y}_D,
\qquad
M_R^\nu=M_R^{\nu^c}=\Lambda Y_R,
\label{eq:nu-block-definitions}
\end{equation}
where, as in the charged-fermion sectors, $k=3$ for the
right-cusp $\tau_R$ solution and $k=1$ for the solution
near the cusp at $i\infty$. Factoring out $g_k$ from the Dirac neutrino Yukawa matrix, we obtain
{
\renewcommand{\arraystretch}{2.0}
\begin{equation}
\widehat{Y}_D =
\begin{pmatrix}
\dfrac{g_1}{g_k}Y^{(4)}_{3,1} &
\dfrac{g_2}{g_k}Y^{(4)}_{3,2} &
\dfrac{g_3}{g_k}Y^{(4)}_{3,3} \\
\dfrac{g_1}{g_k}Y^{(4)}_{3,3} &
\dfrac{g_2}{g_k}Y^{(4)}_{3,1} &
\dfrac{g_3}{g_k}Y^{(4)}_{3,2} \\
\dfrac{g_1}{g_k}Y^{(4)}_{3,2} &
\dfrac{g_2}{g_k}Y^{(4)}_{3,3} &
\dfrac{g_3}{g_k}Y^{(4)}_{3,1}
\end{pmatrix},
\qquad
Y_R =
\begin{pmatrix}
Y^{(4)}_1 & Y^{(4)}_{1'} & Y^{(4)}_{1''} \\
Y^{(4)}_{1'} & Y^{(4)}_{1''} & Y^{(4)}_1 \\
Y^{(4)}_{1''} & Y^{(4)}_1 & Y^{(4)}_{1'}
\end{pmatrix}.
\label{eq:YD-YR-neutrino}
\end{equation}
}
The light neutrino mass matrix is then generated via the
type-I seesaw mechanism,
\begin{equation}
m_{\nu}^{\rm light}
=
-\frac{g_k^2 v_u^2}{\Lambda}\,
\widehat{Y}_D Y_R^{-1}\widehat{Y}_D^T .
\label{eq:light-neutrino-mass}
\end{equation}
For the \(\nu^c\) sector, one obtains
\begin{equation}
m_{\nu^c}
=
-\frac{g_k^2 (v_u^c)^2}{\Lambda}\,
\widehat{Y}_D Y_R^{-1}\widehat{Y}_D^T .
\label{eq:neutrinoC-mass}
\end{equation}
It follows from Eqs.~\eqref{eq:light-neutrino-mass}
and~\eqref{eq:neutrinoC-mass} that the two mass matrices
are proportional,
\begin{equation}
m_{\nu}^{\rm light}
=
\left(\frac{v_u}{v_u^c}\right)^2 m_{\nu^c}.
\end{equation}
We require the right-handed neutral state to be heavier than
the electroweak scale, $m_{\nu^c}\gtrsim 100~{\rm GeV}$.
This gives a lower limit on the left-righty symmetry breaking scale, $v_u^c \gtrsim 3.5\times 10^8~{\rm GeV}$.\footnote{Although we perform the fit at a scale $\mu = 2\times10^{15}~{\rm GeV}$, we use the charged-fermion masses
and CKM parameters evaluated at $M_{\rm GUT}=2\times10^{16}~
{\rm GeV}$ in Ref.~\cite{Antusch:2013jca}, since the running
of the mass ratios and mixing angles over this small interval is
expected to be small.}
\subsection{Consistency of the soft \texorpdfstring{$\mathbb{Z}_2$}{Z2} breaking scheme}
\label{sec:radiative_NNc}

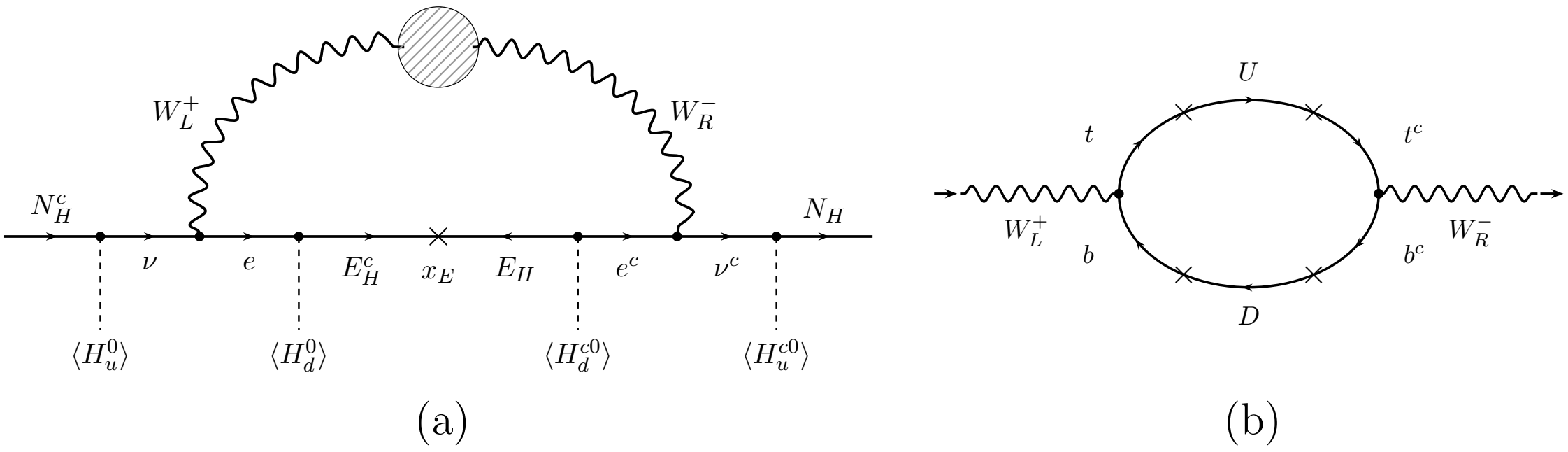
\begin{figure}[t]
\centering

\begin{minipage}[c]{0.55\textwidth}
\centering

\resizebox{1.00\textwidth}{!}{%
\begin{tikzpicture}[scale=1.0, every node/.style={scale=1.18}]

\coordinate (Ncin) at (-4.8, 0);
\coordinate (v1)   at (-3.25, 0);
\coordinate (vW1)  at (-1.65, 0);
\coordinate (v2)   at (-0.05, 0);
\coordinate (vm)   at ( 2.20, 0);
\coordinate (v3)   at ( 4.45, 0);
\coordinate (vW2)  at ( 6.05, 0);
\coordinate (v4)   at ( 7.65, 0);
\coordinate (Nout) at ( 9.20, 0);

\coordinate (blob) at ($(vW1)!0.5!(vW2)+(0,3.05)$);

\draw[ferm] (Ncin) -- (v1);
\node[above=2pt] at ($(Ncin)!0.5!(v1)$) {$N_H^{c}$};

\draw[ferm] (v4) -- (Nout);
\node[above=2pt] at ($(v4)!0.5!(Nout)$) {$N_H$};

\draw[ferm] (v1) -- (vW1);
\node[below=5pt] at ($(v1)!0.5!(vW1)$) {$\nu$};

\draw[ferm] (vW1) -- (v2);
\node[below=5pt] at ($(vW1)!0.5!(v2)$) {$e$};

\draw[ferm] (v2) -- (vm);
\node[below=5pt] at ($(v2)!0.45!(vm)$) {$E_H^{c}$};

\node at (vm) {\Large $\times$};
\node[below=9pt] at (vm) {$x_E$};

\draw[ferm] (v3) -- (vm);
\node[below=5pt] at ($(v3)!0.45!(vm)$) {$E_H$};

\draw[fermrev] (vW2) -- (v3);
\node[below=5pt] at ($(vW2)!0.5!(v3)$) {$e^{c}$};

\draw[ferm] (vW2) -- (v4);
\node[below=5pt] at ($(vW2)!0.5!(v4)$) {$\nu^c$};

\coordinate (blobL) at ($(blob)+(-0.55,0)$);
\coordinate (blobR) at ($(blob)+( 0.55,0)$);

\draw[wiggly]
  (vW1)
  .. controls ($(vW1)+(-0.25,1.65)$) and ($(blobL)+(-2.05,0.05)$)
  .. (blobL);
\node[left=2pt] at ($(vW1)+(0.25,2.0)$) {$W_L^{+}$};

\draw[wiggly]
  (blobR)
  .. controls ($(blobR)+(2.05,0.05)$) and ($(vW2)+(0.25,1.65)$)
  .. (vW2);
\node[right=2pt] at ($(vW2)+(-0.35,2.0)$) {$W_R^{-}$};

\node[hatchblob, minimum size=1.1cm] at (blob) {};

\draw[scal] (v1) -- ++(0,-1.5);
\node[below] at ($(v1)+(0,-1.5)$) {$\langle H_u^{0}\rangle$};

\draw[scal] (v2) -- ++(0,-1.5);
\node[below] at ($(v2)+(0,-1.5)$) {$\langle H_d^{0}\rangle$};

\draw[scal] (v3) -- ++(0,-1.5);
\node[below] at ($(v3)+(0,-1.5)$) {$\langle H_d^{c0}\rangle$};

\draw[scal] (v4) -- ++(0,-1.5);
\node[below] at ($(v4)+(0,-1.5)$) {$\langle H_u^{c0}\rangle$};

\foreach \p in {v1,vW1,v2,v3,vW2,v4}
  \fill (\p) circle (2.2pt);


\end{tikzpicture}
}

\end{minipage}
\hspace{0.015\textwidth}
\begin{minipage}[c]{0.40\textwidth}
\centering

\resizebox{1.00\textwidth}{!}{%
\begin{tikzpicture}[scale=1.0, every node/.style={scale=1.18}]

\def\Rx{2.25}
\def\Ry{1.62}

\coordinate (wR)   at ({\Rx*cos(0)},  {\Ry*sin(0)});
\coordinate (topR) at ({\Rx*cos(60)}, {\Ry*sin(60)});
\coordinate (topL) at ({\Rx*cos(120)},{\Ry*sin(120)});
\coordinate (wL)   at ({\Rx*cos(180)},{\Ry*sin(180)});
\coordinate (botL) at ({\Rx*cos(240)},{\Ry*sin(240)});
\coordinate (botR) at ({\Rx*cos(300)},{\Ry*sin(300)});

\coordinate (labTL) at ({\Rx*1.24*cos(150)},{\Ry*1.28*sin(150)});
\coordinate (labTR) at ({\Rx*1.24*cos(30)}, {\Ry*1.28*sin(30)});
\coordinate (labBL) at ({\Rx*1.24*cos(210)},{\Ry*1.28*sin(210)});
\coordinate (labBR) at ({\Rx*1.24*cos(330)},{\Ry*1.28*sin(330)});

\begin{scope}[x=\Rx cm, y=\Ry cm]
  \draw[ferm] ({cos(180)},{sin(180)}) arc[start angle=180, end angle=120, radius=1];
  \draw[ferm] ({cos(120)},{sin(120)}) arc[start angle=120, end angle=60, radius=1];
  \draw[ferm] ({cos(60)},{sin(60)}) arc[start angle=60, end angle=0, radius=1];
  \draw[ferm] ({cos(0)},{sin(0)}) arc[start angle=0, end angle=-60, radius=1];
  \draw[ferm] ({cos(-60)},{sin(-60)}) arc[start angle=-60, end angle=-120, radius=1];
  \draw[ferm] ({cos(-120)},{sin(-120)}) arc[start angle=-120, end angle=-180, radius=1];
\end{scope}

\node[left=3pt]  at (labTL) {$t$};
\node[above=5pt] at ({0},{\Ry}) {$U$};
\node[right=3pt] at (labTR) {$t^{c}$};
\node[right=3pt] at (labBR) {$b^{c}$};
\node[below=5pt] at ({0},{-\Ry}) {$D$};
\node[left=3pt]  at (labBL) {$b$};

\node at (topL) {\Large $\times$};
\node at (topR) {\Large $\times$};
\node at (botL) {\Large $\times$};
\node at (botR) {\Large $\times$};

\draw[wiggly] (-5.0, 0) -- (wL);
\node[below=6pt] at (-3.85, 0) {$W_L^{+}$};
\draw[-{Stealth[length=6pt]}, very thick] (-5.45, 0) -- (-5.05, 0);

\draw[wiggly] (wR) -- (5.0, 0);
\node[below=6pt] at (3.85, 0) {$W_R^{-}$};
\draw[-{Stealth[length=6pt]}, very thick] (5.05, 0) -- (5.45, 0);

\fill (wL) circle (2.4pt);
\fill (wR) circle (2.4pt);


\end{tikzpicture}
}

\end{minipage}

\vspace{0.15cm}
\noindent
\begin{minipage}{0.55\textwidth}
\centering
{\large (a)}
\end{minipage}
\hspace{0.015\textwidth}
\begin{minipage}{0.40\textwidth}
\centering
{\large (b)}
\end{minipage}

\vspace{0.35cm}

\caption{
\textbf{(a)} Effective contribution to $M_{N_H N_H^c}^{\rm eff}$ generated through the $W_L^+$--$W_R^-$ mixing shown in panel~(b). The circular hatched blob denotes the effective $W_L^+$--$W_R^-$ mixing vertex. The $\times$ on the fermion line denotes the $\mathbb{Z}_2$-odd $E_H E_H^c$ mass insertion.
\textbf{(b)} One-loop diagram inducing $W_L^+$--$W_R^-$ mixing through the
quark universal seesaw.
}
\label{fig:two_loop_NNc}

\end{figure}

The $\mathbb{Z}_2$ assignments forbid a direct $N_H N_H^c$ term at the level of
the renormalizable superpotential. However, the soft $\mathbb{Z}_2$-breaking insertion $m_E\,E_H E_H^c$ (which is necessary for consistent charged lepton phenomenology) induces such a term radiatively. The leading contribution arises at two-loop order.\footnote{A one-loop contribution can arise from a quartic term of the form $(H_u^\dagger H_d)(H_u^{c\dagger}H_d^c)+{\rm
h.c.}$ This term is absent in the supersymmetric scalar potential. The
gauge and modular symmetries would allow this operator, but
supersymmetry prevents it from appearing in the superpotential.} The Feynman diagram is shown in Fig.~\ref{fig:two_loop_NNc}.
The two-loop diagram yields the effective neutral bilinear
\begin{equation}
    \mathcal{L}_{\rm eff} \supset
    -\,m_N^{\rm eff}\,N_H N_H^c + {\rm h.c.},
    \label{eq:Leff_NNc}
\end{equation}
with
\begin{equation}
    m_N^{\rm eff}
    \sim
    \frac{g_L^2\,g_R^2}{2(16\pi^2)^2}\,
    y_t^2\,y_b^2\,y_\nu^2\,y_e^2\,
    \frac{\bigl(v_u\,v_u^c\,v_d\,v_d^c\bigr)^2}
         {M_{W_L}^2\,M_{W_R}^2\,M_{U_H}\,M_{D_H}\,M_N^2}\,
    m_E\,r\,G_{2}(r_{1\ell},r_{2\ell}).
    \label{eq:mNeff}
\end{equation}
Here $y_t$, $y_b$, $y_\nu$, and $y_e$ are the effective Yukawa
couplings of the top quark, bottom quark, neutrino, and charged lepton
sectors respectively, each of which includes the relevant modular form
evaluated at the best-fit modulus $\tau$. Here $M_N$ denotes the
characteristic Majorana mass of the heavy neutral fermions, of order
$\Lambda Y_R$, and $r$ is the mixing factor associated with the
heavy top-quark partner, with $0\leq r\leq 1$. The dimensionless mass
ratios entering the loop function are defined as
\begin{equation}
    r_{1\ell} = \frac{M_{D_H}^2}{M_{E_{H\ell}}^2},
    \qquad
    r_{2\ell} = \frac{M_{U_H}^2}{M_{E_{H\ell}}^2},
    \label{eq:ratios}
\end{equation}
where $\ell=1,2,3$ denotes the heavy vector-like lepton flavor. Here
$M_{U_H}$ and $M_{D_H}$ are the heavy up-type and down-type quark partner
masses, respectively. The function $G_2(r_1,r_2)$ is a dimensionless loop function
analogous to the one evaluated in ref.~\cite{Babu:2022ikf}.

The expression in Eq.~\eqref{eq:mNeff} is suppressed by several
factors. First, the two-loop factor
$g_L^2g_R^2/[2(16\pi^2)^2]\simeq 3.6\times10^{-6}$
for $g_L\simeq g_R\simeq 0.65$ provides strong loop suppression.
Second, the mixing between the ordinary and heavy neutral fermions
introduces an additional suppression factor of
$|y_\nu|^2 v_u v_u^c/M_N^2$ in the seesaw limit.
Furthermore, the contribution is proportional to the
$\mathbb{Z}_2$-breaking mass insertion $m_E$ and vanishes in
the limit of exact $\mathbb{Z}_2$ symmetry. Combining these
effects, $m_N^{\rm eff}$ is expected to be much smaller than
the Majorana scale $\Lambda Y_R$ already present in the heavy
neutral fermion mass matrix. We therefore neglect this
contribution in the global fit.
\subsubsection*{Lepton sector parameters}
We use the following set of parameters in the numerical analysis
of the lepton sector,
\begin{align}
\text{Charged leptons:}\quad
& \frac{v_d v_d^c\,\alpha_k^{\,2}}{x_e},\qquad
  \frac{\alpha_2}{\alpha_k},\qquad
  \frac{\alpha_\ell}{\alpha_k},\qquad
  \frac{x'_e}{x_e}; \nonumber\\
\text{Neutrinos:}\quad
& \frac{v_u^2\,g_k^{\,2}}{\Lambda},\qquad
  \frac{g_2}{g_k},\qquad
  \frac{g_\ell}{g_k}; \nonumber\\
\text{Modulus:}\quad
& \Re\tau,\ \Im\tau.
\label{eq:lepton-params}
\end{align}
As in the quark sector, $(k,\ell)=(3,1)$ for the right-cusp
solution ($\tau_R$) and $(1,3)$ for the solution near the cusp
at $i\infty$. The combinations $v_d v_d^c\,\alpha_k^2/x_e$
and $v_u^2\,g_k^2/\Lambda$ set the overall mass scales of the
charged leptons and light neutrinos, respectively. All other
parameters are dimensionless. Including the two real components
of $\tau$, the lepton sector contains nine real parameters.
\subsection{Global parameter count}

The quark and lepton sectors contain ten and nine real parameters,
respectively. Since the modulus $\tau$ is common to both sectors,
the global fit involves $10+9-2=17$ independent real parameters.
Using the notation of Eqs.~\eqref{eq:quark-params}
and~\eqref{eq:lepton-params}, we collect these parameters into
$P=(P_1,\ldots,P_{17})$, where
\begin{equation}
\begin{aligned}
(P_1,P_2) &=
\left(
\Re\tau,\,
\Im\tau
\right), \\[8pt]
(P_3,\ldots,P_{10}) &=
\left(
x_u,\,
\dfrac{\delta_2}{\delta_k},\,
\dfrac{\delta_\ell}{\delta_k},\,
\dfrac{x'_u}{x_u},\,
\dfrac{v_d v_d^c\,\gamma_k^{\,2}}{x_d},\,
\dfrac{\gamma_2}{\gamma_k},\,
\dfrac{\gamma_\ell}{\gamma_k},\,
\dfrac{x'_d}{x_d}
\right), \\[8pt]
(P_{11},\ldots,P_{17}) &=
\left(
\dfrac{v_d v_d^c\,\alpha_k^{\,2}}{x_e},\,
\dfrac{\alpha_2}{\alpha_k},\,
\dfrac{\alpha_\ell}{\alpha_k},\,
\dfrac{x'_e}{x_e},\,
\dfrac{v_u^2\,g_k^{\,2}}{\Lambda},\,
\dfrac{g_2}{g_k},\,
\dfrac{g_\ell}{g_k}
\right).
\end{aligned}
\label{eq:parameters}
\end{equation}
The four dimensionful parameters $P_3$, $P_7$, $P_{11}$ and
$P_{15}$ are expressed in GeV.

In the next section, we present the results of the separate
quark and lepton fits, followed by a global fit of the 17 real
parameters to 18 observables. The model also predicts the
lightest neutrino mass $m_1$, the effective Majorana mass
$m_{\beta\beta}$ and the leptonic Dirac CP phase
$\delta_{\rm CP}$, none of which enter the fit.
\section{Numerical analysis of the quark and lepton sectors}
\label{sec:results}
The fit is obtained by minimizing
\begin{equation}
  \chi^2(\theta)=
  \sum_{i=1}^{N}
  \left(\frac{f_i(\theta)-y_i}{\sigma_i}\right)^2 ,
  \label{eq:chi2_def}
\end{equation}
where $\theta$ denotes the set of input parameters. Here $f_i(\theta)$ is the
prediction for the $i$th observable, $y_i$ is the corresponding central value,
and $\sigma_i$ is the quoted $1\sigma$ uncertainty. We use the same definition of
$\chi^2$ for the quark-only, lepton-only, and global (quarks plus leptons) fits.
The modulus $\tau$ is restricted to the fundamental domain of $\Gamma_3$,
\begin{equation}
    -\frac{1}{2}\leq \mathrm{Re}\,\tau \leq \frac{1}{2},
    \qquad
    \mathrm{Im}\,\tau>0,
    \qquad
    |\tau|\geq 1 .
    \label{eq:tau_domain_fit}
\end{equation}
In the scan, we keep $\mathfrak{R}\,\tau$ and $\mathfrak{I}\,\tau$ in linear variables. The other positive parameters are written in logarithmic variables,
\begin{equation}
    z_i=\log_{10}p_i ,
\end{equation}
which is convenient because their allowed ranges cover several orders of
magnitude. All parameters are kept inside the chosen scan ranges throughout the
minimization.

The minimization is carried out in three steps. The first step is a global search over the full parameter space; the second step is a local search around the best point found; and the third step is a Markov chain Monte Carlo (MCMC) exploration around the refined best point. 

First, we use Differential Evolution (DE)~\cite{Storn:1997uea} as implemented in the Python package\texttt{SciPy}~\cite{2020SciPy-NMeth}. A population of points is initialized inside the bounded parameter space. New trial points are generated from the differences of current members, using the ``best1bin'' strategy, and each point is scored by its $\chi^2$ value. We use large values of \texttt{maxiter} and \texttt{popsize}, so that the scan can explore the parameter space before settling into good regions.  At this stage we do not use local polishing.

The best point found by DE is then passed to a basin-hopping (BH) search~\cite{Wales_1997, 10.1016/j.amc.2019.02.040}. In this step we make small random moves in the internal variables and then apply a bounded local minimizer, \texttt{L-BFGS-B}, to move to the bottom of the nearby valley. The resulting local minima are accepted or rejected according to the basin-hopping criterion. This step is useful for refining the minimum found by the global scan.

Finally, we perform an MCMC analysis using the
\texttt{emcee} package~\cite{Foreman-Mackey:2012any}. The walkers are initialized with small random displacements
around the best point obtained from the basin-hopping step.
We assume uniform priors in the internal variables within
their allowed ranges. Within these ranges, the log-posterior
probability is given, up to an additive constant, by
\begin{equation}
    \log \mathcal{P}(\theta\mid\mathrm{data})
    = -\frac{1}{2}\chi^2(\theta)+\mathrm{const.}
\end{equation}
After discarding the burn-in samples, we take the sampled
point with the smallest $\chi^2$ as our benchmark point.
The same chains are also used to obtain the one-dimensional
posterior distributions of selected observables.

As discussed in Sec.~\ref{sec:QuarksectorUp}, mixing with the vector-like quarks can give an appreciable correction to the top-quark mass obtained from
the leading seesaw formula. We therefore diagonalize the full
$6\times6$ mass matrix in the up-quark sector. Its three smallest
singular values give $m_u$, $m_c$ and $m_t$, and the doublet
components of the corresponding left-handed states enter the CKM
matrix. For the down quarks, charged leptons and light neutrinos
we use the effective $3\times3$ mass matrices obtained from the
seesaw mechanism.

We first present the quark-only and lepton-only fits for $\tan\beta=5$ in the vicinity of the right cusp $\tau_R$. In these two fits the quark and lepton data determine $\tau$ independently. We then perform a global fit in which all 17 real parameters are varied
simultaneously and the same modulus $\tau$ enters both sectors.
We search for solutions in two regions, one near the right cusp $\tau_R$ and the other towards the cusp $\tau\to i\infty$.
In each region we consider $\tan\beta=5$ and $50$. These two values should cover the phenomenologically viable parameters of MSSM. In all four fits, both the real and imaginary parts of $\tau$ are allowed to vary.

\subsection{Quark-only fit}
\label{sec:QuarkOnly}
We first apply the numerical fit to the quark sector alone. The ten observables used in this fit are
\begin{align}    \theta_{12}^q,\theta_{23}^q,\theta_{13}^q,\delta_{\rm CP}^q,
r_{uc},r_{ct},r_{ds},r_{sb},m_t,m_b,
\end{align}
where $r_{ij}=m_i/m_j$. The inputs are evolved to the \emph{GUT scale}, $M_{\rm GUT}=2\times 10^{16}~{\rm GeV}$, with $M_{\rm SUSY}=10~{\rm TeV}$ and $\tan\beta=5$, following the compilation available in the literature~\cite{Antusch:2013jca}.
For convenience, the experimental best fits and $1\sigma$ errors for $\tan\beta=5$ are collected in Table~\ref{tab:quark_exp_inputs}. For the global fits with $\tan\beta=50$ we take the corresponding inputs from the same reference.
\begin{table}[t]
\centering
\renewcommand{\arraystretch}{1.12}
\begin{tabular}{l@{\qquad}c}
\hline
Observable & Value \\
\hline
$\theta_{12}^q$ & $(2.2740\pm0.007)\times10^{-1}$ \\
$\theta_{23}^q$ & $(4.0000\pm0.06)\times10^{-2}$ \\
$\theta_{13}^q$ & $(3.4900\pm0.130)\times10^{-3}$ \\
$\delta_{\rm CP}^q \,[^\circ]$ & $69.21\pm3.11$ \\
$m_u/m_c$ & $(1.93\pm0.60)\times10^{-3}$ \\
$m_c/m_t$ & $(2.80\pm0.12)\times10^{-3}$ \\
$m_d/m_s$ & $(5.05\pm0.62)\times10^{-2}$ \\
$m_s/m_b$ & $(1.82\pm0.10)\times10^{-2}$ \\
$m_t$ [GeV] & $89.21\pm2.219$ \\
$m_b$ [GeV] & $0.9650\pm0.0110$ \\
\hline
\end{tabular}
\caption{Quark-sector experimental inputs (best fit $\pm 1\sigma$) at the GUT scale.}
\label{tab:quark_exp_inputs}
\end{table}The quark-only fit depends on ten real parameters,
\[
\left\{
\Re\tau,\ \Im\tau,\ x_u,\ 
\frac{\delta_2}{\delta_3},\ 
\frac{\delta_1}{\delta_3},\ 
\frac{x'_u}{x_u},\ 
\frac{v_d v_d^c\,\gamma_3^{\,2}}{x_d},\ 
\frac{\gamma_2}{\gamma_3},\ 
\frac{\gamma_1}{\gamma_3},\ 
\frac{x'_d}{x_d}
\right\}.
\]
These parameters fix the overall seesaw scales and the flavor textures in the up- and
down-quark sectors. The quark-only best-fit parameter values are shown in Table~\ref{tab:quark_only_parameter}. The quark-only fit yields $\mathrm{Re}\,\tau \simeq 0.454$ and
$\mathrm{Im}\,\tau \simeq 0.981$. The corresponding theoretical predictions and pulls are given in Table~\ref{tab:quark_only_pulls}. The three CKM mixing angles and the quark CP phase are reproduced within $0.2\sigma$. The largest contribution to $\chi^2$ comes from $m_d/m_s$, with a pull of $-0.567$, while the remaining observables are reproduced within $0.22\sigma$. The minimum $\chi^2$ in the retained MCMC sample is
\begin{equation}
    \chi^2_{\rm min,quark}=0.466\,.
\end{equation}
\begin{table}[t]
\centering
\renewcommand{\arraystretch}{1.12}
\setlength{\arrayrulewidth}{0.6pt}
\arrayrulecolor{black}
\begin{tabular}{|l|c|}
\hline
\textbf{Parameter} & \textbf{Best fit} \\ \hline\hline

\rowcolor{green!10}
{\color{red!75!black}$\Re\tau$}
& {\color{red!75!black}$0.454$} \\ \hline

\rowcolor{green!10}
{\color{red!75!black}$\Im\tau$}
& {\color{red!75!black}$0.981$} \\ \hline

\rowcolor{green!10}
$x_u\;(10^{15}\,\mathrm{GeV})$
& $5.293$ \\ \hline

\rowcolor{green!10}
$\delta_2/\delta_3$
& $1.641\times10^{-3}$ \\ \hline

\rowcolor{green!10}
$\delta_1/\delta_3$
& $5.783\times10^{-2}$ \\ \hline

\rowcolor{green!10}
$x'_u/x_u$
& $1.850$ \\ \hline

\rowcolor{green!10}
\rule[-1.1em]{0pt}{3em}%
$\displaystyle\frac{v_d v_d^c\,\gamma_3^{\,2}}{x_d}\;(\mathrm{GeV})$
& $2.104$ \\ \hline

\rowcolor{green!10}
$\gamma_2/\gamma_3$
& $2.435\times10^{-2}$ \\ \hline

\rowcolor{green!10}
$\gamma_1/\gamma_3$
& $0.10203$ \\ \hline

\rowcolor{green!10}
$x'_d/x_d$
& $3.950$ \\ \hline
\end{tabular}
\caption{Quark-only fit for the right-cusp $\tau_R$ solution at
$\tan\beta=5$. We factor out $\delta_3$
and $\gamma_3$ from $Y_u$ and $Y_d$, respectively.}
\label{tab:quark_only_parameter}
\end{table}
\begin{table}[t]
\centering
\renewcommand{\arraystretch}{1.12}
\setlength{\arrayrulewidth}{0.6pt}
\arrayrulecolor{black}

\begin{tabular}{|l|c|c|}
\hline
\textbf{Observable} & \textbf{Theory} & \textbf{Pull} \\ \hline
\hline

\rowcolor{blue!10}
$\theta_{12}^q$
& $0.22752$
& $+0.174$ \\
\hline

\rowcolor{blue!10}
$\theta_{23}^q$
& $0.04001$
& $+0.013$ \\
\hline

\rowcolor{blue!10}
$\theta_{13}^q$
& $3.475\times10^{-3}$
& $-0.113$ \\
\hline

\rowcolor{blue!10}
$\delta_{\rm CP}^q$ [$^\circ$]
& $68.912$
& $-0.096$ \\
\hline

\rowcolor{blue!10}
$m_u/m_c$
& $2.059\times10^{-3}$
& $+0.216$ \\
\hline

\rowcolor{blue!10}
$m_c/m_t$
& $2.803\times10^{-3}$
& $+0.029$ \\
\hline

\rowcolor{blue!10}
$m_d/m_s$
& $4.698\times10^{-2}$
& $-0.567$ \\
\hline

\rowcolor{blue!10}
$m_s/m_b$
& $1.841\times10^{-2}$
& $+0.209$ \\
\hline

\rowcolor{blue!10}
$m_t$ [GeV]
& $89.259$
& $+0.021$ \\
\hline

\rowcolor{blue!10}
$m_b$ [GeV]
& $0.96495$
& $-0.004$ \\
\hline
\hline

\multicolumn{3}{|c|}{%
\rule{0pt}{1.2em}%
\textcolor{red!75!black}{%
$\chi^2_{\mathrm{min,\,quark}} = 0.466$}}\\[2pt]
\hline
\end{tabular}

\caption{Quark-sector predictions and pulls for the right-cusp $\tau_R$ solution at $\tan\beta=5$, evaluated at the point
with the lowest $\chi^2$ in the retained quark-only MCMC sample.}
\label{tab:quark_only_pulls}
\end{table}
\subsection{Lepton-only fit}
\label{sec:LeptonOnly}
For the lepton-only fit, we again take $\tan\beta=5$ and
vary $\tau$ in the vicinity of the right cusp $\tau_R$. We fit the charged-lepton inputs 
$\{m_\tau,\, m_e/m_\mu,\, m_\mu/m_\tau\}$ 
at the same high scale used for the quarks~\cite{Antusch:2013jca}. For the neutrino sector we use the normal-ordering oscillation inputs
\[
\{\Delta m_{21}^2,\ \sin^2\theta_{12},\ \Delta m_{31}^2,\ \sin^2\theta_{13},\ \sin^2\theta_{23}\}
\]
from \textbf{NuFIT~6}~\cite{Esteban:2024eli}. Tables~\ref{tab:lep_exp_ch} and \ref{tab:lep_exp_nu} summarize the $1\sigma$ inputs used in the run.\footnote{The first JUNO results mainly improve the precision of the solar parameters $\Delta m_{21}^2$ and $\sin^2\theta_{12}$. A recent post-JUNO update finds $\Delta m_{21}^2/10^{-5}{\rm eV}^2=7.48\pm0.10$ and $\sin^2\theta_{12}=0.3085\pm0.0073$~\cite{Capozzi:2025ovi}. Since the
central values remain close to the NuFIT~6 inputs used here, we do not perform
a separate JUNO-updated fit.}
\begin{table}[t]
\centering
\renewcommand{\arraystretch}{1.12}
\begin{tabular}{l@{\qquad}c}
\hline
Observable & Value \\
\hline
$m_\tau$ [GeV] & $1.2930\pm0.0070$ \\
$m_e/m_\mu$ & $(4.7400\pm0.0400)\times10^{-3}$ \\
$m_\mu/m_\tau$ & $(5.8800\pm0.0500)\times10^{-2}$ \\
\hline
\end{tabular}
\caption{Charged-lepton experimental inputs (best fit $\pm1\sigma$).}
\label{tab:lep_exp_ch}
\end{table}
\begin{table}[t]
\centering
\renewcommand{\arraystretch}{1.12}
\begin{tabular}{l@{\qquad}c}
\hline
Observable & Value \\
\hline
$\Delta m_{21}^2\,[10^{-5}\,\mathrm{eV}^2]$ & $7.49\pm0.19$ \\
$\sin^2\theta_{12}$ & $0.308\pm0.0115$ \\
$\Delta m_{31}^2\,[10^{-3}\,\mathrm{eV}^2]$ & $2.513\pm0.020$ \\
$\sin^2\theta_{13}$ & $(2.215\pm0.057)\times10^{-2}$ \\
$\sin^2\theta_{23}$ & $0.470\pm0.015$ \\
\hline
\end{tabular}
\caption{Neutrino experimental inputs (NuFIT\,6, NO, best fit $\pm1\sigma$).}
\label{tab:lep_exp_nu}
\end{table}
The lepton-only fit contains nine real parameters,
\[
\left\{
\Re\tau,\ \Im\tau,\ 
\frac{v_d v_d^c\,\alpha_3^{\,2}}{x_e},\ 
\frac{\alpha_2}{\alpha_3},\ 
\frac{\alpha_1}{\alpha_3},\ 
\frac{x'_e}{x_e},\ 
\frac{v_u^{2}\,g_3^{\,2}}{\Lambda},\ 
\frac{g_2}{g_3},\ 
\frac{g_1}{g_3}
\right\},
\]
where we have factored out $\alpha_3$ and $g_3$ from the
charged-lepton and neutrino Yukawa matrices, respectively.
The best-fit values from this lepton-only scan are shown in Table~\ref{tab:lepton_only_parameter}. The fit prefers a value of $\mathrm{Im}\,\tau$ close to the one found in the quark-only fit.
Using the parameters in Table~\ref{tab:lepton_only_parameter}, the predicted charged-lepton and neutrino observables are shown in Table~\ref{tab:lepton_only_pulls}. All eight observables are reproduced within $0.2\sigma$. The largest pulls in the charged-lepton and neutrino sectors
are $+0.190$ for $m_\mu/m_\tau$ and $-0.143$ for
$\sin^2\theta_{13}$, respectively. The minimum $\chi^2$ in
the retained MCMC sample is
\begin{equation}
    \chi^2_{\rm min,lepton}=0.111\,.
\end{equation}
Thus the lepton sector can be fitted very well with the chosen texture, using the modulus for the charged-lepton and neutrino parts.
\begin{table}[t]
\centering
\renewcommand{\arraystretch}{1.12}
\setlength{\arrayrulewidth}{0.6pt}
\arrayrulecolor{black}

\begin{tabular}{|l|c|}
\hline
\textbf{Parameter} & \textbf{Best fit (MCMC)} \\ \hline
\hline

\rowcolor{cyan!10}
{\color{red!75!black}$\Re\tau$}
& {\color{red!75!black}$0.455$} \\ \hline

\rowcolor{cyan!10}
{\color{red!75!black}$\Im\tau$}
& {\color{red!75!black}$0.983$} \\ \hline

\rowcolor{cyan!10}
\rule[-1.1em]{0pt}{3em}%
$\displaystyle\frac{v_d v_d^c\,\alpha_3^{\,2}}{x_e}
\;(\mathrm{GeV})$
& $3.420\times10^{-3}$ \\ \hline

\rowcolor{cyan!10}
$\alpha_2/\alpha_3$
& $0.260$ \\ \hline

\rowcolor{cyan!10}
$\alpha_1/\alpha_3$
& $0.232$ \\ \hline

\rowcolor{cyan!10}
$x'_e/x_e$
& $3.978\times10^{-3}$ \\ \hline

\rowcolor{cyan!10}
\rule[-1.1em]{0pt}{3em}%
$\displaystyle\frac{v_u^{2}\,g_3^{\,2}}{\Lambda}
\;(\mathrm{GeV})$
& $2.998\times10^{-11}$ \\ \hline

\rowcolor{cyan!10}
$g_2/g_3$
& $0.461$ \\ \hline

\rowcolor{cyan!10}
$g_1/g_3$
& $0.304$ \\ \hline

\end{tabular}
\caption{Lepton-only fit for the right-cusp $\tau_R$ solution
at $\tan\beta=5$. The minimum $\chi^2$ in the retained MCMC
sample is $0.111$. We factor out $\alpha_3$ and $g_3$ from
the charged-lepton and neutrino Yukawa matrices, respectively.}
\label{tab:lepton_only_parameter}
\end{table}
\begin{table}[t]
\centering
\renewcommand{\arraystretch}{1.12}
\setlength{\arrayrulewidth}{0.6pt}
\arrayrulecolor{black}

\begin{tabular}{|l|c|c|}
\hline
\textbf{Observable} & \textbf{Theory} & \textbf{Pull} \\ \hline
\hline

\rowcolor{green!10}
$m_\tau$ [GeV]
& $1.292$
& $-0.101$ \\
\hline

\rowcolor{green!10}
$m_e/m_\mu$
& $4.737\times10^{-3}$
& $-0.063$ \\
\hline

\rowcolor{green!10}
$m_\mu/m_\tau$
& $5.890\times10^{-2}$
& $+0.190$ \\
\hline

\rowcolor{cyan!10}
$\Delta m_{21}^2\;[10^{-5}\,\mathrm{eV}^2]$
& $7.472$
& $-0.092$ \\
\hline

\rowcolor{cyan!10}
$\sin^2\theta_{12}$
& $0.307$
& $-0.068$ \\
\hline

\rowcolor{cyan!10}
$\Delta m_{31}^2\;[10^{-3}\,\mathrm{eV}^2]$
& $2.510$
& $-0.135$ \\
\hline

\rowcolor{cyan!10}
$\sin^2\theta_{13}$
& $2.207\times10^{-2}$
& $-0.143$ \\
\hline

\rowcolor{cyan!10}
$\sin^2\theta_{23}$
& $0.469$
& $-0.092$ \\
\hline
\hline

\multicolumn{3}{|c|}{%
\rule{0pt}{1.2em}%
\textcolor{red!75!black}{%
$\chi^2_{\mathrm{min,\,lepton}} = 0.111$}}\\[2pt]
\hline

\end{tabular}

\caption{Lepton-sector predictions and pulls for the right-cusp $\tau_R$ solution at $\tan\beta=5$, evaluated at the point
with the lowest $\chi^2$ in the retained lepton-only MCMC sample.}
\label{tab:lepton_only_pulls}
\end{table}
\subsection{Global fit to quark and lepton observables}
\label{sec:GlobalFit}
In the global fit, we fit the quark and lepton observables simultaneously with a common modulus $\tau$ by scanning all $17$ parameters. We started the analysis by applying Differential Evolution (DE) within a broad parameter space, then performed local hopping and polishing around the most promising basins. Finally, we refined the global minimum using an MCMC method to ensure precision.

Table~\ref{tab:globalparm} presents the best-fit values of the 17 model parameters for both the right-cusp $\tau_R$ solution and the $i\infty$ solution, for $\tan\beta=5$ and $50$. The corresponding observables and their individual pulls are listed
in Tables~\ref{tab:globalobs_omega} and~\ref{tab:globalobs_infty}.
In both tables, the upper entry corresponds to $\tan\beta=5$ and
the lower entry in parentheses to $\tan\beta=50$. We follow the
same ordering throughout the discussion below. We denote the
lowest values of $\chi^2$ obtained from the MCMC analysis for
the two solutions by $\chi^2_R$ and $\chi^2_{\infty}$,
respectively.

\paragraph{The right-cusp $\tau_R$ solution.}
For the two values of $\tan\beta$, we obtain
\begin{equation}
    \begin{aligned}
        \tan\beta=5:\quad
        &\tau_{\rm fit}\simeq 0.456+0.984\,i,
        &\chi^2_R &= 2.866,\\
        \tan\beta=50:\quad
        &\tau_{\rm fit}\simeq 0.455+0.985\,i,
        &\chi^2_R &= 3.487.
    \end{aligned}
    \label{eq:fit-omega}
\end{equation}
All 18 observables are reproduced within $1\sigma$ of their
respective input values in both fits. The largest contribution
to $\chi^2_R$ comes from the smallest CKM mixing angle,
$\theta_{13}^q$, for which we obtain $3.371\times10^{-3}$ and
$3.238\times10^{-3}$, with corresponding pulls of $-0.918$
and $-0.852$. The quark CP-violating phase is also well
reproduced, with $\delta_{\rm CP}^q=70.003^\circ$ and
$68.804^\circ$, respectively.

\paragraph{The $i\infty$ solution.}
For this solution, we find
\begin{equation}
    \begin{aligned}
        \tan\beta=5:\quad
        &\tau_{\rm fit}\simeq -0.094+2.122\,i,
        &\chi^2_{\infty} &= 3.115,\\
        \tan\beta=50:\quad
        &\tau_{\rm fit}\simeq -0.091+2.130\,i,
        &\chi^2_{\infty} &= 3.538.
    \end{aligned}
    \label{eq:fit-infty}
\end{equation}
In both fits, the largest contribution to $\chi^2_{\infty}$
comes from the quark mass ratio $m_d/m_s$, with pulls of
$-1.170$ and $-1.213$, respectively. All other observables
are reproduced within $1\sigma$ of their input values.
In particular, the agreement with $\theta_{13}^q$ improves
compared with the $\tau_R$ solution, with pulls of $-0.053$
and $+0.136$, respectively.

Changing $\tan\beta$ has little effect on the fitted modulus
within either region. The values of the mass parameters, however,
can differ appreciably. For example, near the right-cusp $\tau_R$ the fitted $x_u$
increases from $5.173\times10^{15}\,{\rm GeV}$ to
$5.832\times10^{15}\,{\rm GeV}$ as $\tan\beta$ increases from $5$
to $50$. For the solution near the cusp at $i\infty$, the corresponding values are $3.948\times10^{15}\,{\rm GeV}$ and
$4.603\times10^{15}\,{\rm GeV}$, respectively.
The ratio $x'_u/x_u$ depends more strongly on the region of $\tau$.
It is close to $1.9$ in both fits for the right-cusp solution
($\tau_R$), whereas for the solution near the cusp at $i\infty$,
it takes the values $8.647$ and $7.288$ for $\tan\beta=5$ and
$50$, respectively. In the lepton sector all eight pulls are smaller than unity in
magnitude in each of the four global fits. The largest is $+0.767$, for
$\Delta m_{31}^2$ at $\tan\beta=50$ towards the cusp at $i\infty$. The fitted parameter values, the corresponding modular forms, and the explicit mass matrices at the best-fit point are collected in Appendix~\ref{app:Modeldetails}.
These results show that a single framework with $17$ real parameters can successfully describe quark and lepton data at the same time with a single modulus $\tau$.
\begin{table}[t]
\centering
\renewcommand{\arraystretch}{1.2}
\setlength{\extrarowheight}{3pt}
\setlength{\tabcolsep}{0.7em}
\setlength{\arrayrulewidth}{0.55pt}

\definecolor{sectTau}{RGB}{255,248,220}
\definecolor{sectBlockA}{RGB}{232,242,255}
\definecolor{sectBlockB}{RGB}{234,255,234}
\definecolor{fitBlue}{RGB}{0,65,175}

\newcommand{\fitStrut}{\rule[-1.15em]{0pt}{3.05em}}
\newcommand{\fitSci}[2]{#1\times 10^{#2}}

\resizebox{\linewidth}{!}{%
\begin{tabular}{|l|*{2}{>{$}c<{$}|>{$\color{fitBlue}}c<{$}|}}
\hline
\multirow{3}{*}{\textbf{Parameter}}
& \multicolumn{2}{c|}{\textbf{Right-cusp $\tau_R$ solution}}
& \multicolumn{2}{c|}{\textbf{ $i\infty$ solution}} \\
& \multicolumn{2}{c|}{$(k,\ell)=(3,1)$}
& \multicolumn{2}{c|}{$(k,\ell)=(1,3)$} \\
\cline{2-5}
& \tan\beta=5 & \tan\beta=50 & \tan\beta=5 & \tan\beta=50 \\
\hline\hline

\rowcolor{sectTau}
{\color{red!75!black}$\Re\tau$}
& 0.456 & 0.455 & -0.094 & -0.091 \\
\hline
\rowcolor{sectTau}
{\color{red!75!black}$\Im\tau$}
& 0.984 & 0.985 & 2.122 & 2.130 \\
\hline\hline

\rowcolor{sectBlockA}
$x_u\;(10^{15}\,\mathrm{GeV})$
& 5.173 & 5.832 & 3.948 & 4.603 \\
\hline
\rowcolor{sectBlockA}
$\delta_2/\delta_k$
& \fitSci{1.661}{-3} & \fitSci{1.621}{-3} & 1.185 & 1.099 \\
\hline
\rowcolor{sectBlockA}
$\delta_\ell/\delta_k$
& \fitSci{5.706}{-2} & \fitSci{5.557}{-2}
& \fitSci{8.253}{-4} & \fitSci{7.979}{-4} \\
\hline
\rowcolor{sectBlockA}
$x'_u/x_u$
& 1.902 & 1.891 & 8.647 & 7.288 \\
\hline
\rowcolor{sectBlockA}
\fitStrut$\displaystyle\frac{v_d v_d^c\,\gamma_k^{\,2}}{x_d}\;(\mathrm{GeV})$
& 2.138 & 2.947 & 0.719 & 0.960 \\
\hline
\rowcolor{sectBlockA}
$\gamma_2/\gamma_k$
& \fitSci{2.458}{-2} & \fitSci{2.329}{-2}
& \fitSci{2.352}{-3} & \fitSci{2.070}{-3} \\
\hline
\rowcolor{sectBlockA}
$\gamma_\ell/\gamma_k$
& 0.102 & 0.096 & \fitSci{2.386}{-3} & \fitSci{2.209}{-3} \\
\hline
\rowcolor{sectBlockA}
$x'_d/x_d$
& 3.998 & 4.067 & \fitSci{9.516}{-4} & \fitSci{8.685}{-4} \\
\hline\hline

\rowcolor{sectBlockB}
\fitStrut$\displaystyle\frac{v_d v_d^c\,\alpha_k^{\,2}}{x_e}\;(\mathrm{GeV})$
& \fitSci{3.498}{-3} & \fitSci{4.786}{-3} & 0.723 & 0.983 \\
\hline
\rowcolor{sectBlockB}
$\alpha_2/\alpha_k$
& 0.262 & 0.242 & 12.239 & 12.783 \\
\hline
\rowcolor{sectBlockB}
$\alpha_\ell/\alpha_k$
& 0.227 & 0.213 & \fitSci{9.692}{-3} & \fitSci{9.644}{-3} \\
\hline
\rowcolor{sectBlockB}
$x'_e/x_e$
& \fitSci{4.053}{-3} & \fitSci{3.994}{-3} & 12.291 & 14.399 \\
\hline
\rowcolor{sectBlockB}
\fitStrut$\displaystyle\frac{v_u^2\,g_k^{\,2}}{\Lambda}\;(10^{-11}\,\mathrm{GeV})$
& 3.009 & 3.003 & 4.939 & 4.962 \\
\hline
\rowcolor{sectBlockB}
$g_2/g_k$
& 0.464 & 0.456 & 0.867 & 0.860 \\
\hline
\rowcolor{sectBlockB}
$g_\ell/g_k$
& 0.298 & 0.307 & 0.130 & 0.136 \\
\hline
\end{tabular}%
}

\caption{Best-fit values of the 17 model parameters near the right cusp $\tau_R=\tfrac{1}{2}+i\tfrac{\sqrt{3}}{2}$ and the cusp at $i\infty$.
The index $k$ labels the Yukawa coupling factored out in each sector. Black and blue entries correspond to $\tan\beta=5$ and $\tan\beta=50$,
respectively. The cream, light blue and light green rows denote the modulus, quark parameters, and lepton parameters, respectively.}
\label{tab:globalparm}
\label{tab:globalparm_infty}
\end{table}
\begin{table}[t]
\centering
\renewcommand{\arraystretch}{1.2}
\setlength{\extrarowheight}{3pt}
\setlength{\tabcolsep}{0.95em}
\setlength{\arrayrulewidth}{0.55pt}

\definecolor{obsQuark}{RGB}{232,242,255}
\definecolor{obsLepton}{RGB}{234,255,234}
\definecolor{obsTotal}{RGB}{255,248,220}
\definecolor{obsOmegaBlue}{RGB}{0,65,175}

\newcommand{\omegaObsPair}[2]{%
  \rule[-1.07em]{0pt}{2.64em}%
  \ensuremath{\vcenter{\hbox{\shortstack[c]{%
    \textcolor{black}{$\vphantom{(}{#1}$}\\%
    \textcolor{obsOmegaBlue}{$(#2)$}}}}}}

\newcommand{\omegaObsHPD}[4]{%
  \omegaObsPair{[#1,\,#2]}{[#3,\,#4]}}

\resizebox*{!}{0.80\textheight}{%
\begin{tabular}{|l|c|c|c|}
\hline

\rowcolor{black!8}
\multicolumn{4}{|c|}{%
    \rule[-0.5em]{0pt}{2.0em}%
    \large\bfseries\boldmath
    Global fit for the right cusp $\tau_R$ solution
} \\
\hline

\rowcolor{white}
\textbf{Observable}
& \textbf{Best-fit value}
& \textbf{$2\sigma$ HPD}
& \textbf{Pull} \\
\hline


\rowcolor{obsQuark}
$\theta_{12}^{q}$
& \omegaObsPair{0.227}{0.228}
& \omegaObsHPD{0.226}{0.229}{0.226}{0.229}
& \omegaObsPair{-0.250}{+0.419} \\
\hline

\rowcolor{obsQuark}
$\theta_{23}^{q}$
& \omegaObsPair{0.040}{0.038}
& \omegaObsHPD{0.039}{0.041}{0.037}{0.040}
& \omegaObsPair{+0.449}{-0.069} \\
\hline

\rowcolor{obsQuark}
$10^{3}\,\theta_{13}^{q}$
& \omegaObsPair{3.371}{3.238}
& \omegaObsHPD{3.187}{3.661}{3.036}{3.469}
& \omegaObsPair{-0.918}{-0.852} \\
\hline

\rowcolor{obsQuark}
$\delta_{\mathrm{CP}}^{q}\;[{}^\circ]$
& \omegaObsPair{70.003}{68.804}
& \omegaObsHPD{62.271}{74.559}{61.912}{74.632}
& \omegaObsPair{+0.255}{-0.131} \\
\hline

\rowcolor{obsQuark}
$10^{3}\,m_u/m_c$
& \omegaObsPair{2.047}{2.054}
& \omegaObsHPD{0.670}{3.071}{0.830}{3.105}
& \omegaObsPair{+0.196}{+0.206} \\
\hline

\rowcolor{obsQuark}
$10^{3}\,m_c/m_t$
& \omegaObsPair{2.841}{2.683}
& \omegaObsHPD{2.556}{3.034}{2.434}{2.920}
& \omegaObsPair{+0.338}{-0.057} \\
\hline

\rowcolor{obsQuark}
$10^{2}\,m_d/m_s$
& \omegaObsPair{4.662}{4.628}
& \omegaObsHPD{3.892}{5.107}{3.976}{5.070}
& \omegaObsPair{-0.626}{-0.680} \\
\hline

\rowcolor{obsQuark}
$10^{2}\,m_s/m_b$
& \omegaObsPair{1.880}{1.687}
& \omegaObsHPD{1.692}{2.042}{1.527}{1.839}
& \omegaObsPair{+0.598}{+0.838} \\
\hline

\rowcolor{obsQuark}
$m_t\;[\mathrm{GeV}]$
& \omegaObsPair{88.561}{91.659}
& \omegaObsHPD{84.645}{93.656}{88.019}{97.400}
& \omegaObsPair{-0.294}{-0.486} \\
\hline

\rowcolor{obsQuark}
$m_b\;[\mathrm{GeV}]$
& \omegaObsPair{0.965}{1.306}
& \omegaObsHPD{0.942}{0.987}{1.258}{1.351}
& \omegaObsPair{+0.002}{+0.058} \\
\hline\hline


\rowcolor{obsLepton}
$m_\tau\;[\mathrm{GeV}]$
& \omegaObsPair{1.295}{1.790}
& \omegaObsHPD{1.279}{1.306}{1.755}{1.820}
& \omegaObsPair{+0.287}{+0.131} \\
\hline

\rowcolor{obsLepton}
$10^{3}\,m_e/m_\mu$
& \omegaObsPair{4.719}{4.728}
& \omegaObsHPD{4.659}{4.819}{4.651}{4.806}
& \omegaObsPair{-0.528}{-0.043} \\
\hline

\rowcolor{obsLepton}
$10^{2}\,m_\mu/m_\tau$
& \omegaObsPair{5.877}{5.068}
& \omegaObsHPD{5.777}{5.981}{4.968}{5.168}
& \omegaObsPair{-0.059}{-0.046} \\
\hline


\rowcolor{obsLepton}
$\Delta m_{21}^{2}\;[10^{-5}\,\mathrm{eV}^{2}]$
& \omegaObsPair{7.515}{7.404}
& \omegaObsHPD{7.094}{7.850}{7.087}{7.852}
& \omegaObsPair{+0.130}{-0.452} \\
\hline

\rowcolor{obsLepton}
$\sin^{2}\theta_{12}$
& \omegaObsPair{0.312}{0.307}
& \omegaObsHPD{0.284}{0.329}{0.283}{0.328}
& \omegaObsPair{+0.343}{-0.107} \\
\hline

\rowcolor{obsLepton}
$\Delta m_{31}^{2}\;[10^{-3}\,\mathrm{eV}^{2}]$
& \omegaObsPair{2.509}{2.500}
& \omegaObsHPD{2.473}{2.553}{2.473}{2.552}
& \omegaObsPair{-0.187}{-0.671} \\
\hline

\rowcolor{obsLepton}
$10^{2}\,\sin^{2}\theta_{13}$
& \omegaObsPair{2.194}{2.197}
& \omegaObsHPD{2.114}{2.339}{2.118}{2.339}
& \omegaObsPair{-0.368}{-0.310} \\
\hline

\rowcolor{obsLepton}
$\sin^{2}\theta_{23}$
& \omegaObsPair{0.467}{0.461}
& \omegaObsHPD{0.442}{0.484}{0.439}{0.479}
& \omegaObsPair{-0.185}{-0.576} \\
\hline\hline


\rowcolor{obsTotal}
\multicolumn{4}{|c|}{%
  $\chi^2_{\min,\mathrm{total}}\simeq{}$\,
  \omegaObsPair{2.866}{3.487}} \\
\hline

\end{tabular}%
}

\caption{Best-fit values, $2\sigma$ highest posterior density (HPD)
intervals and signed pulls from the global fit for the $\tau_R$
solution. The upper entry in each cell corresponds to $\tan\beta=5$
(black) and the lower entry to $\tan\beta=50$
\textcolor{obsOmegaBlue}{(blue, in parentheses)}.
The light blue and light green rows denote the quark and lepton
observables, respectively. The cream row gives the total $\chi^2$
calculated before rounding the individual pulls.}
\label{tab:globalobs_omega}
\end{table}
\begin{table}[t]
\centering
\renewcommand{\arraystretch}{1.2}
\setlength{\extrarowheight}{3pt}
\setlength{\tabcolsep}{0.95em}
\setlength{\arrayrulewidth}{0.55pt}

\definecolor{obsQuark}{RGB}{232,242,255}
\definecolor{obsLepton}{RGB}{234,255,234}
\definecolor{obsTotal}{RGB}{255,248,220}
\definecolor{obsInftyBlue}{RGB}{0,65,175}

\newcommand{\inftyObsPair}[2]{%
  \rule[-1.07em]{0pt}{2.64em}%
  \ensuremath{\vcenter{\hbox{\shortstack[c]{%
    \textcolor{black}{$\vphantom{(}{#1}$}\\%
    \textcolor{obsInftyBlue}{$(#2)$}}}}}}

\newcommand{\inftyObsHPD}[4]{%
  \inftyObsPair{[#1,\,#2]}{[#3,\,#4]}}

\resizebox*{!}{0.80\textheight}{%
\begin{tabular}{|l|c|c|c|}
\hline


\rowcolor{black!8}
\multicolumn{4}{|c|}{%
    \rule[-0.5em]{0pt}{2.0em}%
    \large\bfseries\boldmath
    Global fit for the $i\infty$ solution
} \\
\hline

\rowcolor{white}
\textbf{Observable}
& \textbf{Best-fit value}
& \textbf{$2\sigma$ HPD}
& \textbf{Pull} \\
\hline


\rowcolor{obsQuark}
$\theta_{12}^{q}$
& \inftyObsPair{0.228}{0.227}
& \inftyObsHPD{0.226}{0.229}{0.226}{0.229}
& \inftyObsPair{+0.366}{-0.390} \\
\hline

\rowcolor{obsQuark}
$\theta_{23}^{q}$
& \inftyObsPair{0.040}{0.038}
& \inftyObsHPD{0.039}{0.041}{0.037}{0.040}
& \inftyObsPair{+0.244}{-0.107} \\
\hline

\rowcolor{obsQuark}
$10^{3}\,\theta_{13}^{q}$
& \inftyObsPair{3.483}{3.356}
& \inftyObsHPD{3.201}{3.716}{3.083}{3.558}
& \inftyObsPair{-0.053}{+0.136} \\
\hline

\rowcolor{obsQuark}
$\delta_{\mathrm{CP}}^{q}\;[{}^\circ]$
& \inftyObsPair{69.276}{67.504}
& \inftyObsHPD{63.941}{76.259}{63.719}{76.260}
& \inftyObsPair{+0.021}{-0.548} \\
\hline

\rowcolor{obsQuark}
$10^{3}\,m_u/m_c$
& \inftyObsPair{2.043}{2.335}
& \inftyObsHPD{1.132}{2.776}{1.133}{2.691}
& \inftyObsPair{+0.189}{+0.675} \\
\hline

\rowcolor{obsQuark}
$10^{3}\,m_c/m_t$
& \inftyObsPair{2.708}{2.665}
& \inftyObsHPD{2.540}{3.029}{2.431}{2.909}
& \inftyObsPair{-0.769}{-0.205} \\
\hline

\rowcolor{obsQuark}
$10^{2}\,m_d/m_s$
& \inftyObsPair{4.325}{4.298}
& \inftyObsHPD{3.540}{4.639}{3.466}{4.628}
& \inftyObsPair{-1.170}{-1.213} \\
\hline

\rowcolor{obsQuark}
$10^{2}\,m_s/m_b$
& \inftyObsPair{1.821}{1.604}
& \inftyObsHPD{1.617}{2.014}{1.425}{1.789}
& \inftyObsPair{+0.008}{-0.067} \\
\hline

\rowcolor{obsQuark}
$m_t\;[\mathrm{GeV}]$
& \inftyObsPair{89.493}{92.035}
& \inftyObsHPD{84.541}{93.428}{88.039}{97.404}
& \inftyObsPair{+0.126}{-0.326} \\
\hline

\rowcolor{obsQuark}
$m_b\;[\mathrm{GeV}]$
& \inftyObsPair{0.965}{1.304}
& \inftyObsHPD{0.942}{0.987}{1.259}{1.351}
& \inftyObsPair{-0.009}{-0.034} \\
\hline\hline


\rowcolor{obsLepton}
$m_\tau\;[\mathrm{GeV}]$
& \inftyObsPair{1.292}{1.790}
& \inftyObsHPD{1.280}{1.307}{1.755}{1.819}
& \inftyObsPair{-0.212}{+0.129} \\
\hline

\rowcolor{obsLepton}
$10^{3}\,m_e/m_\mu$
& \inftyObsPair{4.748}{4.728}
& \inftyObsHPD{4.660}{4.818}{4.649}{4.808}
& \inftyObsPair{+0.206}{-0.047} \\
\hline

\rowcolor{obsLepton}
$10^{2}\,m_\mu/m_\tau$
& \inftyObsPair{5.862}{5.062}
& \inftyObsHPD{5.775}{5.977}{4.972}{5.170}
& \inftyObsPair{-0.362}{-0.154} \\
\hline


\rowcolor{obsLepton}
$\Delta m_{21}^{2}\;[10^{-5}\,\mathrm{eV}^{2}]$
& \inftyObsPair{7.455}{7.483}
& \inftyObsHPD{7.100}{7.867}{7.115}{7.874}
& \inftyObsPair{-0.183}{-0.035} \\
\hline

\rowcolor{obsLepton}
$\sin^{2}\theta_{12}$
& \inftyObsPair{0.304}{0.314}
& \inftyObsHPD{0.286}{0.333}{0.286}{0.332}
& \inftyObsPair{-0.366}{+0.562} \\
\hline

\rowcolor{obsLepton}
$\Delta m_{31}^{2}\;[10^{-3}\,\mathrm{eV}^{2}]$
& \inftyObsPair{2.508}{2.528}
& \inftyObsHPD{2.473}{2.553}{2.474}{2.554}
& \inftyObsPair{-0.248}{+0.767} \\
\hline

\rowcolor{obsLepton}
$10^{2}\,\sin^{2}\theta_{13}$
& \inftyObsPair{2.218}{2.213}
& \inftyObsHPD{2.100}{2.329}{2.095}{2.323}
& \inftyObsPair{+0.052}{-0.040} \\
\hline

\rowcolor{obsLepton}
$\sin^{2}\theta_{23}$
& \inftyObsPair{0.460}{0.472}
& \inftyObsHPD{0.441}{0.500}{0.440}{0.500}
& \inftyObsPair{-0.677}{+0.155} \\
\hline\hline


\rowcolor{obsTotal}
\multicolumn{4}{|c|}{%
  $\chi^2_{\min,\mathrm{total}}\simeq{}$\,
  \inftyObsPair{3.115}{3.538}} \\
\hline

\end{tabular}%
}

\caption{Best-fit values, $2\sigma$ highest posterior density
(HPD) intervals and signed pulls from the global fit for the
$i\infty$ solution. The upper entry in each cell corresponds
to $\tan\beta=5$ (black) and the lower entry to $\tan\beta=50$
\textcolor{obsInftyBlue}{(blue, in parentheses)}.
The light blue and light green rows denote the quark and lepton
observables, respectively. The cream row gives the total $\chi^2$
calculated before rounding the individual pulls.}
\label{tab:globalobs_infty}
\end{table}

\textbf{Local determination of the modulus:}
For the following discussion, we consider the right-cusp $\tau_R$ solution at $\tan\beta=5$ for the quark-only, lepton-only and
global fits.

\begin{figure}[t]
  \centering
  \includegraphics[width=0.6\textwidth, trim=0 0 0 0,clip]{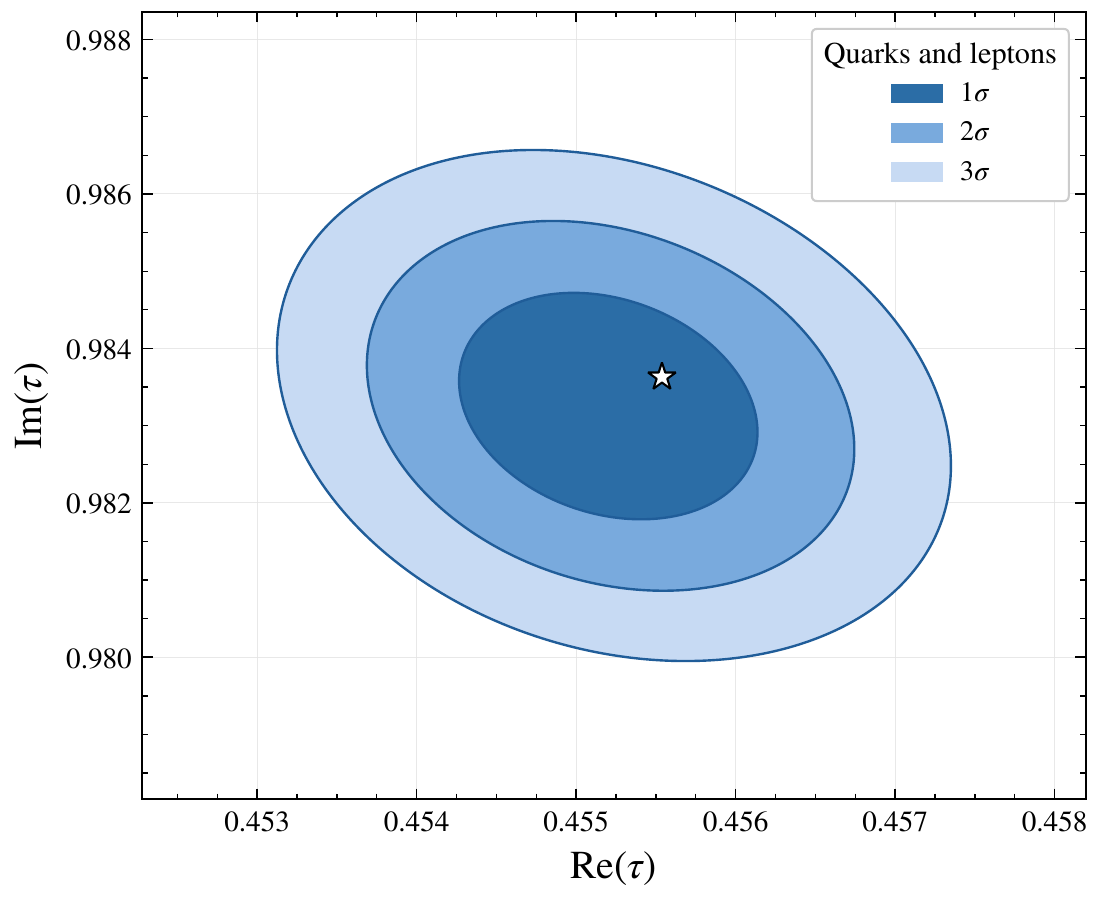} 
  \caption{Local confidence regions in the $\tau$ plane from the full
  global fit.  The shaded areas indicate the $1\sigma$, $2\sigma$, and
  $3\sigma$ regions obtained from the local $\Delta\chi^2$ scan around
  the best-fit point.  The star marks the global best-fit value of
  $\tau$.}
  \label{fig:tau-local}
\end{figure}

To show how well the modulus $\tau$ is fixed by the global fit, we also
examine the local confidence regions in the $\Re\tau$-$\Im\tau$ plane,
shown in Fig.~\ref{fig:tau-local}.
Around the global best-fit point, we keep the remaining $15$ parameters
fixed at their best-fit values and scan $\Re\tau$ and $\Im\tau$ on a fine rectangular grid.
For each grid point we recompute the total $\chi^2$ and define
\[
\Delta\chi^2(\tau) \;=\; \chi^2(\tau) - \chi^2_{\rm min,local} \, .
\]
The shaded regions in Fig.~\ref{fig:tau-local} correspond to the usual
$1\sigma$, $2\sigma$, and $3\sigma$ confidence levels for two degrees of
freedom ($\Delta\chi^2 = 2.30,\,6.18,\,11.83$).
The best-fit point (star) lies well inside the $1\sigma$ region, and the
elliptic shape of the contours indicates that the combined quark-lepton
fit tightly constrains the local value of the modulus $\tau$.

\begin{figure}[t]
  \centering
  \includegraphics[width=0.65\textwidth]{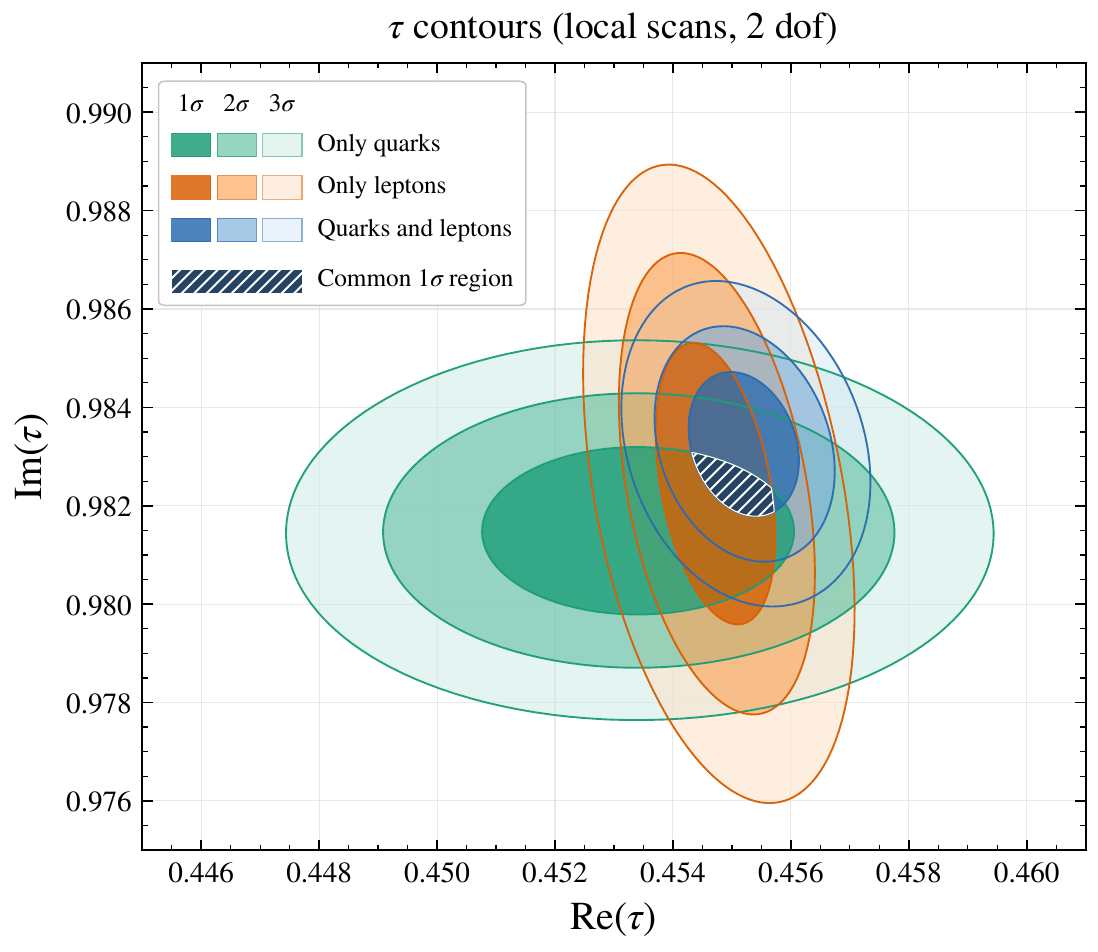} 
  \caption{Comparison of the allowed regions in the $\tau$ plane from the
  quark-only (green), lepton-only (red), and combined (blue) analyses.
  The overlap between the green and red regions is where the global
  quark-lepton fit finds its common value of $\tau$.}
  \label{fig:tau-comparison}
\end{figure}

In addition to the local scan, it is also useful to compare the preferred $\tau$ regions from the quark-only fit, the lepton-only fit, and the full combined fit.  This comparison is shown in Fig.~\ref{fig:tau-comparison}. The green and red bands show the regions preferred by the separate quark and lepton analyses, while the blue contours come from the full global fit. We see that the blue region sits where the quark and lepton regions overlap. The $1\sigma$ regions of the quark-only, lepton-only and global fits overlap, as indicated by the hatched region. This demonstrates that both quark and lepton data can be accommodated simultaneously with a common value of $\tau$ near the right cusp $\tau_R$.
\subsection{Model predictions}
\label{subsec:neutrino-results}
The global fits yield predictions for the absolute neutrino mass
scale, the leptonic CP-violating phase and the effective Majorana
mass relevant for neutrinoless double beta decay. Both the right-cusp $\tau_R$ and $i\infty$ solutions yield a normal ordering of the
neutrino masses, with $m_1<m_2<m_3$. In the following, the values
in parentheses correspond to $\tan\beta=50$, while those outside
the parentheses correspond to $\tan\beta=5$.
For the right-cusp $\tau_R$ solution, we obtain
\begin{align}
    m_1 &= 4.144~(4.206)~\mathrm{meV}, \\
    \Sigma &= 64.016~(63.957)~\mathrm{meV},
\end{align}
where $\Sigma=m_1+m_2+m_3$ is the sum of the three light neutrino
masses. For the $i\infty$ solution, we find
\begin{align}
    m_1 &= 3.312~(3.532)~\mathrm{meV}, \\
    \Sigma &= 62.750~(63.283)~\mathrm{meV}.
\end{align}
In both solutions, the sum of the neutrino masses lies well below
the cosmological upper bound of $\Sigma<0.12~\mathrm{eV}$ at
$95\%$ C.L. obtained within the $\Lambda$CDM framework~\cite{Shao:2024mag}.
Although the two solutions give similar neutrino mass spectra,
their predictions for the leptonic CP-violating phase differ
considerably. We obtain
\begin{equation}
    \delta_{\rm CP} =
    \begin{cases}
        310.700^\circ~(308.750^\circ),
        & \tau_R~\text{solution}, \\[3pt]
        356.530^\circ~(356.730^\circ),
        & i\infty~\text{solution}.
    \end{cases}
\end{equation}
The $i\infty$ solution thus favors a value of $\delta_{\rm CP}$
close to the CP-conserving limit of $360^\circ$.
The effective Majorana mass governing neutrinoless double beta
decay is given by
\begin{equation}
    m_{\beta\beta} =
    \left|\, c_{13}^2 c_{12}^2 m_1
    + c_{13}^2 s_{12}^2 m_2 e^{i\alpha_{21}}
    + s_{13}^2 m_3 e^{i(\alpha_{31}-2\delta_{\rm CP})}
    \,\right|,
\end{equation}
where $c_{ij}=\cos\theta_{ij}$, $s_{ij}=\sin\theta_{ij}$,
and $\alpha_{21}$ and $\alpha_{31}$ are the two Majorana phases.
The corresponding best-fit values are
\begin{equation}
    m_{\beta\beta} =
    \begin{cases}
        0.834~(0.761)~\mathrm{meV},
        & \tau_R~\text{solution}, \\[3pt]
        6.037~(6.278)~\mathrm{meV},
        & i\infty~\text{solution}.
    \end{cases}
\end{equation}
\subsection{Posterior distributions from the MCMC analysis}
\label{subsec:mcmc-likelihoods}
\begin{figure}[t]
    \centering

    \includegraphics[width=\textwidth,trim=0 0 0 0,clip]{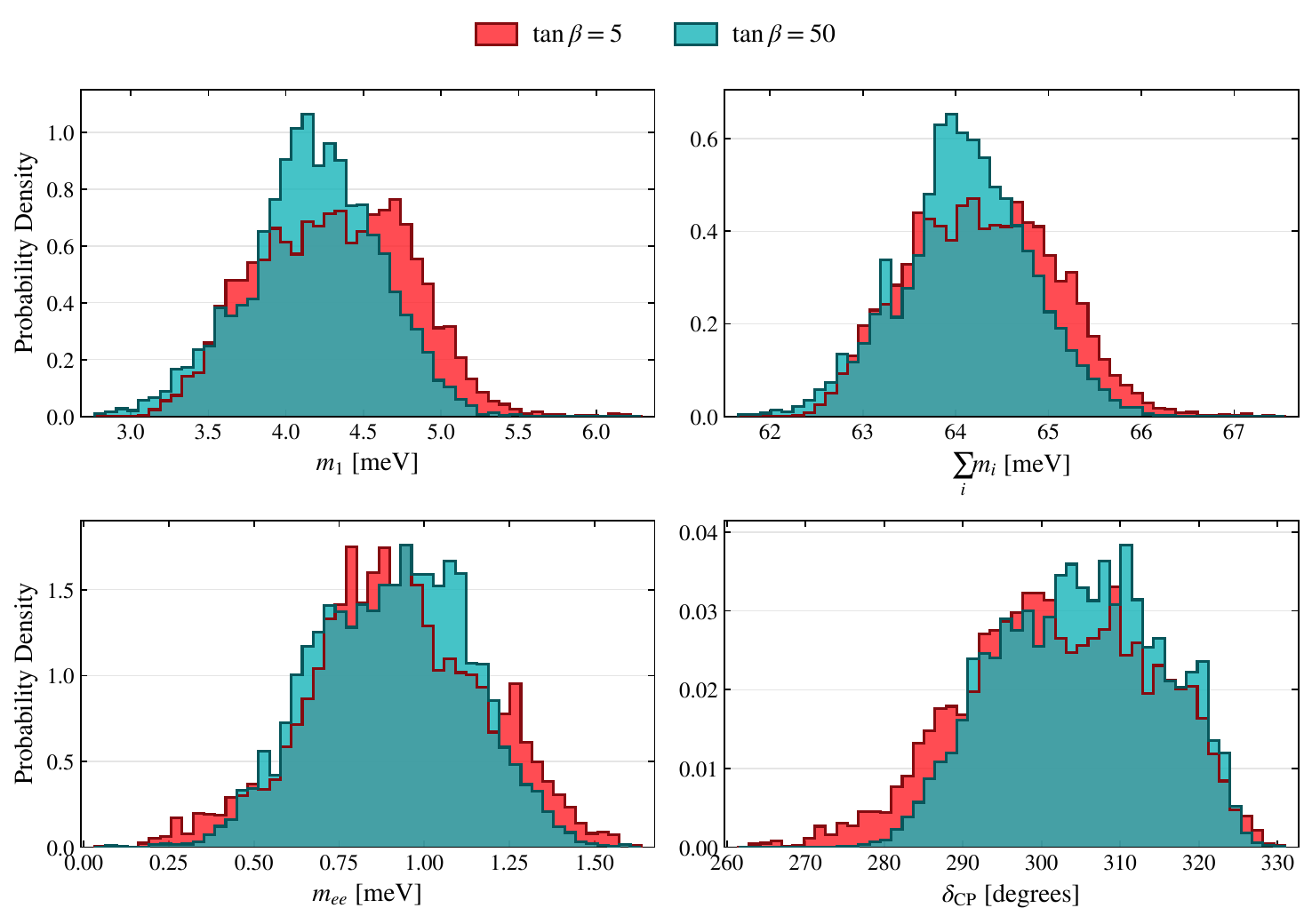}

    \vspace{0.4cm}

    \includegraphics[width=0.55\textwidth,trim=0 0 0 0,clip]{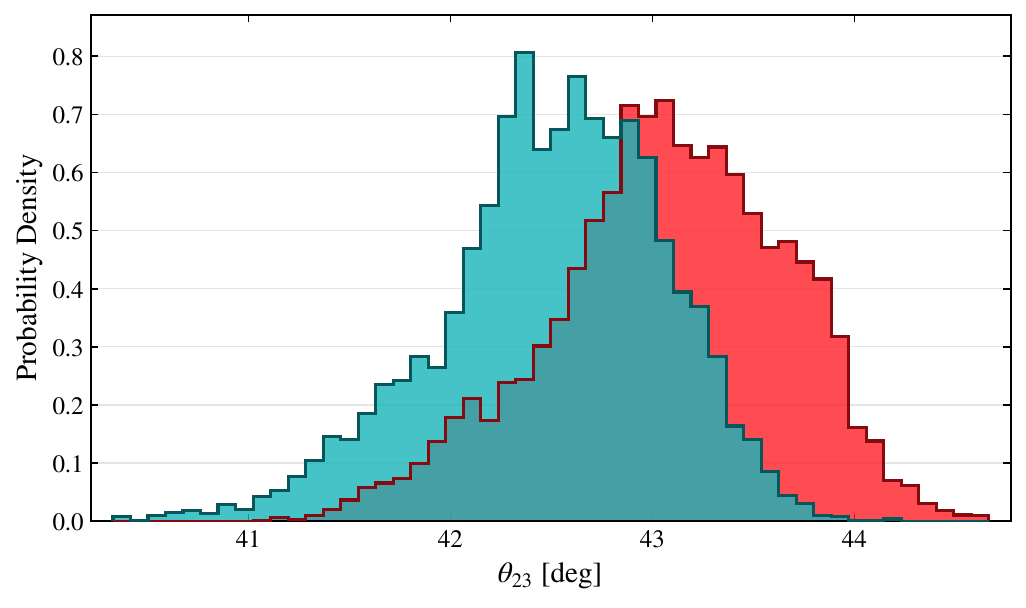}

    \caption{Posterior probability distributions of the main neutrino observables obtained from the MCMC analysis in the vicinity of the right cusp $\tau_R$. The red and cyan histograms correspond to $\tan\beta=5$ and $\tan\beta=50$, respectively. The top row shows the 
lightest neutrino mass $m_1$ and the sum of neutrino masses 
$\sum_i m_i$, while the middle row shows the effective Majorana mass $m_{ee}$ (also denoted $m_{\beta\beta}$) and the leptonic CP-violating phase 
$\delta_{\mathrm{CP}}$. The bottom panel shows the atmospheric mixing angle $\theta_{23}$. 
Both fits favor the first octant of $\theta_{23}$, with the 
distribution shifted toward smaller angles for $\tan\beta=50$.}
    \label{fig:Omega_mcmc_neutrino}
\end{figure}

\begin{figure}[t]
    \centering

    \includegraphics[width=\textwidth,trim=0 0 0 0,clip]{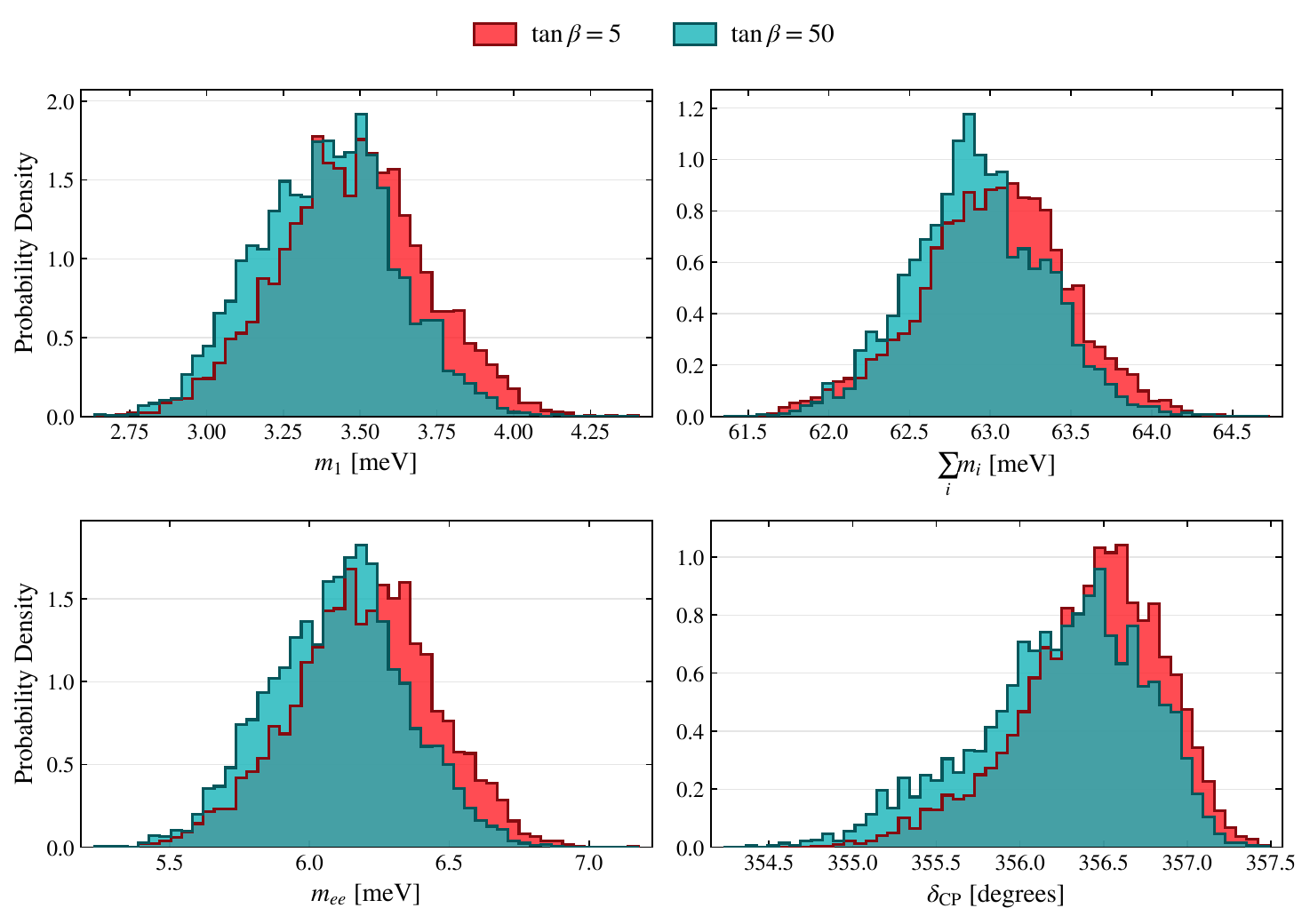}

    \vspace{0.4cm}

    \includegraphics[width=0.55\textwidth,trim=0 0 0 0,clip]{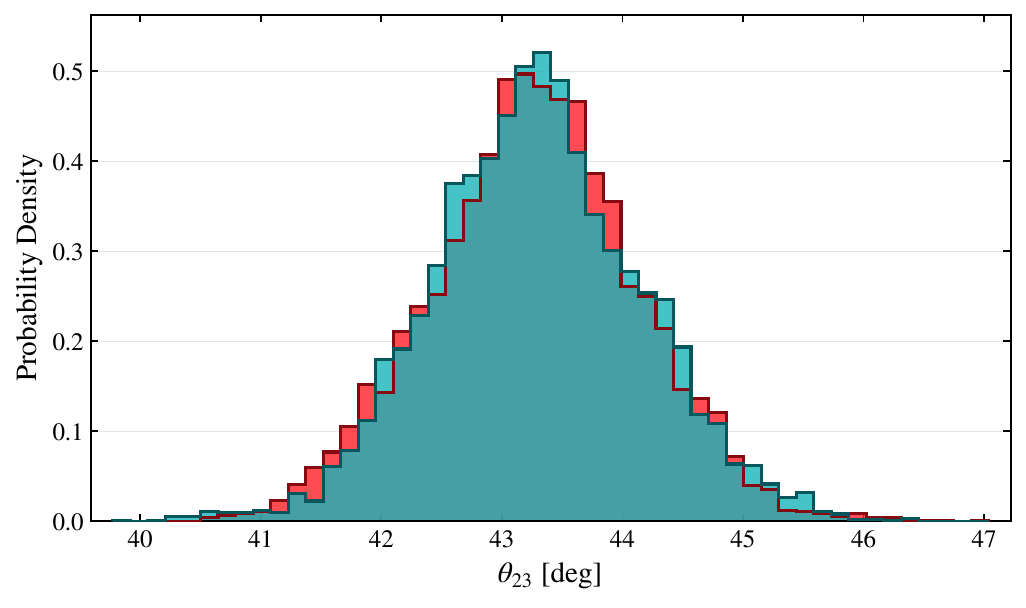}

    \caption{Posterior probability distributions of the main neutrino observables obtained from the MCMC analysis in the vicinity of the right cusp $\tau_R$. The red and cyan histograms correspond to $\tan\beta=5$ and $\tan\beta=50$, respectively. The top row shows the
    lightest neutrino mass $m_1$ and the sum of neutrino masses $\sum_i m_i$, while the middle row shows the effective Majorana mass $m_{ee}$ (also denoted $m_{\beta\beta}$) and the leptonic CP-violating phase $\delta_{\mathrm{PMNS}}$, also denoted by $\delta_{\mathrm{CP}}$. The bottom panel shows the atmospheric mixing angle $\theta_{23}$.
    The distributions of $\theta_{23}$ for the two values of
    $\tan\beta$ nearly coincide, with both fits favoring the first octant and a small tail extending into the second octant.}
    \label{fig:Infinity_mcmc_neutrino}
\end{figure}

To determine the allowed ranges of the neutrino observables,
we perform an MCMC scan around the best-fit points. The one-dimensional posterior distributions of the lightest
neutrino mass $m_1$, the sum of neutrino masses $\Sigma$,
the effective Majorana mass $m_{\beta\beta}$, the leptonic
CP-violating phase $\delta_{\rm CP}$, and the atmospheric
mixing angle $\theta_{23}$ are shown in
Figs.~\ref{fig:Omega_mcmc_neutrino}
and~\ref{fig:Infinity_mcmc_neutrino} for the right-cusp $\tau_R$ and $i\infty$ solutions, respectively. The red and cyan histograms
correspond to $\tan\beta=5$ and $50$, respectively.
The best-fit values and the corresponding $2\sigma$ and
$3\sigma$ highest posterior density (HPD) intervals for the
four derived neutrino observables are listed in
Tables~\ref{tab:mcmc_derived_ranges_omega}
and~\ref{tab:mcmc_derived_ranges_infty}. All distributions are sharply peaked, which means the fit parameters are well constrained and the preferred region is statistically well-defined.

The distributions of $m_1$ and $\Sigma$ are somewhat broader
for the right-cusp $\tau_R$ solution. For instance, at $\tan\beta=5$,
the $3\sigma$ HPD interval for $m_1$ is
$[2.780,\,5.660]~\mathrm{meV}$ for the right-cusp $\tau_R$ solution and
$[2.792,\,4.192]~\mathrm{meV}$ for the $i\infty$ solution.
The corresponding intervals for $\Sigma$ are
$[61.937,\,66.601]~\mathrm{meV}$ and
$[61.747,\,64.269]~\mathrm{meV}$, respectively.
Similar results are obtained for $\tan\beta=50$.
The allowed ranges of both quantities overlap considerably
between the two solutions. A more pronounced difference between the two solutions is
seen in the distributions of $m_{\beta\beta}$ and
$\delta_{\rm CP}$. For the right-cusp $\tau_R$ solution, the
$3\sigma$ HPD intervals for $m_{\beta\beta}$ are
$[0.252,\,1.647]~\mathrm{meV}$ and
$[0.197,\,1.574]~\mathrm{meV}$ for $\tan\beta=5$ and $50$,
respectively. For the $i\infty$ solution, the corresponding
intervals are $[5.438,\,6.934]~\mathrm{meV}$ and
$[5.431,\,6.862]~\mathrm{meV}$. Thus, the two solutions
give well-separated ranges for $m_{\beta\beta}$ even at
the $3\sigma$ level. The leptonic CP-violating phase is more tightly constrained
in the $i\infty$ solution. The $3\sigma$ HPD intervals for
$\delta_{\rm CP}$ are $[354.260^\circ,\,357.530^\circ]$
and $[353.560^\circ,\,357.370^\circ]$ for $\tan\beta=5$
and $50$, respectively. In the right-cusp $\tau_R$ solution, a much
wider range of $\delta_{\rm CP}$ is allowed, with the
corresponding intervals being
$[265.080^\circ,\,329.800^\circ]$ and
$[269.630^\circ,\,328.370^\circ]$. The bottom panels of Figs.~\ref{fig:Omega_mcmc_neutrino}
and~\ref{fig:Infinity_mcmc_neutrino} show the posterior
distributions of $\theta_{23}$. Both solutions favor the
first octant. For the right-cusp $\tau_R$ solution, the distribution
shifts towards smaller values of $\theta_{23}$ as
$\tan\beta$ increases from $5$ to $50$, and the entire
$3\sigma$ HPD interval lies in the first octant for both
fits. For the $i\infty$ solution, the two distributions
nearly coincide, with a small tail extending into the
second octant.

Among the observables considered here, $m_{\beta\beta}$
and $\delta_{\rm CP}$ provide the clearest distinction
between the two solutions, with their respective
$3\sigma$ HPD intervals remaining well separated for
both values of $\tan\beta$.
\begin{table}[t]
\centering
\renewcommand{\arraystretch}{1.2}
\setlength{\tabcolsep}{8pt}
\setlength{\arrayrulewidth}{0.55pt}
\arrayrulecolor{black}

\definecolor{omegaPredBlue}{RGB}{0,65,175}

\newcommand{\omegaPredPair}[2]{%
  \rule[-1.07em]{0pt}{2.64em}%
  \ensuremath{\vcenter{\hbox{\shortstack[c]{%
    \textcolor{black}{$\vphantom{(}{#1}$}\\%
    \textcolor{omegaPredBlue}{$(#2)$}}}}}}

\newcommand{\omegaPredHPD}[4]{%
  \omegaPredPair{[#1,\,#2]}{[#3,\,#4]}}

\resizebox{0.95\linewidth}{!}{%
\begin{tabular}{|l|c|c|c|}
\hline


\rowcolor{black!8}
\multicolumn{4}{|c|}{%
    \rule[-0.5em]{0pt}{2.0em}%
    \large\bfseries\boldmath
    Neutrino predictions for the right-cusp $\tau_R$ solution
} \\
\hline

\rowcolor{white}
\textbf{Quantity}
& \textbf{Best-fit value}
& \textbf{$2\sigma$ HPD}
& \textbf{$3\sigma$ HPD} \\
\hline


\rowcolor{green!10}
$m_{1}\;[\mathrm{meV}]$
& \omegaPredPair{4.144}{4.206}
& \omegaPredHPD{3.194}{5.210}{3.378}{5.226}
& \omegaPredHPD{2.780}{5.660}{3.000}{5.762} \\
\hline

\rowcolor{green!10}
$\sum m_{\nu}\;[\mathrm{meV}]$
& \omegaPredPair{64.016}{63.957}
& \omegaPredHPD{62.554}{65.756}{62.815}{65.803}
& \omegaPredHPD{61.937}{66.601}{62.231}{66.647} \\
\hline

\rowcolor{green!10}
$m_{\beta\beta}\;[\mathrm{meV}]$
& \omegaPredPair{0.834}{0.761}
& \omegaPredHPD{0.475}{1.459}{0.442}{1.382}
& \omegaPredHPD{0.252}{1.647}{0.197}{1.574} \\
\hline

\rowcolor{green!10}
$\delta_{\mathrm{PMNS}}\;[{}^\circ]$
& \omegaPredPair{310.700}{308.750}
& \omegaPredHPD{277.060}{325.390}{280.520}{323.020}
& \omegaPredHPD{265.080}{329.800}{269.630}{328.370} \\
\hline

\end{tabular}%
}

\caption[Neutrino predictions for the $\tau_R$ solution]{%
Predictions for the neutrino observables for the right-cusp $\tau_R$ solution, together with their $2\sigma$ and $3\sigma$ highest posterior density (HPD) intervals obtained from the MCMC analysis. The upper entry in each cell corresponds to $\tan\beta=5$ (black) and the lower entry to $\tan\beta=50$
\textcolor{omegaPredBlue}{(blue, in parentheses)}.}
\label{tab:mcmc_derived_ranges_omega}
\end{table}
\begin{table}[t]
\centering
\renewcommand{\arraystretch}{1.2}
\setlength{\tabcolsep}{8pt}
\setlength{\arrayrulewidth}{0.55pt}
\arrayrulecolor{black}

\definecolor{inftyPredBlue}{RGB}{0,65,175}

\newcommand{\inftyPredPair}[2]{%
  \rule[-1.07em]{0pt}{2.64em}%
  \ensuremath{\vcenter{\hbox{\shortstack[c]{%
    \textcolor{black}{$\vphantom{(}{#1}$}\\%
    \textcolor{inftyPredBlue}{$(#2)$}}}}}}

\newcommand{\inftyPredHPD}[4]{%
  \inftyPredPair{[#1,\,#2]}{[#3,\,#4]}}

\resizebox{0.95\linewidth}{!}{%
\begin{tabular}{|l|c|c|c|}
\hline


\rowcolor{black!8}
\multicolumn{4}{|c|}{%
    \rule[-0.5em]{0pt}{2.0em}%
    \large\bfseries\boldmath
    Neutrino predictions for the $i\infty$ solution
} \\
\hline

\rowcolor{white}
\textbf{Quantity}
& \textbf{Best-fit value}
& \textbf{$2\sigma$ HPD}
& \textbf{$3\sigma$ HPD} \\
\hline


\rowcolor{green!10}
$m_{1}\;[\mathrm{meV}]$
& \inftyPredPair{3.312}{3.532}
& \inftyPredHPD{2.958}{3.879}{2.980}{3.878}
& \inftyPredHPD{2.792}{4.192}{2.798}{4.123} \\
\hline

\rowcolor{green!10}
$\sum m_{\nu}\;[\mathrm{meV}]$
& \inftyPredPair{62.750}{63.283}
& \inftyPredHPD{62.143}{63.801}{62.153}{63.809}
& \inftyPredHPD{61.747}{64.269}{61.764}{64.232} \\
\hline

\rowcolor{green!10}
$m_{\beta\beta}\;[\mathrm{meV}]$
& \inftyPredPair{6.037}{6.278}
& \inftyPredHPD{5.643}{6.642}{5.622}{6.592}
& \inftyPredHPD{5.438}{6.934}{5.431}{6.862} \\
\hline

\rowcolor{green!10}
$\delta_{\mathrm{PMNS}}\;[{}^\circ]$
& \inftyPredPair{356.530}{356.730}
& \inftyPredHPD{354.880}{357.200}{354.360}{357.090}
& \inftyPredHPD{354.260}{357.530}{353.560}{357.370} \\
\hline

\end{tabular}%
}

\caption[Neutrino predictions for the $i\infty$ solution]{%
Predictions for the neutrino observables for the $i\infty$
solution, together with their $2\sigma$ and $3\sigma$ highest
posterior density (HPD) intervals obtained from the MCMC
analysis. The upper entry in each cell corresponds to
$\tan\beta=5$ (black) and the lower entry to $\tan\beta=50$
\textcolor{inftyPredBlue}{(blue, in parentheses)}.}
\label{tab:mcmc_derived_ranges_infty}
\end{table}

\section{Conclusion}
\label{sec:conclusion}
We have presented a left–right symmetric universal seesaw model with modular \(A_4\) symmetry of level \(N=3\), generalized CP symmetry, and a softly broken $\mathbb{Z}_2$ symmetry. The modular symmetry fixes the Yukawa couplings in quark and lepton sectors, while a generalized CP symmetry keeps all fundamental couplings real in a symmetric basis. The $\mathbb{Z}_2$ symmetry keeps the neutral fermion sector minimal. We allow a soft breaking of this $\mathbb{Z}_2$ symmetry through the vector-like charged-lepton mass term. This soft breaking can radiatively induce an $N_HN_H^c$ term, but the resulting contribution is highly suppressed and has negligible effect on the global fit. Together, these ingredients lead to a constrained and predictive flavor model that accounts for the fermion masses and mixings.

The model is minimal in its parameter content, with a single complex structure modulus \(\tau\) and 15 real input parameters. Once \(\tau\) acquires a vacuum expectation value, the textures of the mass matrices fix automatically, leading to correlated predictions across quark and lepton sectors. A global fit to current data shows that the model successfully accommodates the measured quark masses, CKM mixings, and CP phase, as well as the charged lepton masses and neutrino oscillation parameters. We find two distinct solutions that provide a good fit to the
data, one in the vicinity of $\tau_R=-\omega^2$ and the other
towards the fixed point $\tau=i\infty$. For the $\tau_R$
solution, we obtain $\chi^2=2.866$ and $3.487$ for
$\tan\beta=5$ and $50$, respectively. The corresponding values
for the $i\infty$ solution are $\chi^2=3.115$ and $3.538$.
Both solutions demonstrate that a single modulus can account
for the fermion masses and mixings in the quark and lepton
sectors simultaneously.

Both solutions yield a normal ordering of the light neutrino
masses and favor the first octant of the atmospheric mixing
angle $\theta_{23}$. While the two solutions give similar
neutrino mass spectra, their predictions for $m_{\beta\beta}$
and $\delta_{\rm CP}$ differ considerably. Taking into account
both values of $\tan\beta$, the $3\sigma$ HPD intervals for
the $\tau_R$ solution span the ranges
$m_{\beta\beta}\simeq 0.20$--$1.65~\mathrm{meV}$ and
$\delta_{\rm CP}\simeq 265^\circ$--$330^\circ$.
For the $i\infty$ solution, the corresponding ranges are
$m_{\beta\beta}\simeq 5.43$--$6.93~\mathrm{meV}$ and
$\delta_{\rm CP}\simeq 354^\circ$--$358^\circ$. A precise determination of the leptonic CP-violating phase at
DUNE~\cite{DUNE:2020jqi} and Hyper-Kamiokande~\cite{Hyper-Kamiokande:2018ofw} could help
distinguish between the two solutions. The prediction of normal
neutrino mass ordering can also be tested at
JUNO~\cite{JUNO:2015zny}.

In summary, the left-right symmetric universal seesaw model with modular \(A_4\) symmetry and generalized CP symmetry offers an economical description of flavor. It reproduces the fermion masses and mixings within a single modular setup and yields predictions that can be tested in future neutrino and cosmological observations.

\acknowledgments This work was supported in part by the US Department of Energy Grant number DE-SC0016013. The authors wish to thank Sai Chandrasekar and Stephen King for discussions.

\appendix
\section{\texorpdfstring{$A_4$}{A4} group theory and modular forms}
\label{app:A4details}
\renewcommand{\theequation}{B.\arabic{equation}}
\setcounter{equation}{0}
In this appendix, we collect the $A_4$ group-theory conventions and the modular forms used in the main text. The group \(A_4\) has three singlet irreducible representations \(1,1',1''\) and one
triplet \(3\).
A convenient triplet representation of the modular generators is
\begin{equation}
  \rho_3(S) \;=\; \frac{1}{3}
  \begin{pmatrix}
   -1 &  2 &  2\\
    2 & -1 &  2\\
    2 &  2 & -1
  \end{pmatrix},
  \qquad
  \rho_3(T) \;=\; \mathrm{diag}\!\left(1,\;\omega,\;\omega^2\right),
  \qquad \omega \equiv e^{2\pi i/3}.
  \label{eq:A4-rep}
\end{equation}
These matrices satisfy the \(A_4\) relations \(\rho_3(S)^2=\bigl(\rho_3(ST)\bigr)^3
=\rho_3(T)^3=\mathbbm{1}\).
\paragraph{A\texorpdfstring{\boldmath$_4$}{ } tensor products:}
For two triplets \(\alpha=(\alpha_1,\alpha_2,\alpha_3)\) and
\(\beta=(\beta_1,\beta_2,\beta_3)\), the useful decompositions are:
\begin{equation}
\begin{aligned}
 (\alpha\otimes\beta)_{\mathbf{1}}
   &= \alpha_1\beta_1+\alpha_2\beta_3+\alpha_3\beta_2, \\
 (\alpha\otimes\beta)_{\mathbf{1}'}
   &= \alpha_3\beta_3+\alpha_1\beta_2+\alpha_2\beta_1, \\
 (\alpha\otimes\beta)_{\mathbf{1}''}
   &= \alpha_2\beta_2+\alpha_1\beta_3+\alpha_3\beta_1, \\
 (\alpha\otimes\beta)_{\mathbf{3}_S}
   &= \bigl(2\alpha_1\beta_1-\alpha_2\beta_3-\alpha_3\beta_2,\;
             2\alpha_3\beta_3-\alpha_1\beta_2-\alpha_2\beta_1,\;
             2\alpha_2\beta_2-\alpha_1\beta_3-\alpha_3\beta_1\bigr), \\
 (\alpha\otimes\beta)_{\mathbf{3}_A}
   &= \bigl(\alpha_2\beta_3-\alpha_3\beta_2,\;
             \alpha_1\beta_2-\alpha_2\beta_1,\;
             \alpha_3\beta_1-\alpha_1\beta_3\bigr).
\end{aligned}
\label{eq:A4-CG}
 \end{equation}
We will use these Clebsch--Gordan (CG) rules to construct higher-weight modular forms
from the basic weight-2 triplet defined below. For level \(N=3\), the space of
modular forms of weight \(2k\) has dimension \(2k+1\)~\cite{Feruglio:2017spp}. In particular, the
weight-2 space is three-dimensional and transforms as an \(A_4\) triplet.
The weight-2 triplet can be written in terms of the Dedekind eta function,
\begin{equation}
\eta(\tau)=q^{1/24}\prod_{n=1}^{\infty}(1-q^n),
\qquad
q=e^{2\pi i\tau}.
\label{eq:eta-function}
\end{equation}
The eta function satisfies
\begin{equation}
\eta(\tau+1)=e^{i\pi/12}\eta(\tau),
\qquad
\eta(-1/\tau)=\sqrt{-i\tau}\,\eta(\tau).
\label{eq:eta-transform}
\end{equation}
This relation is useful when deriving the \(q\)-expansions of the weight-2 modular forms.
Using these functions, the three weight-2 modular forms are defined as~\cite{Feruglio:2017spp}:
\begin{align}
Y_1(\tau)
&=
\frac{i}{2\pi}
\left[
\frac{\eta'(\tau/3)}{\eta(\tau/3)}
+\frac{\eta'((\tau+1)/3)}{\eta((\tau+1)/3)}
+\frac{\eta'((\tau+2)/3)}{\eta((\tau+2)/3)}
-27\,\frac{\eta'(3\tau)}{\eta(3\tau)}
\right],
\nonumber\\
Y_2(\tau)
&=
-\frac{i}{\pi}
\left[
\frac{\eta'(\tau/3)}{\eta(\tau/3)}
+\omega^2\frac{\eta'((\tau+1)/3)}{\eta((\tau+1)/3)}
+\omega\frac{\eta'((\tau+2)/3)}{\eta((\tau+2)/3)}
\right],
\nonumber\\
Y_3(\tau)
&=
-\frac{i}{\pi}
\left[
\frac{\eta'(\tau/3)}{\eta(\tau/3)}
+\omega\frac{\eta'((\tau+1)/3)}{\eta((\tau+1)/3)}
+\omega^2\frac{\eta'((\tau+2)/3)}{\eta((\tau+2)/3)}
\right],
\label{eq:Y123-eta}
\end{align}
where \(\omega=e^{2\pi i/3}\), and \(\eta'/\eta\) denotes the logarithmic derivative of the Dedekind eta function. Equivalently, these functions form the triplet
\begin{equation}
Y^{(2)}_{\mathbf{3}}(\tau)
\equiv
\bigl(Y_1(\tau),\,Y_2(\tau),\,Y_3(\tau)\bigr)^T.
\label{eq:Y2-def}
\end{equation}
The same functions can also be written as \(q\)-expansions:
\begin{equation}
Y^{(2)}_{\mathbf{3}}(\tau)
=
\begin{pmatrix}
Y_1(\tau)\\
Y_2(\tau)\\
Y_3(\tau)
\end{pmatrix}
=
\begin{pmatrix}
1+12q+36q^2+12q^3+84q^4+\cdots\\
-6q^{1/3}\left(1+7q+8q^2+18q^3+\cdots\right)\\
-18q^{2/3}\left(1+2q+5q^2+4q^3+\cdots\right)
\end{pmatrix}.
\label{eq:Y2-q-expansion}
\end{equation}
These three modular forms are not independent as ordinary functions. They satisfy
the constraint
\begin{equation}
Y_2^2+2Y_1Y_3=0.
\label{eq:Y2-constraint}
\end{equation}
\paragraph{Higher weights from tensor products:}
All higher-weight modular forms of level \(3\) can be built from
\(Y^{(2)}_{\mathbf{3}}\) by forming \(A_4\) covariants with the CG rules in
Eq.~\eqref{eq:A4-CG}.  Up to weight \(k=6\), a convenient basis is:
\begin{itemize}
  \item \textbf{Weight \(k=2\):} one triplet \(Y^{(2)}_{\mathbf{3}}\).
  \item \textbf{Weight \(k=4\):} five independent forms decomposed as
  \( \mathbf{1}\oplus\mathbf{1}'\oplus\mathbf{1}''\oplus\mathbf{3} \).
  A possible choice is
  \begin{align}
    Y^{(4)}_{\mathbf{1}}  &= Y_1^2+2\,Y_2 Y_3, \\
    Y^{(4)}_{\mathbf{1}'} &= Y_3^2+2\,Y_1 Y_2, \\
    Y^{(4)}_{\mathbf{1}''}&= Y_2^2+2\,Y_1 Y_3, \\
    Y^{(4)}_{\mathbf{3}}  &=
    \bigl( Y_1^2 - Y_2 Y_3,\; Y_3^2 - Y_1 Y_2,\; Y_2^2 - Y_1 Y_3 \bigr).
    \label{eq:weight4}
  \end{align}
  \item \textbf{Weight \(k=6\):} seven independent forms decomposed as
  \( \mathbf{1}\oplus \mathbf{3}\oplus \mathbf{3} \).
  One convenient set is
  \begin{align}
    Y^{(6)}_{\mathbf{1}}  &= (Y^{(2)}_{\mathbf{3}}\otimes Y^{(4)}_{\mathbf{3}})_{\mathbf{1}}
       \;=\; Y_1^3+Y_2^3+Y_3^3 - 3\,Y_1 Y_2 Y_3, \\
    Y^{(6)}_{\mathbf{3},\,I}  &= \bigl(Y^{(2)}_{\mathbf{3}}\otimes Y^{(4)}_{\mathbf{1}}\bigr)_{\mathbf{3}}
       \;=\; \bigl( (Y_1^2+2Y_2Y_3)Y_1,\; (Y_1^2+2Y_2Y_3)Y_2,\; (Y_1^2+2Y_2Y_3)Y_3 \bigr), \\
    Y^{(6)}_{\mathbf{3},\,II} &= \bigl(Y^{(2)}_{\mathbf{3}}\otimes Y^{(4)}_{\mathbf{1}'}\bigr)_{\mathbf{3}}
       \;\text{or}\; \bigl(Y^{(2)}_{\mathbf{3}}\otimes Y^{(4)}_{\mathbf{1}''}\bigr)_{\mathbf{3}}
       \quad\text{(any independent choice)}.
    \label{eq:weight6}
  \end{align}
\end{itemize}
Nothing prevents pushing this construction to higher weights, but here we showed only weights up to \(k\simeq 6\).

\section{Modulus stabilization}
\label{app:modulusstabilization}
\renewcommand{\theequation}{A.\arabic{equation}}
\setcounter{equation}{0}
In this appendix, we briefly discuss the issue of modulus stabilization. In the present work, we mainly consider the rigid (global) supersymmetry limit, where gravitational effects are neglected and the modulus $\tau$ has a kinetic term but no stabilizing potential. It is clearly more appealing to have a dynamical explanation that fixes $\tau$ to its phenomenologically viable value(s). Moduli stabilization can be consistently addressed within the supergravity (SUGRA) framework. In $4$D $\mathcal N=1$ supergravity, the moduli are promoted to dynamical chiral fields, and the scalar potential is determined by both the superpotential $W$ and the K\"ahler potential $K$,
\begin{equation}
V_{\rm SUGRA}=e^{K}\!\left(K^{I\bar J}D_I W\,D_{\bar J}\overline W-3|W|^2\right)
\end{equation}
with $D_I W=\partial_I W+(\partial_I K)W$.
In such a scenario, modular invariance restricts the allowed form of the potential. One can expect that the modulus may be stabilized near special points of the fundamental domain, such as $\tau=i$ or $\tau=\omega$, where enhanced symmetries remain. These points are attractive from the flavor perspective, since small deviations from them can generate hierarchical structures while still preserving the flavor pattern. However, obtaining a realistic vacuum generally requires more than the minimal modulus sector. Additional hidden-sector dynamics, for example from gaugino condensation or metastable supersymmetry breaking, can play an important role in stabilizing the modulus and uplifting an otherwise AdS vacuum. This type of mechanism has been discussed in detail in the context of modular-invariant supergravity constructions, see for example refs.~\cite{Knapp-Perez:2023nty,Abe:2024tox}. In Ref.~\cite{Knapp-Perez:2023nty} the authors showed resulting $V_{\rm SUGRA}$ typically prefers symmetry-enhanced loci in $\tau$-space, often on the boundary of the fundamental domain and in the vicinity of fixed points such as $\tau=i$ or $\tau=\omega\equiv e^{2\pi i/3}$. 
The drawback is that these minima commonly come out with negative vacuum energy, i.e.\ they are anti-de~Sitter (AdS) vacua, which is not acceptable for late-time cosmology. This problem is addressed by introducing additional hidden-sector matter fields. These matter fields can change the vacuum structure in two ways. First, fields with nontrivial modular weights can acquire vacuum expectation values, which spontaneously breaks modular invariance and can perturb $\langle\tau\rangle$ away from the exactly symmetry-enhanced loci while keeping it parametrically close. Second, this additional sector can contribute positive energy to the scalar potential from dynamical supersymmetric breaking and thereby \emph{uplift} an AdS minimum to a (meta)stable de~Sitter (dS) vacuum. This two-step mechanism is analogous to the KKLT construction \cite{Kachru:2003aw}. Concretely, an ISS (Intriligator–
Seiberg–Shih) type \cite{Intriligator:2006dd} metastable SUSY-breaking field $X$ offers a simple effective description of such an uplift: it adds a positive contribution to $V$ and shifts the $\tau$ minimum slightly away from the boundary of the fundamental domain. 

The appealing point for flavor physics is that the shift can be small and controlled, so $\langle\tau\rangle$ remains close to $i$ or $\omega$ (as preferred by many successful fits), while the small departure from the exact fixed loci can simultaneously generate the small parameters needed for realistic quark and lepton mass hierarchies and mixing angles.
In Ref.~\cite{Abe:2024tox} the authors study moduli stabilization in finite modular symmetric models by constructing the scalar potential from modular-form contributions. For a single modular form, the vacuum is a (supersymmetric) Minkowski minimum located at the symmetric loci $\tau=i$, $\tau=\omega\equiv e^{2\pi i/3}$, or $\tau=i\infty$, depending on the weight and representation. Once two (or more) modular forms contribute, the minimum can shift away from these fixed points and can become de~Sitter, including solutions at parametrically large $\mathrm{Im}\,\tau$, while remaining CP conserving. 

Another way to stabilize the $\tau$ is the Coleman-Weinberg potential~\cite{Weinberg:1973am}. Any stabilization mechanism should fix both $\mathrm{Re}\,\tau$ and $\mathrm{Im}\,\tau$. The stabilization of $\mathrm{Im}\,\tau$ does not necessarily imply the stabilization of $\mathrm{Re}\,\tau$. For example, in the radiative stabilization mechanism discussed in Ref.~\cite{Higaki:2024jdk}, the Coleman-Weinberg potential stabilizes $\mathrm{Im}\,\tau$ while leaving the $\mathrm{Re}\,\tau$ direction approximately flat. In this scenario, $\mathrm{Re}\,\tau$ plays the role of the QCD axion and is stabilized by the potential arising from the QCD anomaly. In our model, however, the stabilization of both components is important since the vacuum expectation value of $\tau$ is the only source of CP violation.

Here we do not build the modulus stabilization sector explicitly. We simply assume that the modulus is stabilized by some high-scale dynamics, and then study the flavor structure that follows from the fitted value of $\tau$. We should note that the vector-like fermions used in stabilizing the modulus in Ref.~\cite{Higaki:2024jdk} are already present in our framework and may be useful for this purpose.

\section{Reality of Higgs VEVs}
\label{app:realvev}
\renewcommand{\theequation}{C.\arabic{equation}}
\setcounter{equation}{0}
Here, we show that all neutral Higgs VEVs can be taken to be real within the model. The 
argument has three steps: parametrize the VEVs with general phases, use gauge 
freedom to fix the unphysical ones, and then show the remaining physical phases 
vanish at the minimum.

\vspace{0.3em}
\noindent\textbf{Step 1: General complex VEVs:}
We first write the neutral VEVs in the most general form,
\begin{equation}
\langle H_u^0 \rangle = v_u e^{i\alpha}, \quad 
\langle H_d^0 \rangle = v_d e^{i\beta}, \quad 
\langle H_u^{c0} \rangle = v_u^c e^{i\gamma}, \quad 
\langle H_d^{c0} \rangle = v_d^c e^{i\delta}, \quad 
\langle S \rangle = v_S e^{i\theta},
\end{equation}
where the magnitudes $v_u, v_d, v_u^c, v_d^c, v_S > 0$ are real and positive, 
and $\alpha, \beta, \gamma, \delta, \theta$ are five arbitrary phases.

\vspace{0.3em}
\noindent\textbf{Step 2: Gauge rotation:}
The neutral components carry well-defined $T_{3L}$, $T_{3R}$, and $U(1)_{X}$ 
quantum numbers. A $U(1)$ rotation in the neutral direction of $SU(2)_L$ with 
parameter $\xi_L$ shifts $\alpha \to \alpha - \xi_L/2$ and $\beta \to \beta + 
\xi_L/2$, while leaving $\gamma$, $\delta$, and $\theta$ unchanged. Likewise, a 
$U(1)$ rotation in $SU(2)_R$ with parameter $\xi_R$ shifts $\gamma \to \gamma + 
\xi_R/2$ and $\delta \to \delta - \xi_R/2$. One can check that the $U(1)_{X}$ 
transformation is not independent of these two when acting on the VEV 
phases, so we have exactly two independent gauge rotations available. Using 
$\xi_L$, we set $\alpha = \beta \equiv \phi_L$, and using $\xi_R$, we set 
$\gamma = \delta \equiv \phi_R$. The phase $\theta$ is untouched since 
$S$ is a gauge singlet. The VEVs then take the form
\begin{equation}
\langle H_u^0 \rangle = v_u e^{i\phi_L}, \quad 
\langle H_d^0 \rangle = v_d e^{i\phi_L}, \quad 
\langle H_u^{c0} \rangle = v_u^c e^{i\phi_R}, \quad 
\langle H_d^{c0} \rangle = v_d^c e^{i\phi_R}, \quad 
\langle S \rangle = v_S e^{i\theta},
\end{equation}
leaving three physical phases $\phi_L$, $\phi_R$, and $\theta$ to be determined 
dynamically.
\vspace{0.3em}

\noindent\textbf{Step 3: Physical phases vanish at the minimum:}
As noted before, since all fields here are $A_4$ singlets with $k=0$, the gCP symmetry reduces
to ordinary complex conjugation on the scalar fields, forcing all couplings
$\lambda,\, M^2,\, A_\lambda,\, C_\lambda,\, m_i^2$ to be real. This allows us to split the full scalar potential as
$V = V_{\rm free} + V_{\rm phase}$,
where $V_{\rm free}$ collects all terms that are independent of
$\phi_L$, $\phi_R$, and $\theta$, and $V_{\rm phase}$ collects everything that
depends on them.
The D-terms and the mass-squared soft terms ($m_i^2|H_i|^2$) are entirely
phase-free, since at the VEV level they reduce to functions of $v_i^2$.
The phase-dependent part comes from the $|F_S|^2$
and the trilinear and linear soft terms $A_\lambda$ and $C_\lambda$.
To see the structure, take the $A_\lambda$ soft term as an example.
Using the $SU(2)$ invariants evaluated at the  VEVs of Eq.~\eqref{eq:vevs},
\begin{equation}
  \bigl\langle i H_u^T \tau_2 H_d \bigr\rangle = -v_u v_d\, e^{2i\phi_L},
  \qquad
  \bigl\langle i H_u^{cT} \tau_2 H_d^c \bigr\rangle 
  = +v_u^c v_d^c\, e^{2i\phi_R},
\end{equation}
the trilinear term $\lambda A_\lambda S(\cdots)+\mathrm{h.c.}$ becomes
\begin{align}
&\lambda A_\lambda v_S e^{i\theta}
\bigl[-v_u v_d\, e^{2i\phi_L}
      + v_u^c v_d^c\, e^{2i\phi_R}\bigr]
+ \mathrm{h.c.}
\nonumber\\
&\qquad
= -2\lambda A_\lambda v_S
\Bigl[
v_u v_d\cos(\theta + 2\phi_L)
- v_u^c v_d^c\cos(\theta + 2\phi_R)
\Bigr].
\end{align}
The same pattern holds for the remaining phase-dependent terms:
the $|F_S|^2$ contribution gives cosines of
$2\phi_L$, $2\phi_R$, and $(2\phi_L - 2\phi_R)$, and the $C_\lambda$ term
gives $\cos\theta$.
The complete phase-dependent potential is therefore a sum of cosines with
real coefficients:
\begin{equation}
  V_{\rm phase}(\phi_L, \phi_R, \theta) \;=\; \sum_k a_k \cos\!\bigl(n_k\phi_L 
  + m_k\phi_R + l_k\theta\bigr),
  \qquad a_k \in \mathbb{R}.
\end{equation}
Since every $a_k$ is real, and $\cos(-x)=\cos(x)$, the potential satisfies
\begin{equation}
  V_{\rm phase}(-\phi_L,-\phi_R,-\theta)
  = V_{\rm phase}(\phi_L,\phi_R,\theta).
\end{equation}
The derivatives of $V_{\rm phase}$ with respect to any phase are sums of sines,
which all vanish at $\phi_L = \phi_R = \theta = 0$.
Therefore the origin is automatically a stationary point of the potential,
for any values of the parameters.
To confirm it is a minimum rather than a saddle point, note that the second derivative
of the $F$-term contribution with respect to $\phi_R$ evaluates to
$+2\lambda^2 v_u v_d v_u^c v_d^c \cos(2\phi_L - 2\phi_R)$,
which is positive at $\phi_L = \phi_R = 0$.
The analogous checks for $\phi_L$ and $\theta$ hold similarly. We therefore conclude that all VEVs are real,
\begin{equation}
  v_u,\; v_d,\; v_u^c,\; v_d^c,\; v_S \;\in\; \mathbb{R}.
\end{equation}
\section{Details of the numerical fit}
\label{app:Modeldetails}
\renewcommand{\theequation}{D.\arabic{equation}}
\setcounter{equation}{0}
For $\tan\beta=5$, the global fit near the right cusp $\tau_R$ gives
\begin{equation}
 \tau_{\rm fit}=0.455538093+0.983629278\,i,\qquad
 \chi_R^2=2.866.
\end{equation}
We evaluate the fermion mass matrices using the unrounded best-fit parameters of Table~\ref{tab:globalparm}. The corresponding observables and pulls are listed in Table~\ref{tab:globalobs_omega}. For this solution
$(k,\ell)=(3,1)$, so we factor out $\delta_3$, $\gamma_3$, $\alpha_3$ and $g_3$ from
the up-quark, down-quark, charged-lepton and Dirac neutrino Yukawa matrices, respectively.
\paragraph{Modular forms and Higgs VEVs.}
At $\tau_{\rm fit}$, the weight-two triplet of
Appendix~\ref{app:A4details} is
\begin{equation}
 \begin{pmatrix}Y_1\\Y_2\\Y_3\end{pmatrix}
 \simeq
 \begin{pmatrix}
  \phantom{-}0.976257+0.006767\,i\\
  -0.433613-0.616869\,i\\
  \phantom{-}0.096691-0.274658\,i
 \end{pmatrix}.
\end{equation}
With $\kappa_L=(v_u^2+v_d^2)^{1/2}=174~\mathrm{GeV}$ and $v_u/v_d=5$,
the Higgs VEVs used in the fit are
\begin{equation}
 v_u\simeq170.621~\mathrm{GeV},\qquad
 v_d\simeq34.124~\mathrm{GeV},\qquad
 v_u^c=v_d^c=1.414\times10^{15}~\mathrm{GeV}.
\end{equation}
\paragraph{Charged-fermion Yukawa couplings.}
At fixed $\tau$, two coupling ratios determine the relative entries
of each Yukawa matrix. For the up quarks, we write
\begin{equation}
    Y_u = \delta_3 \widehat{Y}_u,
    \label{eq:appD-ratios}
\end{equation}
where $\widehat{Y}_u$ is defined in Eq.~\eqref{eq:Yu-hat}
with $k=3$ for the right-cusp $\tau_R$ solution.
The replacements $\delta_i\to\gamma_i$ and $\delta_i\to\alpha_i$
give $Y_d=\gamma_3\widehat Y_d$ and $Y_e=\alpha_3\widehat Y_e$,
respectively.

We fit $x_u$ directly and use the full $6\times6$ up-quark mass matrix.
For the down quarks and charged leptons, the fit determines the
combinations $v_d v_d^c\gamma_3^2/x_d$ and $v_d v_d^c\alpha_3^2/x_e$.
For example, the rescaling $\gamma_i\to c\,\gamma_i$ and
$(x_d,x'_d)\to c^2(x_d,x'_d)$ leaves the down-quark seesaw matrix unchanged while shifting the heavy masses. We choose $\delta_3$ and $\gamma_3$ such that the largest
entries of the corresponding Yukawa matrices are just below
$1.5$ and $0.5$, respectively.
For the charged leptons, the upper limit of
$9.99\times10^{17}~\mathrm{GeV}$ on the vector-like masses
restricts $\alpha_3$ more strongly than the Yukawa limit of $0.5$.
Using the fitted ratios, we obtain
\begin{equation}
 \begin{aligned}
 (\delta_1,\delta_2,\delta_3)&\simeq(0.0867912,\,0.00252597,\,1.521080),\\
 (\gamma_1,\gamma_2,\gamma_3)&\simeq(0.0517981,\,0.0124616,\,0.507027),\\
 (\alpha_1,\alpha_2,\alpha_3)&\simeq(0.0607373,\,0.0702049,\,0.267697).
 \end{aligned}
 \label{eq:appD-inputs}
\end{equation}
For the best-fit point considered here, the $(3,3)$ elements
of the Yukawa matrices $Y_u$, $Y_d$ and $Y_e$ have the largest
magnitudes in their respective sectors. Since
$|Y_1|\simeq0.976280$, we find
\begin{equation}
 |(Y_u)_{33}|\simeq1.485,\qquad
 |(Y_d)_{33}|\simeq0.495,\qquad
 |(Y_e)_{33}|\simeq0.261.
\end{equation}
\begingroup
\setlength{\arraycolsep}{3.5pt}
\setlength{\jot}{6pt}
\paragraph{Up quarks.}
The fitted values of $x_u$ and $x'_u/x_u$ give
\begin{equation}
 (x_u,x'_u)\simeq(5.173486,\,9.837945)\times10^{15}~\mathrm{GeV}.
\end{equation}
Substituting the couplings in Eq.~\eqref{eq:appD-inputs} into
Eq.~\eqref{eq:appD-ratios}, we obtain
{\small
\begin{equation}
 Y_u\simeq \begin{pmatrix}
   0.0847304+0.0005873i & 0.0083919-0.0238379i & -0.0376337-0.0535387i\\
   -0.0010953-0.0015582i & 0.0024660+0.0000171i & 0.0002442-0.0006938i\\
   0.1470743-0.4177762i & -0.6595596-0.9383066i & 1.4849643+0.0102931i
\end{pmatrix}.
\end{equation}
}
The leading seesaw formula gives
{\small
\begin{equation}
 m_u^{\rm ss}\simeq \begin{pmatrix}
   -0.2566926-0.0266051i & 0.0068939+0.0097259i & -0.2809572+0.7807598i\\
   0.0068939+0.0097259i & 0.0000272-0.0000755i & -0.0320136-0.0174983i\\
   -0.2809572+0.7807598i & -0.0320136-0.0174983i & 54.6940608+74.4026513i
\end{pmatrix}\,\mathrm{GeV}.
\end{equation}
}
The two calculations yield
\begin{equation}
 \begin{array}{c|ccc}
 &m_u~[\mathrm{MeV}]&m_c~[\mathrm{MeV}]&m_t~[\mathrm{GeV}]\\ \hline
 \text{Seesaw}&0.515063&251.647&92.350\\
 6\times6&0.515063&251.569&88.561
 \end{array}
\end{equation}
Mixing with the vector-like quarks lowers $m_t$ by
$3.789~\mathrm{GeV}$ ($4.10\%$), while the shifts in $m_u$ and $m_c$
are below $0.04\%$. The fit uses the masses in the second row.
The three heavy masses are
\begin{equation}
 (M_{U_1},M_{U_2},M_{U_3})
 \simeq(5.209203,\,9.838312,\,10.191308)\times10^{15}~\mathrm{GeV}.
\end{equation}

\paragraph{Down quarks.}
Using $v_d v_d^c\gamma_3^2/x_d\simeq2.138377~\mathrm{GeV}$,
the fitted ratio $x'_d/x_d$ and the value of $\gamma_3$ in
Eq.~\eqref{eq:appD-inputs}, we find
\begin{equation}
 x_d\simeq5.800820\times10^{15}~\mathrm{GeV},\qquad
 x'_d\simeq2.319046\times10^{16}~\mathrm{GeV}.
\end{equation}
The Yukawa and seesaw mass matrices are
{\small
\begin{align}
 Y_d&\simeq \begin{pmatrix}
   0.050568+0.000351i & 0.005008-0.014227i & -0.022460-0.031953i\\
   -0.005404-0.007687i & 0.012166+0.000084i & 0.001205-0.003423i\\
   0.049025-0.139259i & -0.219853-0.312769i & 0.494988+0.003431i
\end{pmatrix},\\
 m_d^{\rm ss}&\simeq \begin{pmatrix}
   -0.0189097-0.0009586i & 0.0029022+0.0041333i & -0.0157676+0.0438170i\\
   0.0029022+0.0041333i & 0.0001865-0.0005182i & 0.0013577-0.0040797i\\
   -0.0157676+0.0438170i & 0.0013577-0.0040797i & 0.5897109+0.7609608i
\end{pmatrix}\,\mathrm{GeV}.
\end{align}
}
The light down-quark masses are
\begin{equation}
 \begin{array}{c|ccc}
 &m_d~[\mathrm{MeV}]&m_s~[\mathrm{MeV}]&m_b~[\mathrm{GeV}]\\ \hline
 \text{Seesaw}&0.845671&18.1407&0.965026\\
 6\times6&0.845670&18.1395&0.963687
 \end{array}
\end{equation}
The largest shift is $0.139\%$ for $m_b$. We use the seesaw
masses in the fit. The heavy masses are
\begin{equation}
 (M_{D_1},M_{D_2},M_{D_3})
 \simeq(5.805025,\,23.190522,\,23.207341)\times10^{15}~\mathrm{GeV}.
\end{equation}

Only the weak-doublet components of the light up quarks enter the
charged current. Denoting this part of the left-handed rotation by
$U_u^{\rm act}$ and the left-handed rotation of $m_d^{\rm ss}$ by
$U_d$, we obtain
\begin{equation}
 |V_{\rm CKM}|=\bigl|(U_u^{\rm act})^\dagger U_d\bigr|
 \simeq \begin{pmatrix}
   0.974290 & 0.225274 & 0.003371\\
   0.225138 & 0.973495 & 0.040258\\
   0.008524 & 0.039490 & 0.999184
\end{pmatrix},\qquad \delta_{\rm CP}^q\simeq70.003^\circ.
\end{equation}

\paragraph{Charged leptons.}
Using $v_d v_d^c\alpha_3^2/x_e\simeq3.497925\times10^{-3}~\mathrm{GeV}$,
the fitted ratio $x'_e/x_e$ and $\alpha_3$ in
Eq.~\eqref{eq:appD-inputs}, we obtain
\begin{equation}
 x_e\simeq9.885294\times10^{17}~\mathrm{GeV},\qquad
 x'_e\simeq4.006962\times10^{15}~\mathrm{GeV}.
\end{equation}
In the block $v_dY_e$, each $\alpha_i$ multiplies row $i$ of the
matrix of modular forms in Eq.~\eqref{eq:appD-ratios}. We find
{\small
\begin{align}
 Y_e&\simeq \begin{pmatrix}
   0.059295+0.000411i & 0.005873-0.016682i & -0.026336-0.037467i\\
   -0.030442-0.043307i & 0.068538+0.000475i & 0.006788-0.019282i\\
   0.025884-0.073525i & -0.116077-0.165134i & 0.261341+0.001811i
\end{pmatrix},\\
 m_e^{\rm ss}&\simeq \begin{pmatrix}
   0.018606-0.005284i & 0.025003+0.033927i & 0.018769-0.052159i\\
   0.025003+0.033927i & -0.011379+0.031622i & -0.167657-0.016499i\\
   0.018769-0.052159i & -0.167657-0.016499i & 0.723629+1.044623i
\end{pmatrix}\,\mathrm{GeV}.
\end{align}
}
The charged-lepton masses are
\begin{equation}
 \begin{array}{c|ccc}
 &m_e~[\mathrm{MeV}]&m_\mu~[\mathrm{MeV}]&m_\tau~[\mathrm{GeV}]\\ \hline
 \text{Seesaw}&0.359146&76.1084&1.295009\\
 6\times6&0.359146&76.0777&1.286222
 \end{array}
\end{equation}
The largest shift is $0.679\%$ for $m_\tau$. We use $m_e^{\rm ss}$
for the charged-lepton masses and mixing in the fit. The heavy
masses are
\begin{equation}
 (M_{E_1},M_{E_2},M_{E_3})
 \simeq(4.008497\times10^{15},\,4.034415\times10^{15},\,
 9.885295\times10^{17})~\mathrm{GeV}.
\end{equation}
The two lighter masses are close to $x'_e$, while $M_{E_3}\simeq x_e$.
Since $x_e\propto\alpha_3^2$ at fixed seesaw masses, the bound on
$M_{E_3}$ limits $\alpha_3$.

\paragraph{Neutrinos.}
The weight-four triplet and singlets of Appendix~\ref{app:A4details}
evaluated at $\tau_{\rm fit}$ are
\begin{equation}
 Y_{3}^{(4)}\simeq
 \begin{pmatrix}
  \phantom{-}1.164385-0.046237\,i\\
  \phantom{-}0.353055+0.552043\,i\\
  -0.288760+0.802446\,i
 \end{pmatrix},\qquad
 \begin{aligned}
 Y_{1}^{(4)}&\simeq\phantom{-}0.530323+0.132112\,i,\\
 Y_{1'}^{(4)}&\simeq-0.904373-1.263426\,i,\\
 Y_{1''}^{(4)}&=0.
 \end{aligned}
\end{equation}
The last equality follows from $Y_2^2+2Y_1Y_3=0$.
The fit gives $g_2/g_3\simeq0.464470$, $g_1/g_3\simeq0.297803$ and
\begin{equation}
 \frac{v_u^2g_3^2}{\Lambda}\simeq30.093620~\mathrm{meV},
 \qquad
 \frac{\Lambda}{g_3^2}\simeq9.673658\times10^{14}~\mathrm{GeV}.
\end{equation}
The light neutrino masses do not fix $\Lambda$ separately.
For illustration, we take $\Lambda=10^{16}~\mathrm{GeV}$, which gives
\begin{equation}
 (g_1,g_2,g_3)\simeq(0.957489,\,1.493352,\,3.215175).
\end{equation}
The $g_i$ multiply the columns of $Y_D=g_3\widehat Y_D$.
Writing $M_R^\nu=M_R^{\nu^c}=\Lambda Y_R$, we obtain
{\small
\begin{align}
 Y_D&\simeq \begin{pmatrix}
   1.114886-0.044271i & 0.527236+0.824394i & -0.928416+2.580005i\\
   -0.276485+0.768334i & 1.738836-0.069048i & 1.135134+1.774914i\\
   0.338047+0.528575i & -0.431221+1.198334i & 3.743702-0.148660i
\end{pmatrix},\\
 Y_R&\simeq \begin{pmatrix}
   0.530323+0.132112i & -0.904373-1.263426i & 0\\
   -0.904373-1.263426i & 0 & 0.530323+0.132112i\\
   0 & 0.530323+0.132112i & -0.904373-1.263426i
\end{pmatrix}.
\end{align}
}

\paragraph{Light neutrinos.}
In the $(\nu,N_H^c)$ basis, the Dirac mass matrix is
$m_D^\nu=v_uY_D$. The type-I seesaw formula gives
{\small
\begin{equation}
 \begin{aligned}
 m_\nu^{\rm light}
 &=-\frac{v_u^2g_3^2}{\Lambda}\,
 \widehat Y_D Y_R^{-1}\widehat Y_D^T\\
 &\simeq \begin{pmatrix}
   -3.8814+5.2549i & 0.1820+6.8084i & 14.4084+16.5680i\\
   0.1820+6.8084i & 8.1487+9.6402i & 18.2423+0.4983i\\
   14.4084+16.5680i & 18.2423+0.4983i & 15.0650-21.9981i
\end{pmatrix}\,\mathrm{meV}.
 \end{aligned}
\end{equation}
}
The Takagi factorization
$U_\nu^T m_\nu^{\rm light} U_\nu=\operatorname{diag}(m_1,m_2,m_3)$
yields
\begin{equation}
 (m_1,m_2,m_3)\simeq(4.144,\,9.608,\,50.264)~\mathrm{meV},\qquad
 \sum_i m_i\simeq64.016~\mathrm{meV}.
\end{equation}
The three light masses from the full $6\times6$ matrix agree with
these values to the precision shown. The heavy masses are
\begin{equation}
 (M_{N_1},M_{N_2},M_{N_3})
 \simeq(1.191548,\,1.551059,\,2.076760)\times10^{16}~\mathrm{GeV}.
\end{equation}
Combining $U_\nu$ with the left-handed rotation $U_e$ of
$m_e^{\rm ss}$, we obtain
\begin{equation}
 |U_{\rm PMNS}|=|U_e^\dagger U_\nu|\simeq \begin{pmatrix}
   0.820340 & 0.552361 & 0.148122\\
   0.466797 & 0.570194 & 0.676003\\
   0.330369 & 0.608092 & 0.721859
\end{pmatrix}.
\end{equation}
The leptonic Dirac phase and the effective Majorana mass relevant
for neutrinoless double beta decay are
\begin{equation}
 \delta_{\rm CP}\simeq310.70^\circ,\qquad
 m_{\beta\beta}=\left|\sum_i m_i(U_{\rm PMNS})_{ei}^2\right|
 \simeq0.834~\mathrm{meV}.
\end{equation}
\endgroup

\bibliographystyle{JHEP}
\bibliography{biblio.bib}

\end{document}